\documentclass[11pt]{article}

\usepackage{booktabs}
\usepackage{array}
\usepackage{colortbl}
\usepackage{xcolor}

\usepackage[T1]{fontenc}

\usepackage{amsmath, amssymb, amsthm}
\usepackage{thmtools}

\usepackage[colorlinks=true,linkcolor=blue,citecolor=blue,urlcolor=blue]{hyperref}
\usepackage{cleveref}
\usepackage{bm}
\usepackage{enumitem}  
\usepackage[margin=1in]{geometry}  
\usepackage{comment} 
\usepackage[most]{tcolorbox}
\usepackage{multirow}
\usepackage{placeins}

\newtheorem{theorem}{Theorem}[section]
\newtheorem{lemma}[theorem]{Lemma}
\newtheorem{proposition}[theorem]{Proposition}
\newtheorem{corollary}[theorem]{Corollary}
\newtheorem{claim}[theorem]{Claim}

\theoremstyle{definition}
\newtheorem{definition}[theorem]{Definition}

\theoremstyle{remark}

\newcommand{\dist}{\mathrm d}
\newcommand{\clip}{\operatorname{clip}}
\newcommand{\tO}{\widetilde O}
\newcommand{\ip}[2]{\langle #1,#2\rangle}
\newcommand{\tTheta}{\widetilde{\Theta}}
\title{The Price of Capacities for Clustering Coresets}
\author{%
Milind Prabhu\thanks{\normalsize University of Michigan. Email: \href{mailto:milindpr@umich.edu}{\texttt{milindpr@umich.edu}}.}
\and
Chris Schwiegelshohn\thanks{\normalsize Aarhus University. Email: \href{mailto:cschwiegelshohn@gmail.com}{\texttt{cschwiegelshohn@gmail.com}}.}
\and
Sudarshan Shyam\thanks{\normalsize King's College London. Email: \href{mailto:sudarshan.shy@gmail.com}{\texttt{sudarshan.shy@gmail.com}}.}
}
\date{~}

\usepackage{algorithm}
\usepackage{algpseudocode}
\makeatletter
\def\input@path{{STOC submission/}}
\makeatother

\newcommand{\opt}{\mathrm{OPT}}
\newcommand{\eps}{\varepsilon}
\newcommand{\R}{\mathbb{R}}
\DeclareMathOperator*{\E}{\mathbb E}

\newcommand{\cost}{\mathrm{cost}}

\def\Allow(#1){\ensuremath{A_C(#1)}}

\newcommand{\supp}{\operatorname{supp}}

\begin{document}

\maketitle

\begin{abstract}
A coreset is a small weighted set of points that approximately preserves the cost of every candidate solution for the entire input. For $k$-median and $k$-means clustering, the optimal coreset size is by now largely understood. Far less is known when the clustering must respect constraints on the cluster sizes, a setting that captures capacitated clustering, clustering with anonymity constraints, and fair clustering. Here, a coreset must preserve the cost for every choice of centers \emph{and} every choice of capacities. Despite a long line of work, the best known capacitated coresets in Euclidean spaces have remained larger than their unconstrained counterparts, while no lower bound separated the two problems.
 
We determine the price of capacities for clustering coresets for $k\ge2$. For metrics of bounded doubling dimension and bounded pseudo-dimension, we give capacitated coresets whose size matches the optimal unconstrained coreset size: capacities come for free. Euclidean spaces are the sole exception. For sufficiently large $\varepsilon$, capacitated coresets again match the unconstrained bounds of $\tilde{O}(k\varepsilon^{-3})$ for $k$-median and $\tilde{O}(k\varepsilon^{-4})$ for $k$-means. For sufficiently small $\varepsilon$, however, the optimal capacitated coreset size is $\tilde{\Theta}(k^{3/2}\varepsilon^{-2})$ for $k$-median and $\tilde{\Theta}(k^{2}\varepsilon^{-2})$ for $k$-means, compared with $\tilde{\Theta}(k^{4/3}\varepsilon^{-2})$ and $\tilde{\Theta}(k^{3/2}\varepsilon^{-2})$ without capacities. This is the first separation between capacitated and unconstrained coresets.
 
Along the way, we settle the unconstrained problem: the bounds $\tilde{O}(\min(k^{4/3}\varepsilon^{-2},\,k\varepsilon^{-3}))$ for $k$-median and $\tilde{O}(\min(k^{3/2}\varepsilon^{-2},\,k\varepsilon^{-4}))$ for $k$-means are tight up to logarithmic factors for every $k\ge2$ and all $\varepsilon$. Previously, matching lower bounds were known only for large $\varepsilon$, and the separation appears in exactly the regime where they were missing.
\end{abstract}

\thispagestyle{empty} 
\clearpage 
\newpage

\pagenumbering{arabic}

\newpage
\section{Introduction}\label{sec:intro}
 
Coresets are one of the central tools for processing large data sets. Given a point set $P$ and a family of candidate solutions, a coreset is a small weighted set of points $Q$ such that the cost of \emph{every} candidate solution evaluated on $Q$ is within a $(1\pm\eps)$ factor of its cost evaluated on $P$. Because a coreset is a faithful proxy for the input with respect to all solutions simultaneously, any algorithm, exact or approximate, may be run on $Q$ instead of $P$. Coresets also compose: the union of coresets of two data sets is a coreset of their union, and a coreset of a coreset is again a coreset. Via the merge-and-reduce paradigm, this turns offline constructions into streaming~\cite{HM04}, distributed~\cite{BEL13}, and dynamic~\cite{HenzingerK20} algorithms whose memory and communication are governed by the coreset size. Determining the smallest possible size of a coreset is therefore a fundamental question.
 
For center-based clustering, this question is by now well understood. In $(k,z)$-clustering, we are given a point set $P$ of $n$ points in a metric space $(X,d)$ and want to find a set $C$ of $k$ centers minimizing
\[
  \cost(P,C) = \sum_{p\in P}\min_{c\in C} d^z(p,c);
\]
the cases $z=1$ and $z=2$ are $k$-median and $k$-means. In finite $N$-point metrics, coresets of size $\tO(k\eps^{-2}\log N)$\footnote{We use $\tO(x)$ to suppress factors polylogarithmic in $x$.} exist~\cite{FL11,CSS21}, and this is optimal~\cite{CLSS22}. Comparable results are known for doubling metrics~\cite{HJLW18,CSS21}, graph metrics~\cite{BJKW21,BakerBHJK020}, and other metric spaces~\cite{CDRSS25}. In Euclidean spaces of arbitrary dimension, coresets of size
\[
  \tO\!\left(k\eps^{-2}\cdot\min\left(k^{\frac{z}{z+2}},\,\eps^{-z}\right)\right)
\]
exist, independently of $n$ and $d$~\cite{CLSSS22,HLW24}. For $k$-median this reads $\tO(\min(k^{4/3}\eps^{-2},\,k\eps^{-3}))$, and for $k$-means $\tO(\min(k^{3/2}\eps^{-2},\,k\eps^{-4}))$. Huang, Li, and Wu~\cite{HLW24} showed a matching lower bound of $\Omega(k\eps^{-z-2})$ whenever $\eps\gtrsim k^{-1/(z+2)}$. For smaller $\eps$, the upper and lower bounds have so far not matched.
 
\paragraph{Capacity constraints.}
In many applications, assigning every point to its nearest center is not what we want: the clustering must also satisfy constraints on the sizes of the clusters. In \emph{capacitated clustering}, each center can serve only a bounded number of points~\cite{BFRS15,Li16,CL19}. In \emph{clustering with anonymity}, every cluster must contain at least $r$ points, so that each point is hidden among at least $r-1$ others~\cite{AFKKPTZ10,RS18}. In \emph{fair clustering}, points carry one of several colors, and every cluster must contain each color in prescribed proportions~\cite{CKLV17,BCFN19}. All of these problems share a common primitive. Given centers $C=(c_1,\dots,c_k)$ and a demand vector $h=(h_1,\dots,h_k)$ with $\sum_i h_i=n$, let
\[
  \cost(P,C,h) \;=\; \min_{x\ge 0}\ \sum_{p\in P}\sum_{i=1}^k x_{p,i}\, d^z(p,c_i)
  \qquad\text{s.t.}\quad \sum_{i=1}^k x_{p,i}=1\ \ \forall p\in P,\qquad \sum_{p\in P}x_{p,i}=h_i\ \ \forall i\in[k].
\]
A \emph{capacitated coreset} is a weighted set $Q$ satisfying $\cost(Q,C,h)=(1\pm\eps)\cost(P,C,h)$ for every choice of centers $C$ \emph{and} every demand vector $h$. Since such a coreset preserves the optimum over any family of feasible demand vectors, it yields, via standard reductions, coresets for capacitated clustering with upper or lower capacities, for clustering with anonymity, and for fair clustering~\cite{SSS19,HJV19,BFS21,HLLW25,PSSW27}.
 
\paragraph{Why capacities make coresets hard.}
At their core, coreset guarantees for unconstrained clustering are statements about concentration of (weighted) sums of independently sampled points. Every point pays the distance to its nearest center, irrespective of all other points, so one can show concentration for a fixed solution and then take a union bound over a discretization of all solutions. Capacity constraints destroy this locality. The center serving a point now depends on the entire point set, and even small errors in the estimated mass of a region change where other points must be sent. As an illustration, consider two clusters of $n/2$ points each, far apart from each other, with one center in each cluster and demands $h=(n/2,n/2)$. If a coreset misestimates the mass of one cluster by $\delta n$, then mass $\delta n$ must travel between the clusters, and the resulting cost can exceed $\cost(P,C,h)$ by an arbitrary factor. In particular, no sampling distribution makes a single sampled point an unbiased estimator of the capacitated cost, while it is easy to construct unbiased estimators for unconstrained assignments.
 
Previous constructions therefore had to localize the sample, preserve the mass of every region exactly, and control the interactions between every region and every center. This has led to a long line of work~\cite{CL19,SSS19,HJV19,BFS21,BCJKSTW22,HLLW25,PSSW27}. The first constructions had size exponential in the dimension~\cite{SSS19,HJV19} or polylogarithmic in $n$~\cite{CL19}. Braverman et al.~\cite{BCJKSTW22} obtained coresets of size $\tO(k^3\eps^{-6})$ for $k$-median and $\tO(k^7\eps^{-10})$ for $k$-means, independent of $n$ and $d$, and Huang et al.~\cite{HLLW25} improved these to $\tO(k^2\eps^{-4})$ for $k$-median and $\tO(k^2\eps^{-6})$ for $k$-means. All of these bounds depend at least quadratically on $k$. Recently, Prabhu et al.~\cite{PSSW27} showed that concentration of the \emph{dual} solutions of the underlying transportation problem avoids this barrier. They obtained capacitated coresets of size $O(k\eps^{-2}\log N)$ in finite metrics, and the first Euclidean bounds with near-linear dependence on $k$: $\tO(k\eps^{-4})$ for $k$-median and $\tO(k\eps^{-6})$ for $k$-means. In Euclidean spaces, however, these bounds remain far from the unconstrained bounds $\tO(\min(k^{4/3}\eps^{-2},k\eps^{-3}))$ and $\tO(\min(k^{3/2}\eps^{-2},k\eps^{-4}))$.
 
At the same time, there is no evidence that capacities should require larger coresets. Every known lower bound for capacitated coresets is inherited from the unconstrained problem. This leaves open the guiding question of this paper:
\begin{center}
\emph{Do capacity constraints fundamentally change the size of clustering coresets?}
\end{center}
 
\subsection{Our Results}\label{sec:results}
 
 In this work, we answer this question for metrics of bounded doubling dimension and metrics of bounded pseudo-dimension\footnote{We use the pseudodimension of the distance functions $x\mapsto\dist(x,c)$, as defined in Section~\ref{sec:median-pseudodimension}.}, and Euclidean spaces, for both $k$-median and $k$-means. For nearly all of these settings, the answer is negative: capacitated coresets are no larger than unconstrained ones.
 
\begin{theorem}[Doubling metrics, informal]\label{thm:intro-finite-doubling}
For every integer $k\ge2$, capacitated $k$-median and $k$-means in metrics of doubling dimension or distance pseudodimension at most $q$ admit coresets of size $\widetilde{O}(k(\varepsilon^{-2}+\eps^{-z})q)$. These bounds are worst-case optimal up to logarithmic factors in the parameter ranges of the lower bounds discussed below.
\end{theorem}
For doubling metrics, the matching unconstrained lower bound $\Omega(kq\eps^{-2})$ is due to Cohen-Addad, Larsen, Saulpic, and Schwiegelshohn~\cite[Corollary~2]{CLSS22}. For distance pseudodimension, an $N$-point metric has at most $N$ distance functions $x\mapsto\dist(x,c)$ and hence distance pseudodimension at most $\lfloor\log_2N\rfloor$. Taking $N=2^q$ in their finite-metric lower bound $\Omega(k\eps^{-2}\log N)$~\cite[Theorem~1]{CLSS22} therefore gives the matching worst-case lower bound for metrics of distance pseudodimension at most $q$.\footnote{The doubling lower bound assumes $q\ge5\log(1/\eps)$ and $\log k=O(q)$. The finite-metric lower bound assumes $N\ge\eps^{-5}$ and $\log k=O(\log N)$.} These lower bounds also apply to capacitated coresets, since minimizing over the load vector recovers the unconstrained objective.

Our pseudodimension bounds also recover the finite-metric upper bounds of~\cite{PSSW27}. Perhaps surprisingly, Euclidean spaces are the sole exception. Here we show that the answer depends on the accuracy parameter.
 
\begin{theorem}[Euclidean spaces, informal]\label{thm:intro-euclidean}
Fix an integer $k\ge2$. For sufficiently large $\eps$, Euclidean capacitated $(k,z)$-clustering for $z\in\{1,2\}$ admits coresets of size $\tO(k\eps^{-z-2})$, matching the optimal size of unconstrained coresets. For sufficiently small $\eps$, the optimal size of capacitated coresets is
\[
  \tTheta\!\left(k^{3/2}\eps^{-2}\right)\ \text{for $k$-median}
  \qquad\text{and}\qquad
  \tTheta\!\left(k^{2}\eps^{-2}\right)\ \text{for $k$-means},
\]
whereas the optimal size of unconstrained coresets in this regime is $\tTheta(k^{4/3}\eps^{-2})$ for $k$-median and $\tTheta(k^{3/2}\eps^{-2})$ for $k$-means.
\end{theorem}


The separation occurs precisely in the regime $\eps<k^{-1/(z+2)}$, where the previous upper bounds~\cite{CLSSS22,HLW24} and lower bounds~\cite{CLSS22,HLW24} for unconstrained coresets did not match. We close this gap with the following theorem.
 
\begin{theorem}[Tight bounds for unconstrained Euclidean coresets, informal]\label{thm:intro-unconstrained}
For every integer $k\ge2$ and every $\eps\in(0,1)$, the optimal size of coresets for Euclidean $k$-median is $\tTheta(\min(k^{4/3}\eps^{-2},\,k\eps^{-3}))$, and the optimal size of coresets for Euclidean $k$-means is $\tTheta(\min(k^{3/2}\eps^{-2},\,k\eps^{-4}))$.
\end{theorem}

We note that independently from us \cite{hu2026tight} uploaded a result proving similar lower bounds for  unconstrained coreset constructions. As far as we can tell, their bounds are achieved using a different hard instance construction and apply to coresets that are constrained to be a subset of the input, whereas our bounds apply to any coreset construction, i.e. in particular, coresets that can place points at non-input locations.

\subsection{Related Work}

The early coreset constructions for clustering objectives relied primarily on geometric decompositions \cite{BadoiuHI02,HM04,HaK07,FS05}. Sampling techniques later replaced these methods, though they still find applications in low dimensional spaces \cite{AfshaniS24,HuangHH023}.
The first modern coreset constructions based on sampling were introduced in the seminal work by Chen \cite{Chen09} and subsequently improved to the quintessential coreset algorithm sensitivity sampling \cite{FL11,LS10}. Subsequently, most improvements were achieved by way of dimension reduction techniques \cite{BecchettiBC0S19,CharikaW25,CSS23,FeldmanSS20,HuangV20,MakarychevMR19,munteanu2026terminal,SohlerW18,FengKW21}, where we typically show that the dimension reduction of interest preserves coresets and then replace $d$ with the target dimension.
Aside from such results being somewhat cumbersome to apply and incurred running time overhead, none of these resulted in optimal coreset bounds. 
The group sampling framework \cite{CSS21} improved on most of the bounds up to that point. In particular, it has resulted in optimal coreset bounds for doubling dimension \cite{HJLW18}, graph metrics \cite{BakerBHJK020,BJKW21,CDRSS25}, and indeed Euclidean spaces \cite{CLSS22,CLSSS22,HLW24}, although later results also obtained these bounds via sensitivity sampling \cite{BCPSS24,prabhu2026approximation}.
These distributions are not just theoretically but also empirically the best algorithms available \cite{SS22}, can be implemented efficiently \cite{schwiegelshohnsettling}, are robust \cite{PSS26b}, have improved beyond-worst-case performance \cite{BCPSS24} and can be
maintained dynamically \cite{HenzingerK20} and in streaming models \cite{Cohen-AddadWZ23}. 

As mentioned in the introduction, capacitated clustering objectives pose unique challenges. 
The geometric decompositions were readily extended \cite{HJV19,SSS19}, though they were limited to Euclidean spaces and induced an exponential dependence on the dimension.
The first sampling-based coreset results by \cite{BFS21,CL19} were direct adaptations of Chen's framework. 
Subsequently, work focused mainly on improving the preprocessing steps by Chen \cite{BCJKSTW22,HLLW25}. Further improvements to the analysis of sampling distributions for capacitated clustering were given in \cite{HLLW25,PSSW27}, which is currently the state of the art. For a comparison of coreset bounds for capacitated clustering in Euclidean spaces, we refer to Table \ref{table}.

\begin{table}[ht!]
\centering
\small
\setlength{\tabcolsep}{4pt}
\renewcommand{\arraystretch}{1.3}
\begin{tabular}{|>{\centering\arraybackslash}m{0.32\linewidth}|>{\centering\arraybackslash}m{0.31\linewidth}|>{\centering\arraybackslash}m{0.31\linewidth}|}
\hline
\textbf{Reference} & \textbf{$k$-median} & \textbf{$k$-means} \\
\hline
Cohen-Addad, Li~\cite{CL19}
 & $\tilde O(k^2\varepsilon^{-5}\log^2 n)$
 & $\tilde O(k^5\varepsilon^{-5}\log^5 n)$ \\
\hline
Schmidt, Schwiegelshohn, Sohler~\cite{SSS19}
 & $O(k\varepsilon^{-d-1}\log n)$
 & $O(k\varepsilon^{-d-2}\log n)$ \\
\hline
Huang, Jiang, Vishnoi~\cite{HJV19}
 & $O(k^2\varepsilon^{-d})$
 & $O(k^3\varepsilon^{-d-1})$ \\
\hline
Braverman et al.~\cite{BCJKSTW22}
 & $\tilde O(k^3\varepsilon^{-6})$
 & $\tilde O(k^7\varepsilon^{-10})$ \\
\hline
Huang, Li, Lu, Wu~\cite{HLLW25}
 & $\tilde O(k^2\varepsilon^{-4})$
 & $\tilde O(k^2\varepsilon^{-6})$ \\
\hline
Prabhu et al.~\cite{PSSW27}
 & $\tilde O(k\varepsilon^{-4})$
 & $\tilde O(k\varepsilon^{-6})$ \\
\arrayrulecolor{green!40!black}\hline
\rowcolor{green!6!white}
\textbf{This paper}
 & $\tilde\Theta\bigl(k\varepsilon^{-2}\min\{\sqrt{k},\varepsilon^{-1}\}\bigr)$
 & $\tilde\Theta\bigl(k\varepsilon^{-2}\min\{k,\varepsilon^{-2}\}\bigr)$
\\
\hline
\end{tabular}
\arrayrulecolor{black}
\caption{Progression of coreset size bounds for cardinality-constrained clustering in Euclidean space. The bounds presented in this paper are optimal for $k\ge2$, up to logarithmic terms.
}
\label{table}
\end{table}

\FloatBarrier

\section{Preliminaries}
\label{sec:preliminaries}

For a not necessarily finite point set $X$, we use $d:X\times X\rightarrow \mathbb{R}_{\geq 0}$ to denote a distance function. We write $[k]=\{1,\ldots,k\}$.

\subsection{Capacitated clustering and coresets}

\paragraph{Clustering cost.}
Let $P$ be a finite weighted point set in $X$ of total weight $n$, and
fix $z\ge1$.
We consider center tuples and feasible load vectors in
\[
 \mathcal C=X^k,\qquad
 \mathcal H=\left\{h\in\mathbb R_{\ge0}^k:\sum_{i=1}^k h_i=n\right\}.
\]
For $C=(c_1,\ldots,c_k)\in\mathcal C$ and $h\in\mathcal H$, the
capacitated $(k,z)$-clustering cost $\cost_P(C,h)$ is the minimum cost
of a fractional assignment of all the weight in $P$ that sends
weight $h_i$ to center $c_i$,
where assigning one unit of weight from $x$ to $c_i$ costs
$\dist(x,c_i)^z$. The cases $z=1$ and $z=2$ are $k$-median and
$k$-means. We suppress $z$ in the notation when the objective is clear.

For $k$-median, we can express this cost using the primal LP below.
Its dual, shown alongside, will be important for the analysis.
Here $P(x)$ is the weight of $x$, and $a_{xi}\ge0$ is the weight
assigned from $x$ to $c_i$. The dual variables are
$u\in\mathbb R^P$ and $\beta\in\mathbb R^k$.

\begin{center}
\begin{minipage}[t]{0.49\textwidth}
\begin{tcolorbox}[
 title=\textbf{Primal assignment LP},
 colback=white,colframe=black,colbacktitle=black,coltitle=white,
 boxrule=0.5pt,arc=1pt,left=3pt,right=3pt,top=4pt,bottom=4pt,
 height=4.35cm,valign=center,fontupper=\small
]
\[
\begin{aligned}
 \min_{a\ge0}\quad
 &\sum_{x\in P}\sum_{i=1}^k a_{xi}\dist(x,c_i)\\
 \text{s.t.}\quad
 &\sum_i a_{xi}=P(x) \quad(x\in P),\\
 &\sum_{x\in P}a_{xi}=h_i \quad(i\in[k]).
\end{aligned}
\]
\end{tcolorbox}
\end{minipage}
\hfill
\begin{minipage}[t]{0.49\textwidth}
\begin{tcolorbox}[
 title=\textbf{Dual assignment LP},
 colback=white,colframe=black,colbacktitle=black,coltitle=white,
 boxrule=0.5pt,arc=1pt,left=3pt,right=3pt,top=4pt,bottom=4pt,
 height=4.35cm,valign=center,fontupper=\small
]
\[
\begin{aligned}
 \max_{u\in\R^P,\,\beta\in\R^k}\quad
 &\sum_{x\in P}P(x)u_x-h\cdot\beta\\
 \text{s.t.}\quad
 &u_x\le\dist(x,c_i)+\beta_i\\
 &\hfill(x\in P,\ i\in[k]).
\end{aligned}
\]
\end{tcolorbox}
\end{minipage}
\end{center}

For $(k,z)$-clustering, replace $\dist(x,c_i)$ by $\dist(x,c_i)^z$
in both LPs. For centers $C\in\mathcal C$ and prices
$\beta\in\mathbb R^k$, define the \emph{pointwise dual cost}
\begin{equation}
 f_{C,\beta}(x)=\min_{i\in[k]}\{\dist(x,c_i)^z+\beta_i\}.
 \label{eq:median-priced}
\end{equation}
For fixed prices, the optimal dual choice is $u_x=f_{C,\beta}(x)$.
Strong duality therefore gives
the following identity, which we will use to analyze the coreset algorithm.

\begin{claim}[Strong duality]
\label{lem:transport-duality}
For any weighted point set $P$ of total weight $n$, any
$C\in\mathcal C$, and any $h\in\mathcal H$,
\begin{equation}
 \cost_P(C,h)=\sup_{\beta\in\mathbb R^k}
 \left\{\sum_{x\in P}P(x)f_{C,\beta}(x)-h\cdot\beta\right\}.
 \label{eq:general-duality}
\end{equation}
\end{claim}

We use the following notion of a capacitated coreset.
\begin{definition}[Capacitated coreset]
\label{def:capacitated-coreset}
For $\varepsilon\in(0,1)$, a weighted point set $Q$ in $X$ of
total weight $n$ is a capacitated $\varepsilon$-coreset for $P$ if
\[
 \bigl|\cost_Q(C,h)-\cost_P(C,h)\bigr|
 \le\varepsilon\,\cost_P(C,h)
 \qquad\text{for every }C\in\mathcal C,\ h\in\mathcal H.
\]
Its size is the number of distinct points with positive weight.
\end{definition}

\subsection{Weighted point sets}

We view a weighted point set $W$ as a finitely supported measure.
Here $W(x)$ is the weight of $x$, taken to be zero outside
$\supp W$, and we write $x\in W$ for $x\in\supp W$.
For a real-valued function $f$, write
\[
 f(W):=\sum_{x\in W}W(x)f(x)
\]
for the \emph{weighted sum of $f$ over the points in $W$}.
For example, the constant function $\mathbf 1(x)=1$ gives the total
weight $\mathbf 1(W)=\sum_{x\in W}W(x)$.
Powers of functions are taken pointwise: $(f^2)(W)$ sums the squared
values of $f$, while $f(W)^2$ is the square of the weighted sum.

This notation lets us add and scale weighted point sets by operating
on their weights:
\[
 (W_1+W_2)(x)=W_1(x)+W_2(x),
 \qquad
 (aW)(x)=aW(x).
\]
Weighted sums respect these operations; for example,
$f(W_1+W_2)=f(W_1)+f(W_2)$.

For a random weighted point set $Q$ on a fixed finite support, its
expectation assigns each point its expected weight:
\[
 (\mathbb E Q)(x)=\mathbb E Q(x).
\]
We assume these expected weights are finite.
Thus $\mathbb E Q=P$ means that each point has its weight in $P$
in expectation. By linearity of expectation,
$\mathbb E f(Q)=f(P)$ for every fixed function $f$.

\subsection{Terminal embeddings}\label{sec:terminal-embeddings}

We will use the following standard dimensionality reduction idea.
For a finite set $S\subset\R^d$, a map $\psi:\R^d\to\R^m$ is a \emph{terminal embedding}
with distortion $1+\alpha$ if
\[
 \|x-y\|\le\|\psi(x)-\psi(y)\|\le(1+\alpha)\|x-y\|
 \quad\text{for every }x\in S\text{ and }y\in\R^d.
\]

\begin{lemma}[Terminal embeddings~\cite{terminal}]
\label{lem:terminal-embedding}
Every set of $n\ge2$ points in $\R^d$ admits a terminal embedding with
distortion $1+\alpha$ into $\R^m$, where
$m=O(\alpha^{-2}\log n)$, for every $0<\alpha<1/2$.
\end{lemma}

\section{Warm-Up: Lower Bounds for Capacitated $k$-Means}

\label{sec:lb-main}

In this section, we present our lower bound for capacitated $k$-means. Our result holds for completely general coresets, whose support may consist of arbitrary points in Euclidean space. In this section, we only focus on the lower bounds for coresets for the capacitated $k$-means objective that use input points, as opposed to coresets that may construct arbitrary points. Here, the arguments become significantly simpler; the full proofs for all objectives with arbitrary coreset constructions are given in Section \ref{sec:lb_full}.

\paragraph{Proof Ideas at a Glance} 
All known lower bounds in Euclidean spaces attempt to construct a highly symmetric input point set and show that unless most of the input is retained, we can find candidate centers for which the costs differ significantly.
The first lower bound \cite{CLSS22} uses high-dimensional simplices. While the proof has several details inherent in proving a lower bound against coresets that must use input points, already for $k=1$, retaining fewer than $\varepsilon^{-2}$ points can force a candidate center on the line between the coreset mean $\hat{\mu}$ and the true mean $\mu$ to differ significantly in cost, see also \cite{BCPSS24}.
Specifically, we set the candidate center to be a point $\mu + \alpha (\hat{\mu}-\mu)$, for some value of $\alpha$.
Unfortunately, these types of constructions cannot yield larger coresets by scaling up the simplex; eventually the cost of assigning to the mean is so large that the difference in distance between $\hat{\mu}-\mu$ does not induce a significant difference in the cost.

\cite{HLW24} overcame this problem by anchoring a natural $k/2$-clustering at centers placed on a $k/2$-simplex scaled by $\varepsilon^{-1}$, and then adding another simplex to each of these clusters.
Any coreset that does not contain a significant number of input points must then place few points in some of these clusters.
\cite{HLW24} then place candidate centers serving these underrepresented clusters. 
A key point here is that even few of these clusters, when served at a distance, induce a large cost, and since we have at least $k/2$ centers to spare, we can make retaining all of these points very important to incur an accurate estimation of the cost.

For capacitated clustering, we use a similar construction.
Specifically, we fix a numbering of the points in every cluster from $1$ to $k/\varepsilon^2$. The $i$th point of the $j$th cluster is then encoded as $p_{i,j} = \varepsilon^{-1}\mu_j + e_i$, where all points $\mu_j,e_i$ form an orthogonal basis.
If the coreset does not consist of the majority of the points, there must be an index $i$ such that the coreset discarded most of the $i$th points from the baseline clustering. We then use capacity constraints to force these points to be assigned to a common cluster, noting that they may be served at less cost than any input point.

We now make these arguments formal.

\begin{theorem}
For every \(k\ge 1\) and \(0<\varepsilon<1/4\), there is an unweighted Euclidean instance \(P\) such that every weighted-subset coreset, with support in \(P\), preserving all exact-load \(k\)-means queries within \(1\pm\varepsilon\) has size
\[
    \Omega\!\left(\min\{k\varepsilon^{-4},\,k^2\varepsilon^{-2}\}\right).
\]
\end{theorem}

\begin{proof}
We prove the result for \(k\ge 4\) and \(\varepsilon\le 1/100\), which is the only nontrivial regime. The remaining cases follow from the standard \(\Omega(k\varepsilon^{-2})\) lower bound after adjusting constants.

\paragraph{Construction.}
Let
\(
t=\frac{1}{100\varepsilon}.
\)
We use \(t\) as the basic distance scale in the construction. We create
\(
    B=\left\lfloor \min\left\{\frac{k}{4},t^2\right\}\right\rfloor
\)
baseline clusters. The restriction \(B\le k/4\) leaves enough of the \(k\) available centers to be chosen adaptively for the adversarial query below.

Let \(a_1,\ldots,a_B\) denote the baseline centers. We place the clusters in mutually orthogonal directions: take orthogonal unit vectors \(e_1,\ldots,e_B\) and put
\[
    a_j=te_j.
\]
Inside every baseline cluster we place the same collection of positions. We will later use roughly half of our \(k\) centers to test these positions: for each selected position, we add a center to which omitted points are cheaper to assign than retained points. Thus, let
\(
    q=\left\lfloor \frac{k}{2}\right\rfloor.
\)

Take
\(
    R=\left\lceil qt^2\right\rceil
\)
additional orthogonal directions \(f_1,\ldots,f_R\), and place
\[
    p_{ij}=te_j+f_i,
    \qquad i\in[R],\ j\in[B].
\]
Thus every baseline cluster contains \(R\) points, indexed in the same way by \(i\in[R]\), and
\[
    \|p_{ij}-a_j\|^2=1.
\]
The input therefore contains \(n=BR\) points.

Let \(Q\subseteq P\) be a weighted coreset retaining at most \(n/2\) points; we derive a contradiction. For each position \(i\), let
\[
    o_i=\bigl|\{j:p_{ij}\notin\supp(Q)\}\bigr|
\]
be the number of baseline clusters in which the \(i\)-th point is omitted. Choose the \(q\) positions with largest \(o_i\), and let \(I\subseteq[R]\) denote this set. Writing
\(
    H=\sum_{i\in I}o_i
\) to denote the total omitted points,
by averaging, we get
\[
    H\ge \frac{q}{R}\sum_{i=1}^R o_i\ge \frac{qB}{2},
    \tag{1}
\]
since at least half of the \(BR\) input points are omitted.

We now use one additional center for each selected position \(i\in I\). For every baseline cluster \(j\), set
\[
    \sigma_{ij}=
    \begin{cases}
        +1,&p_{ij}\notin\supp(Q),\\
        -1,&p_{ij}\in\supp(Q),
    \end{cases}
\]
and define
\[
    c_i=\sum_{j=1}^B\sigma_{ij}e_j+3tf_i.
    \tag{2}
\]
The query consists of the \(B\) baseline centers and these \(q\) additional centers. Since \(B\le k/4\) and \(q\le k/2\), this uses at most \(k\) centers.
If fewer than $k$ centers are used, pad the tuple with arbitrary zero-load centers.

For a point \(p_{ij}\) in the position corresponding to \(c_i\), a direct calculation gives
\[
    \|p_{ij}-c_i\|^2=
    \begin{cases}
        D_{\rm miss}:=10t^2+B+1-8t,
            &p_{ij}\notin\supp(Q),\\
        D_{\rm keep}:=10t^2+B+1-4t,
            &p_{ij}\in\supp(Q).
    \end{cases}
    \tag{3}
\]
Thus an omitted point is cheaper than a retained point by exactly
\[
    D_{\rm keep}-D_{\rm miss}=4t.
    \tag{4}
\]
Moreover, if \(\ell\neq i\),
\[
    \|p_{\ell j}-c_i\|^2
       =10t^2+B+1-2t\sigma_{ij}
       >D_{\rm keep}.
    \tag{5}
\]
Hence every point present in the coreset costs at least \(D_{\rm keep}\) when sent to any additional center. Every point also costs at least \(1\) when sent to a baseline center.

\paragraph{Choosing the load vector.}
We give each additional center \(c_i\) load \(o_i\). The remaining loads are defined by the following assignment of the original input: send every omitted \(p_{ij}\) with \(i\in I\) to \(c_i\), and leave every other point at its baseline center \(a_j\). Thus exactly \(H\) units of mass are sent to the additional centers.

This gives a feasible assignment of \(P\) of cost
\(
    A = n+H(D_{\rm miss}-1),
\)
and hence
\[
    \cost_P(C,h)\le A.
    \tag{6}
\]
Since \(R=\lceil qt^2\rceil\), \(B\le t^2\), and \(H\le qB\),
\[
    A
      \le 2qBt^2+11qBt^2
      \le 13qBt^2.
    \tag{7}
\]

Consider now any feasible assignment of \(Q\) for the same loads. It must still send exactly \(H\) units of mass to the additional centers. But the cheap points intended for these centers are precisely the omitted points, which are absent from \(Q\). By (3)--(5), every unit of coreset mass sent to an additional center costs at least \(D_{\rm keep}\), while every remaining unit costs at least \(1\). Therefore
\[
\begin{aligned}
    \cost_Q(C,h)
      &\ge n+H(D_{\rm keep}-1)\\
      &=A+4tH\\
      &\ge A+2qBt,
\end{aligned}
\tag{8}
\]
where the last inequality uses (1). Together with (7),
\[
    \frac{\cost_Q(C,h)-A}{A}
      \ge \frac{2qBt}{13qBt^2}
      =\frac{2}{13t}
      >\varepsilon,
\]
by our choice \(t=1/(100\varepsilon)\). Hence
\[
    \cost_Q(C,h)>(1+\varepsilon)A
      \ge (1+\varepsilon)\cost_P(C,h),
\]
contradicting the coreset guarantee. Thus every valid coreset must retain more than half of the input.

It remains to count the number of input points. Each of the
\(
    B=\Theta(\min\{k,t^2\})
\)
baseline clusters contains
\(
    R=\Theta(kt^2)
\)
points. Therefore
\[
    n=BR
      =\Theta\!\left(kt^2\min\{k,t^2\}\right)
      =\Theta\!\left(
          \min\{k^2\varepsilon^{-2},\,k\varepsilon^{-4}\}
        \right).
\]
Since every valid coreset contains a constant fraction of \(P\), the claimed lower bound follows.
\end{proof}

\paragraph{Remarks on the extensions.}
The argument above treats Euclidean capacitated $k$-means with coresets restricted to input points.
Section~\ref{sec:lb_full} removes both restrictions, proving the lower bound for every fixed integer $z\ge1$ and arbitrary coreset locations. The same construction, albeit with different parameters, yields a lower bound for the unconstrained clustering objective.
For general $z$, we use the same construction, except that each cell contains an appropriately chosen point cloud and relate clustering-cost differences to sums of absolute inner products.
To handle arbitrary locations, a localization argument first shows that most coreset weight must lie near these clouds.
The heart of the analysis is to relate the difference between coreset cost and original point cost to inner product queries. Controlling the former in terms of inner product queries is substantially easier for squared Euclidean distances. For all other powers, we require additional tools. In particular for unconstrained clustering objectives, we require substantial Fourier analysis based on \cite{CLSS22}, but extended to our construction.

\section{Balanced-pair sampling for \texorpdfstring{$k$-median}{k-median}}
\label{sec:balanced-sampling}\label{sec:sampling}

We first describe the balanced-pair sampling algorithm for $k$-median.
In Section~\ref{sec:powers}, we show that the same algorithm, with
appropriate modifications, also works for $(k,z)$-clustering.

The algorithm has three steps. First, we construct a reference clustering.
Second, we form a balanced-pair decomposition of each reference cluster,
pairing points whose distances to the reference center lie below and above
the cluster average. We weigh the two points so that each pair has unit
mass and exactly the cluster's average cost; points at the
average can stand alone.
Third, we sample pairs from these balanced-pair decompositions to obtain
the coreset.

\subsection{Reference clustering}
\label{sec:reference-clustering}

Let $P$ be the input set of points.
Let $A=(a_1,\ldots,a_k)$ be an $\alpha_{\mathrm{ref}}$-approximate set of centers for
unconstrained $k$-median on $P$, where $\alpha_{\mathrm{ref}}=O(1)$.
For each $j\in[k]$, let $P_j$ be the cluster of points in $P$ whose
nearest reference center is $a_j$, breaking ties arbitrarily.
For $x\in P_j$, put
\begin{equation}
\label{eq:reference-quantities}
 r(x)=r_x=\dist(x,a_j),\qquad
 n_j=\mathbf 1(P_j),\qquad
 \Phi_j=r(P_j),\qquad
 \bar r_j=\frac{\Phi_j}{n_j}.
\end{equation}
Here $r_x$ is the distance of $x$ to its reference center, $n_j$ is the
size of the $j$-th cluster, $\Phi_j$ is its cost, and $\bar r_j$ is its
average cost when $n_j>0$.
Each nonempty zero-cost cluster is represented exactly by a single
weighted point. We retain these points and assume that all remaining
clusters have positive cost, ignoring empty clusters.

\subsection{Balanced-pair decomposition: Lemma~\ref{lem:pair-decomposition}}

We decompose each reference cluster into weighted pairs, each with unit
mass and the same average cost as the cluster.

\begin{definition}[Balanced pair]
\label{def:balanced-pair}
A \emph{balanced pair} $B$ in cluster $P_j$ consists of two points
$x,y\in P_j$ with nonnegative weights $w_x,w_y$ whose total weight is
one and whose weighted average cost equals the cluster's average cost:
\[
 w_x+w_y=1,\qquad w_x r_x+w_y r_y=\bar r_j.
\]
The weights $w_x,w_y$ need not equal the weights of $x,y$ in $P_j$.
We allow $x=y$ to include singletons.
\end{definition}

The next lemma says that we can randomly select a balanced pair so that
each point's expected weight is its original weight divided by the
cluster's total weight.

\begin{lemma}
\label{lem:pair-decomposition}\label{lem:balanced-pairs}
For each reference cluster $P_j$, there is a distribution $\pi_j$ over
balanced pairs $B$ in $P_j$ such that
\[
 \mathbb E_{B\sim\pi_j}B=\frac{P_j}{n_j}.
\]
Moreover, $\pi_j$ can be constructed in time linear in the number of
distinct points in $P_j$.
\end{lemma}
\begin{proof}
Remove points with $r_x=\bar r_j$ as scaled unit-mass singletons.
The remaining cluster still has average cost $\bar r_j$. While it is
nonempty, choose points with $r_x<\bar r_j<r_y$ and form a balanced
pair $B$ with weights
\[
 w_x=\frac{r_y-\bar r_j}{r_y-r_x},\qquad
 w_y=\frac{\bar r_j-r_x}{r_y-r_x}.
\]
These weights sum to one and give cost $\bar r_j$.
If $x,y$ have remaining weights $q_x,q_y$, remove $tB$, where
$t=\min\{q_x/w_x,q_y/w_y\}$.
At least one point is exhausted per iteration, so maintaining lists of
points below and above the average gives linear running time.
Throughout the process, the average
cost of the remaining points stays $\bar r_j$.
Thus the process terminates with $P_j=\sum_s t_sB_s$ and
$\sum_s t_s=n_j$. Selecting $B_s$ with probability $t_s/n_j$ defines
$\pi_j$ and gives
\[
 \mathbb E_{B\sim\pi_j}B
 =\sum_s\frac{t_s}{n_j}B_s
 =\frac{P_j}{n_j}.\qedhere
\]
\end{proof}

\subsection{Coreset construction algorithm}

We now give the coreset construction algorithm, which uses the balanced-pair
decomposition above.

\begin{center}
\fbox{\begin{minipage}{0.94\linewidth}
\textbf{Balanced-pair coreset}\\[2pt]
\emph{Input:} a set of points $P$ and budget $T\geq k$.\\
\emph{Output:} a weighted subset $Q$ of $P$.
\begin{enumerate}[label=\textbf{\arabic*.},leftmargin=2em,itemsep=1pt,topsep=3pt]
\item Compute the reference clusters $P_1,\ldots,P_k$ as in
  Section~\ref{sec:reference-clustering}.
\item Compute the balanced-pair decomposition $\pi_j$ of each cluster $P_j$.
\item Set $m_j=\lceil T\Phi_j/\sum_i\Phi_i\rceil$ and draw balanced pairs
  $B_{j1},\ldots,B_{jm_j}$ independently from $\pi_j$ for each $j$.
\item Set $Q_j=(n_j/m_j)\sum_{b=1}^{m_j}B_{jb}$.
\item Return $Q=\sum_jQ_j$.
\end{enumerate}
\end{minipage}}
\end{center}

We will show that, for any fixed success probability, a sufficiently large
budget $T$ (as a function of $k$, $\varepsilon$, and the parameters of the
metric space) ensures that the resulting weighted subset $Q$ is an
$\varepsilon$-coreset of $P$ with that probability.
We show that the weighted set of points $Q$ output by the algorithm
satisfies the following properties.

\begin{proposition}[Invariants]
\label{prop:exact-invariants}\label{prop:invariants}
For every reference cluster $P_j$, the output satisfies
\begin{enumerate}[label=(\alph*),leftmargin=2.5em]
\item \textbf{Cluster mass preservation.} $\mathbf 1(P_j)=\mathbf 1(Q_j)$.
\item \textbf{Cluster-cost preservation.} $r(P_j)=r(Q_j)$.
\item \textbf{Unbiasedness.} $\mathbb E Q_j=P_j$.
\end{enumerate}
Consequently, $\mathbf 1(P)=\mathbf 1(Q)$, $r(P)=r(Q)$, and $\mathbb E Q=P$.
Moreover, $\lvert\supp Q\rvert\leq 2T+2k$.
\end{proposition}
\begin{proof}
Every draw from $\pi_j$ has mass $1$ and the cluster's average
cost $\bar r_j$, while its expectation is $P_j/n_j$.
The scaling in the definition of $Q_j$ gives all three identities.
The first two hold for every realization; the expectation identity concerns
the sampling law. Since there are at most $k$ nonempty clusters,
\[
 \sum_jm_j\leq T\frac{\sum_j\Phi_j}{\sum_i\Phi_i}+k=T+k.
\]
Each draw contributes at most two support points, so
$|\supp Q|\leq2T+2k$.
\end{proof}

We next show that $Q$ is an $\varepsilon$-coreset for sufficiently large $T$.

\section{A framework to analyze balanced-pair sampling}
\label{sec:common-analysis}\label{sec:framework}
This section determines how large the sampling budget $T$ must be for
the weighted set $Q$ to be an $\eps$-coreset of $P$ for the $k$-median objective. The answer depends
on the metric space only through one quantity, the size of its
\emph{geometric cover}, which we define below. Following the dual
framework of~\cite{PSSW27}, we bound the required budget in terms of
this cover size. Later sections bound the cover size for specific metric
spaces and derive the resulting coreset sizes.

\paragraph{Analysis Ideas at a Glance}
We first review previous coreset constructions for capacitated clustering and then highlight how the balanced-pair sampling algorithm allows us to improve over these methods.

The state of the art is given by two algorithms: the ring sampling algorithm \cite{HLLW25} and mass preserving sensitivity sampling.
For the ring sampling algorithm, the idea is to decompose the input into points of similar cost for a baseline constant factor solution. Using Chen's decomposition, we may use a total number of $k \log n$ rings \cite{Chen09} and with significant difficulty, this may be replaced with $k^2 \varepsilon^{-z}$ many rings via \cite{BCJKSTW22}.
The sampling algorithm then budgets every ring proportionate to its contribution to the cost of the constant factor approximation and samples points according to the prescribed budget.
The main drawback is that we are guaranteed to pick at least one point from every ring, thus the coreset will have a size of at least $k\min(\log n, k\varepsilon^{-z})$. While the best analysis of this algorithm is optimal for finite metrics \cite{PSSW27}, and can be optimal for certain regimes in Euclidean spaces, it cannot be optimal in general and indeed is never optimal for doubling metrics.

The alternative is mass-preserving sensitivity sampling. Sensitivity sampling in its idealized form picks a point proportionate to $\sigma_p = \sup_{C}\frac{\text{cost}(p,C)}{\text{cost}(P,C)}$; since this is computationally infeasible to compute exactly for all points, we typically use a more efficiently computable proxy. This distribution offers very powerful concentration bounds and has no inherent lower bound in terms of preprocessing the way the ring sampling algorithm does.
Nevertheless, there is a substantial difficulty to overcome. Picking points independently from this distribution does not preserve mass, that is the number of points in the entire points set will not be equal to the (weighted) number of points in the coreset. \cite{PSSW27} proposed rescaling the weights of the picked points in post-processing such that the mass is preserved. This now forces additional difficulties in the analysis as the weights of the sampled points are no longer independent. 

The balanced-pair sampling algorithm avoids all of these issues. We may compute a budget of picked points for every cluster and then sample points independently. 
Mass is preserved inherently with no additional pre- or post-processing required.
The analysis of the algorithm itself then follows the standard framework used to
analyze coreset distributions: first we bound the variance of the estimator and then we enumerate over all candidate solutions and capacity constraints by bounding covering numbers.
Arguably even in this case, the analysis gets simpler as unlike previous estimators that had to use intricate ways of reducing the variance \cite{CSS21,PSSW27}, the variance of the balanced pair sampling algorithm is always well controlled.


\subsection{Proof overview}
\label{sec:primal-dual}

We use the dual to express the coreset error in terms of weighted sums.
Recall from~\eqref{eq:median-priced} that, for $k$-median,
$f_{C,\beta}(x)=\min_i\{\dist(x,c_i)+\beta_i\}$.
By strong duality (Claim~\ref{lem:transport-duality}), the costs of $P$
and $Q$ are the suprema of $f_{C,\beta}(P)-h\cdot\beta$ and
$f_{C,\beta}(Q)-h\cdot\beta$, respectively. Since the load term is the
same in both expressions, the absolute coreset error satisfies
\begin{equation}
\label{eq:overview-dual-error}
 \sup_{C\in\mathcal C,\,h\in\mathcal H}
 |\cost_Q(C,h)-\cost_P(C,h)|
 \le \sup_{C\in\mathcal C,\,\beta\in\mathbb R^k}
 |f_{C,\beta}(Q)-f_{C,\beta}(P)|.
\end{equation}
Thus our goal reduces to bounding the deviation of
$f_{C,\beta}(Q)-f_{C,\beta}(P)$ from zero, uniformly over all $C,\beta$.
The sampled dual cost is correct in expectation.
\begin{claim}
For every fixed $C,\beta$, we have $\mathbb E f_{C,\beta}(Q)=f_{C,\beta}(P)$.
\end{claim}
\begin{proof}
By linearity of expectation and $\mathbb E Q(x)=P(x)$ for every point $x$,
\[
 \mathbb E f_{C,\beta}(Q)
 =\sum_{x\in P}(\mathbb E Q(x))f_{C,\beta}(x)
 =\sum_{x\in P}P(x)f_{C,\beta}(x)
 =f_{C,\beta}(P).\qedhere
\]
\end{proof}
Define the corresponding \emph{assignment cost} by
\begin{equation}
\label{eq:median-active}
 \ell_{C,\beta}(x)
  :=\min_{i:\,\dist(x,c_i)+\beta_i=f_{C,\beta}(x)}\dist(x,c_i).
\end{equation}
Thus ties between minimizing centers are broken by choosing the smallest distance.

Let $\opt$ denote the optimal unconstrained $k$-median cost of $P$:
\[
 \opt:=\inf_{(c_1,\ldots,c_k)\in X^k}
 \sum_{x\in\supp P}P(x)\min_{i\in[k]}\dist(x,c_i).
\]
Here each point is assigned to its nearest center, with no capacity constraints.
We will bound the right-hand side of~\eqref{eq:overview-dual-error}
in terms of $\opt$ and the assignment costs as follows, for a sufficiently
large sampling budget $T$:
\begin{equation}
 \mathbb E_Q\!\left[
 \sup_{C\in\mathcal C,\,\beta\in\mathbb R^k}
 \frac{\bigl|f_{C,\beta}(Q)-f_{C,\beta}(P)\bigr|}
 {\sqrt{\opt\bigl(\opt+\ell_{C,\beta}(P)+\ell_{C,\beta}(Q)\bigr)}}
 \right]
 \le \varepsilon.
 \label{eq:dual-error-goal-unnormalized}
\end{equation}
To simplify the analysis, we rescale distances so that $\sum_j\Phi_j=1$.
This leaves the sampler and relative coreset error unchanged, and gives
$m_j=\lceil T\Phi_j\rceil$. Since the reference solution is an
$\alpha_{\mathrm{ref}}$-approximation, we have
$1/\alpha_{\mathrm{ref}}\le\opt\le1$. Thus $\opt=\Theta(1)$;
below we replace it by $1$, absorbing constant factors into the sampling budget.
It therefore suffices to prove
\begin{equation}
 \label{eq:dual-error-goal}
 \mathbb E\sup_{C\in\mathcal C,\,\beta\in\mathbb R^k}
 \frac{|f_{C,\beta}(Q)-f_{C,\beta}(P)|}
 {\sqrt{1+\ell_{C,\beta}(P)+\ell_{C,\beta}(Q)}}
 \le\varepsilon.
\end{equation}
We write $f=f_{C,\beta}$ and $\ell=\ell_{C,\beta}$ when the centers and
prices are clear.
We retain subscripts when identifying the families over which we take
suprema or construct nets.

The following lemma turns this bound into a relative coreset guarantee.

\begin{lemma}
\label{lem:dual-error-coreset}
If~\eqref{eq:dual-error-goal} holds, then $Q$ is a weighted
$O(\varepsilon)$-coreset for $P$ with constant probability.
\end{lemma}
We prove Lemma~\ref{lem:dual-error-coreset} below in
Section~\ref{sec:dual-error-coreset-proof}.
The high-level idea for proving~\eqref{eq:dual-error-goal} is to apply
concentration inequalities for a fixed $C,\beta$, then take a union
bound over a finite discretization of the infinitely many choices.
We use progressively finer discretizations, combining the bounds by chaining.

\paragraph{Introducing an independent sample.}
To construct nets using only sampled points, introduce an independent
copy $Q'$ of $Q$. Fix $Q,C,\beta$. Since $\mathbb E_{Q'}Q'=P$,
Cauchy--Schwarz gives
\[
 \frac{|f(Q)-f(P)|^2}{1+\ell(P)+\ell(Q)}
 =\frac{|\mathbb E_{Q'}(f(Q)-f(Q'))|^2}
 {\mathbb E_{Q'}(1+\ell(Q)+\ell(Q'))}
 \le\mathbb E_{Q'}\frac{|f(Q)-f(Q')|^2}{1+\ell(Q)+\ell(Q')}.
\]
Here we use $|\mathbb E X|^2\le\mathbb E Y\cdot\mathbb E(|X|^2/Y)$ for $Y>0$.
Taking the supremum over $C,\beta$, moving it inside the expectation
as an upper bound, and averaging over $Q$, we see that to establish
\eqref{eq:dual-error-goal}, it suffices to show
\[
 \mathbb E_{Q,Q'}\sup_{C,\beta}
 \frac{|f(Q)-f(Q')|^2}{1+\ell(Q)+\ell(Q')}
 \le\varepsilon^2.
\]

\paragraph{Contributions of independent samples.}
For fixed $C,\beta$, the numerator
$f(Q)-f(Q')$ is a sum of independent random variables.
Let $R_{jb}=(n_j/m_j)B_{jb}$ be the $b$-th weighted pair sampled
from cluster $j$ in $Q$. Define $R'_{jb}$ analogously for $Q'$.
For fixed samples and a choice of centers and prices $C,\beta$, define
$v_{C,\beta}\in\mathbb R^N$, where $N=\sum_jm_j$, by
\begin{equation}
 v_{C,\beta}(j,b)=\frac{f(R_{jb})-f(R'_{jb})}{D_{C,\beta}},\qquad
 D_{C,\beta}=\left(\frac{1+\ell(Q)+\ell(Q')}{T}\right)^{1/2}.
 \label{eq:overview-error-vector}
\end{equation}
We similarly write $v=v_{C,\beta}$ and $D=D_{C,\beta}$ when the query is clear.
The normalized difference is
\[
 \frac{f(Q)-f(Q')}
 {(1+\ell(Q)+\ell(Q'))^{1/2}}
 =T^{-1/2}\sum_{j,b}v(j,b).
\]

\paragraph{Symmetrization.}
We want to condition on $Q,Q'$ to construct a net for the vectors
$v_{C,\beta}$. To retain randomness for the concentration argument
after fixing the samples, we introduce independent random signs.
Independently swapping $R_{jb}$ and $R'_{jb}$ preserves their joint
distribution and the sum $Q+Q'$, but reverses the sign of their
contribution. We can therefore insert independent uniform signs
$\sigma_{jb}\in\{-1,1\}$. Taking expectation over $Q$ in the preceding
inequality yields
\begin{equation}
 \mathbb E_Q\sup_{C,\beta}
 \frac{|f(Q)-f(P)|^2}{1+\ell(P)+\ell(Q)}
 \le \frac1T\mathbb E_{Q,Q'}\mathbb E_\sigma
 \sup_{C,\beta}|\langle\sigma,v_{C,\beta}\rangle|^2.
 \label{eq:overview-symmetrization}
\end{equation}
With $Q,Q'$ fixed, we first bound the variance of the signed sum for
one choice of $C,\beta$. We then apply union bounds over finite nets
of the vectors $v_{C,\beta}$, using chaining to pass to all centers
and prices. The geometric constructions of these nets come later.

\begin{lemma}
\label{lem:median-variance}\label{lem:median-pair}
For every fixed pair of samples $Q,Q'$ and every $C,\beta$,
\[
 \mathbb E_\sigma|\langle\sigma,v_{C,\beta}\rangle|^2
 =\|v_{C,\beta}\|_2^2=O(1).
\]
\end{lemma}

\paragraph{Geometric covers.}
\begin{definition}
\label{def:geometric-net}
For fixed samples $Q,Q'$, an \emph{$\alpha$-net} (or geometric cover)
for $\{v_{C,\beta}:C\in\mathcal C,\beta\in\mathbb R^k\}$ is a finite
set $\mathcal N_\alpha\subseteq\mathbb R^N$ such that
\[
 \forall C\in\mathcal C,\ \beta\in\mathbb R^k,\quad
 \exists u\in\mathcal N_\alpha:\quad
 \|v_{C,\beta}-u\|_2\le\alpha.
\]
\end{definition}

\paragraph{From cover size to coreset size.}
Chaining combines covers at successively finer accuracies. The following
theorem gives the resulting budget.

\begin{theorem}
\label{cor:common-criterion}
Let $\alpha$ range over $[M^{-1/2},1]$. Suppose that for every such
$\alpha$ and every pair of samples $Q,Q'$ with at most $M$ points
each, there is an $\alpha$-net for
$\{v_{C,\beta}:C\in\mathcal C,\beta\in\mathbb R^k\}$ of size at most
$\exp(\widetilde O(b/\alpha^2))$, where $b\ge1$ is independent of $M$.
Then balanced-pair sampling with budget
\begin{equation}
 T=\widetilde O\!\left(k+b\varepsilon^{-2}\right)
 \label{eq:common-budget}
\end{equation}
returns a capacitated $\varepsilon$-coreset of size
$\widetilde O(k+b\varepsilon^{-2})$ with constant probability.
\end{theorem}

We prove the sampling bounds next, then show why the dual-error bound
implies the coreset guarantee.

\subsection{Bounding the sampling error: Lemma~\ref{lem:median-variance} and Theorem~\ref{cor:common-criterion}}
\label{sec:cover-size-proof}

We first use the balance of each sampled pair to bound the variance.
We then combine this bound with geometric covers to control all
choices of centers and prices at once.

The key observation is that the dual cost changes little within each
reference cluster.
\begin{claim}
\label{clm:median-numerator-bound}
For every $C,\beta$ and $x\in P_j$,
$|f(x)-f(a_j)|\le r_x$.
Consequently, for every matched pair,
\begin{equation}
 |f(R_{jb})-f(R'_{jb})|=O(1/T).
 \label{eq:median-pair-bound}
\end{equation}
\end{claim}
\begin{proof}
Each function $x\mapsto\dist(x,c_i)+\beta_i$ is $1$-Lipschitz, as is
their minimum $f$. This gives the first bound. The matched
pairs have equal total weight, so the constant $f(a_j)$ cancels.
Using $m_j=\lceil T\Phi_j\rceil$, we get
\[
 |f(R_{jb})-f(R'_{jb})|
 \le r(R_{jb})+r(R'_{jb})=\frac{2\Phi_j}{m_j}\le\frac{2}{T}.\qedhere
\]
\end{proof}

\begin{proof}[Proof of Lemma~\ref{lem:median-variance}]
By Claim~\ref{clm:median-numerator-bound},
\[
 \sum_{j,b}|f(R_{jb})-f(R'_{jb})|^2
 \le 4\sum_j\frac{\Phi_j^2}{m_j}
 \le \frac4T\sum_j\Phi_j
 =\frac4T.
\]
Since $D^2\ge1/T$, independence and the zero mean of the signs give
\[
 \mathbb E_\sigma|\langle\sigma,v\rangle|^2
 =\|v\|_2^2\le4.
\]
\end{proof}

The variance bound controls one vector $v_{C,\beta}$; we need to control
the signed sums for all vectors simultaneously. Chaining approximates
each vector using successively finer covers and bounds the signed sums
of the differences between successive approximations. Dudley's
inequality combines these bounds into an integral involving the cover
sizes.

\begin{proposition}[Dudley's inequality~{\cite[Section~8.1]{Vershynin2018}}]
\label{prop:dudley}
Let $\mathcal V\subseteq\mathbb R^N$ satisfy $\|v\|_2\le R$ for all
$v\in\mathcal V$.
Let $\mathcal N_\alpha$ be a smallest Euclidean $\alpha$-net for
$\mathcal V$, and let $\sigma\in\{-1,1\}^N$ have independent uniform signs.
For any $0\le a\le R$,
\[
 \mathbb E_\sigma\sup_{v\in\mathcal V}
 |\langle\sigma,v\rangle|^2
 \lesssim Na^2+\left(\int_a^R
 \bigl(\log(2|\mathcal N_\alpha|)\bigr)^{1/2}\,d\alpha\right)^2.
\]
\end{proposition}

\begin{proof}[Proof of Theorem~\ref{cor:common-criterion}]
Fix $Q,Q'$ and write $N=\sum_jm_j$ and $M=2N$.
Since $T\ge k$, we have $N\le T+k\le2T$, and each sample has at most
$M$ points. Put $Z=\sup_{C,\beta}|\langle\sigma,v_{C,\beta}\rangle|$.
We bound $\mathbb E_\sigma Z^2$ using Dudley's inequality.

\paragraph{Chaining.}
We stop at accuracy $a=M^{-1/2}$, leaving only
$O(a\|\sigma\|_2)=O(1)$ error in each signed sum.
Dudley's inequality (Proposition~\ref{prop:dudley}), with $R=2$
and the assumed cover-size bounds, gives
\[
 \mathbb E_\sigma Z^2
 \le\widetilde O\!\left(
 1+b\left(1+\int_a^1\frac{d\alpha}{\alpha}\right)^2\right)
 =\widetilde O(b).
\]

\paragraph{Choosing the budget.}
Cauchy--Schwarz and~\eqref{eq:overview-symmetrization} give
\[
 \begin{aligned}
 \mathbb E_Q\sup_{C,\beta}
 \frac{|f(Q)-f(P)|}{\bigl(1+\ell(P)+\ell(Q)\bigr)^{1/2}}
 &\le\left(\mathbb E_Q\sup_{C,\beta}
 \frac{|f(Q)-f(P)|^2}{1+\ell(P)+\ell(Q)}\right)^{1/2}\\
 &\le\left(\frac1T\mathbb E_{Q,Q'}\mathbb E_\sigma Z^2\right)^{1/2}
 \le\widetilde O((b/T)^{1/2}).
 \end{aligned}
\]
Taking $T=\widetilde O(k+b\varepsilon^{-2})$ with a sufficiently large
constant therefore makes $Q$ an $\varepsilon$-coreset by
Lemma~\ref{lem:dual-error-coreset}.
\end{proof}

Appendix~\ref{sec:general-sampling} records the version of this argument
for the modified costs used later.

\subsection{From dual error to coreset error: Lemma~\ref{lem:dual-error-coreset}}
\label{sec:dual-error-coreset-proof}

We show that the dual-error bound implies that $Q$ is a coreset.
The key idea is to continuously interpolate from $P$ to $Q$, keeping
the centers and loads fixed, and use the dual-error bound to control
how the optimal clustering cost changes.

\begin{lemma}
\label{lem:dual-cost-transfer}
Let $P,Q$ have equal total weight, and let $\opt>0$ denote the optimal
unconstrained $k$-median cost of $P$. Fix centers $C$ and feasible loads
$h$. Suppose that, for every $\beta\in\mathbb R^k$,
\begin{equation}
 |f_{C,\beta}(Q)-f_{C,\beta}(P)|
 \le\varepsilon\sqrt{\opt
 \bigl(\opt+\ell_{C,\beta}(P)+\ell_{C,\beta}(Q)\bigr)}.
 \label{eq:uniform}
\end{equation}
For $0<\varepsilon<1/8$, we have
\[
 |\cost_Q(C,h)-\cost_P(C,h)|
 \le8\varepsilon\,\cost_P(C,h).
\]
\end{lemma}

Applying the lemma to every $C,h$ gives the coreset guarantee whenever
\eqref{eq:uniform} holds uniformly over centers and prices. Under our
normalization $\opt=\Theta(1)$, the expected dual-error bound
\eqref{eq:dual-error-goal} yields this condition with constant probability,
up to a constant factor in $\varepsilon$, by Markov's inequality.
This proves Lemma~\ref{lem:dual-error-coreset} for sufficiently small
$\varepsilon$.

For $t\in[0,1]$, define
\[
 P_t=(1-t)P+tQ,\qquad V(t)=\cost_{P_t}(C,h).
\]
The total weight stays fixed, so the loads remain feasible throughout.
Choose optimal dual prices $\beta_t$ for $P_t$, and write
$f_t=f_{C,\beta_t}$ and $\ell_t=\ell_{C,\beta_t}$.
We will use the following properties of the interpolated cost to prove
the lemma.

\begin{claim}
\label{lem:transport}
The cost $V(t)$ satisfies the following properties:
\begin{enumerate}[label=\textup{(\roman*)},leftmargin=*,itemsep=2pt]
\item $V(t)$ is convex and piecewise linear in $t$.
\item $V'(t)=f_t(Q)-f_t(P)$ wherever $V$ is differentiable.
\item $\ell_t(P_t)\le V(t)$ for every $t\in[0,1]$.
\end{enumerate}
\end{claim}
\begin{proof}
For fixed prices, the dual objective is affine in $t$, so the dual
representation shows that $V(t)$ is convex. Since $P$ and $Q$ have finite
support, $V(t)$ is the value of a finite linear program whose right-hand
side depends affinely on $t$; hence $V(t)$ is piecewise linear.
This proves (i).

For (ii), hold the optimal prices at time $t$ fixed. They remain
feasible at every $s$, so
\[
 V(s)\ge f_t(P_s)-\langle\beta_t,h\rangle
 =V(t)+(s-t)\bigl(f_t(Q)-f_t(P)\bigr).
\]
Dividing by $s-t$ gives a lower bound on the difference quotient for
$s>t$ and an upper bound for $s<t$. At a differentiable point, the
two limits agree, proving (ii).

For (iii), complementary slackness implies that an optimal assignment
uses only centers minimizing distance plus price. Since $\ell_t(x)$
is the smallest distance among these centers, $\ell_t(P_t)\le V(t)$.\qedhere
\end{proof}

\begin{proof}[Proof of Lemma~\ref{lem:dual-cost-transfer}]
Put $s(t)=\min\{t,1-t\}$. Since $P_t\ge s(t)(P+Q)$, property (iii) gives

\[
 s(t)\bigl(\ell_t(P)+\ell_t(Q)\bigr)\le\ell_t(P_t)\le V(t).
\]
Together with (ii) and~\eqref{eq:uniform}, this yields, for $0<t<1$
wherever $V'$ exists,
\[
 |V'(t)|\le\varepsilon\sqrt{\opt
 \left(\opt+\frac{V(t)}{s(t)}\right)}.
\]
Let $M=\max\{V(0),V(1)\}$. By (i), $V(t)\le M$, and we may
integrate its derivative. Since $\opt\le V(0)\le M$,
\[
\begin{aligned}
 |V(1)-V(0)|
 &\le\int_0^1|V'(t)|\,dt\\
 &\le\varepsilon\sqrt{\opt(\opt+M)}
 \int_0^1\frac{dt}{\sqrt{\min\{t,1-t\}}}\\
 &\le4\varepsilon M.
\end{aligned}
\]
If $V(1)\le V(0)$, the bound directly gives
$V(0)-V(1)\le4\varepsilon V(0)$. Otherwise, rearranging
$V(1)-V(0)\le4\varepsilon V(1)$ gives
\[
 V(1)-V(0)\le\frac{4\varepsilon}{1-4\varepsilon}V(0)
 \le8\varepsilon V(0),
\]
since $\varepsilon<1/8$.\qedhere
\end{proof}

\section{\texorpdfstring{$k$-median}{k-median} in Euclidean Space}
\label{sec:median-sharp}

In this section we prove the following coreset bounds for Euclidean $k$-median.

\begin{theorem}[Euclidean median coresets]
\label{thm:median-euclidean}
For every weighted point set $P\subseteq\mathbb R^d$ and $0<\varepsilon<1/2$,
there is a capacitated $\varepsilon$-coreset for $P$ of size
\[
 \widetilde O\!\left(
 k\varepsilon^{-2}\min\{\sqrt{k},\varepsilon^{-1}\}\right).
\]
\end{theorem}

The $k\varepsilon^{-3}$ term is smaller when
$\varepsilon\ge k^{-1/2}$; otherwise, the $k^{3/2}\varepsilon^{-2}$ term is smaller.
We derive these bounds using the framework of Section~\ref{sec:framework}
and the geometric covers in the next lemma. We first show how the lemma
gives the coreset bounds, then prove it in
Subsection~\ref{sec:median-cover-construction}.

\begin{lemma}
\label{lem:median-cover}
Fix two samples $Q,Q'$ with at most $M$ points each.
For every $0<\alpha\le1$, we construct three Euclidean $\alpha$-nets
for the vectors $v_{C,\beta}$ from~\eqref{eq:overview-error-vector}.
The logarithm of the net size is at most, respectively,
\[
\textup{(i) }\widetilde O(k(d+1)),\qquad
\textup{(ii) }\widetilde O(k\alpha^{-4}),\qquad
\textup{(iii) }\widetilde O(k^2+k\alpha^{-2}).
\]
Here $\widetilde O$ hides polylogarithmic factors in $M,k,1/\alpha$.
\end{lemma}

We now use these bounds to conclude the proof of
Theorem~\ref{thm:median-euclidean}.

\begin{proof}[Proof of Theorem~\ref{thm:median-euclidean}]
\leavevmode\par
\begin{enumerate}[label=\textup{(\roman*)},leftmargin=*,itemsep=4pt]
\item For the $k^{3/2}\varepsilon^{-2}$ bound, combine parts (ii) and (iii)
of Lemma~\ref{lem:median-cover} and use
\[
 \min\{k\alpha^{-4},k^2+k\alpha^{-2}\}
 \le k\alpha^{-2}+\min\{k\alpha^{-4},k^2\}
 \lesssim k^{3/2}\alpha^{-2}.
\]
Theorem~\ref{cor:common-criterion}, with $b=k^{3/2}$, gives a coreset
of size $\widetilde O(k^{3/2}\varepsilon^{-2})$.

\item For the $k\varepsilon^{-3}$ bound, we first record an intermediate
dimension-dependent bound. Parts (i) and (ii) of
Lemma~\ref{lem:median-cover} give
\[
 \log|\mathcal N_\alpha|
 \le\widetilde O\!\left(\min\{k(d+1),k\alpha^{-4}\}\right)
 \le\widetilde O\!\left(k\sqrt{d+1}\,\alpha^{-2}\right).
\]
Thus Theorem~\ref{cor:common-criterion} gives a coreset of size
$\widetilde O(k\sqrt{d+1}\,\eta^{-2})$ at error $\eta$.

We now follow the dimension-reduction argument of~\cite{PSSW27}.
Set $\eta=\varepsilon/10$. Part (i) of this proof gives a capacitated
$\eta$-coreset $S$ of size polynomial in $k/\varepsilon$.
Lemma~\ref{lem:terminal-embedding} embeds $S$ into dimension
$d'=O(\eta^{-2}\log(|\supp S|+1))=\widetilde O(\varepsilon^{-2})$
with distortion $1+\eta$. Apply the intermediate bound to the embedded
weighted set with error $\eta$, then return the selected points to
their original locations. The resulting coreset has size
$\widetilde O(k\sqrt{d'+1}\,\eta^{-2})=\widetilde O(k\varepsilon^{-3})$.

The embedding preserves feasible assignments and changes each assignment
cost by at most a factor $1+\eta$. Together with the two coreset
guarantees, this bounds the final cost between
$(1-\eta)^2/(1+\eta)$ and $(1+\eta)^3$ times the original cost,
which gives the required $1\pm\varepsilon$ guarantee.\qedhere
\end{enumerate}
\end{proof}

It remains to prove Lemma~\ref{lem:median-cover}, which we do next.

\subsection{From distance estimates to geometric covers: Lemma~\ref{lem:median-cover}}
\label{sec:median-cover-construction}

Our goal is to construct an $\alpha$-net for the vectors $v_{C,\beta}$
as $C,\beta$ vary. Fix $Q,Q'$ and let $S$ be their sampled points.
Recall that $N=\sum_jm_j$ and
\[
 v_{C,\beta}(j,b)=\frac{f_{C,\beta}(R_{jb})-f_{C,\beta}(R'_{jb})}{D_{C,\beta}},
 \qquad
 D_{C,\beta}=\left(\frac{1+\ell_{C,\beta}(Q)+\ell_{C,\beta}(Q')}{T}\right)^{1/2}.
\]
We follow the organization of the net constructions in
\cite[full version, Appendix~E]{BCPSS24}: reduce to approximating distances to one
center, give a dimension-dependent construction, and then reduce the
dimension to obtain the other bounds. Here we must also account for the
dual prices and the denominator in $v_{C,\beta}$.

For a fixed $C,\beta$, write $v,f,\ell,D$ for these quantities.
Given upper distance estimates $\widehat d_i(x)$, define
$\widehat f(x)=\min_i\{\widehat d_i(x)+\beta_i\}$.
Upper estimates ensure that no center becomes artificially cheap after
adding its price: $\widehat f(x)\ge f(x)$. To bound the error from above,
we can evaluate the estimate at a center minimizing the true dual cost.

By Claim~\ref{clm:median-numerator-bound}, each numerator of $v$ lies in
$[-2/T,2/T]$. Capping the approximate numerators at the same bound
prevents large distance errors from dominating the squared error.
For $a\ge0$, let $\clip(t,[-a,a])$ be the closest point to $t$ in
$[-a,a]$, and put
\begin{equation}
 \widetilde v(j,b)=
 \frac{\clip\bigl(\widehat f(R_{jb})-\widehat f(R'_{jb}),[-2/T,2/T]\bigr)}{D}.
 \label{eq:median-approximate-vector}
\end{equation}
We keep the denominator exact. This gives an intermediate approximation
$\widetilde v$, which still depends on continuous parameters. A final
discretization will produce $\widehat v$ from a finite net. Neither
approximation needs to be induced by an actual center tuple.
The following lemma gives the distance accuracy needed to approximate $v$.

\begin{lemma}
\label{lem:median-clipping-stability}
If $0\le\widehat d_i(x)-\|x-c_i\|\le\alpha r_x+\alpha^2\|x-c_i\|$
for every $x\in S$ and $i\in[k]$, then
$\|\widetilde v-v\|_2\lesssim\alpha$ and $\|\widetilde v\|_2=O(1)$.
\end{lemma}
\begin{proof}
Using a center attaining $f(x)$ with assignment cost $\ell(x)$ gives
$0\le\widehat f(x)-f(x)\le\alpha r_x+\alpha^2\ell(x)$.
Write $E_{jb}$ for the difference between the capped numerator
in~\eqref{eq:median-approximate-vector} and $f(R_{jb})-f(R'_{jb})$.
Capping cannot increase this difference, and both numerators lie in
$[-2/T,2/T]$. Since $r(R_{jb})=r(R'_{jb})=\Phi_j/m_j\le1/T$,
\[
 |E_{jb}|\le\min\left\{\frac4T,
 \frac{2\alpha}{T}+\alpha^2\bigl(\ell(R_{jb})+\ell(R'_{jb})\bigr)\right\},
 \qquad
 |E_{jb}|^2\lesssim\frac{\alpha^2}{T^2}
       +\frac{\alpha^2}{T}\bigl(\ell(R_{jb})+\ell(R'_{jb})\bigr).
\]
The second inequality uses $\min\{a,u+w\}\le u+\min\{a,w\}$ and
$\min\{a,w\}^2\le aw$. Summing over the $N\le2T$ coordinates gives
\[
 \|\widetilde v-v\|_2^2
 =\frac{\sum_{j,b}|E_{jb}|^2}{D^2}
 \lesssim\alpha^2\frac{N/T+\ell(Q)+\ell(Q')}{1+\ell(Q)+\ell(Q')}
 \lesssim\alpha^2.
\]
Also, the cap and $D^2\ge1/T$ give
$\|\widetilde v\|_2^2\le4N/T=O(1)$.\qedhere
\end{proof}

Thus we need distance estimates with additive error $O(\alpha r_x)$
and relative error $O(\alpha^2)$. We construct them one center at a time.
Each estimate will have the form $\widehat d(x)=\max\{u,b(x)\}+e(x)$,
where $(b,e)$ belongs to a finite collection and $u\ge0$ is a scalar.
Keeping $u$ free allows centers arbitrarily far from the sample; we
will handle it together with the dual prices.

\begin{lemma}
\label{lem:median-single-center}
For $0<\alpha<1/2$, there are three finite collections $\mathcal B$
of pairs of nonnegative vectors $(b,e)$ on $S$. For each collection
and every $c\in\mathbb R^d$, some $(b,e)\in\mathcal B$ and $u\ge0$ satisfy
\begin{equation}
 0\le\max\{u,b(x)\}+e(x)-\|x-c\|
 \le\alpha r_x+\alpha^2\|x-c\|\qquad(x\in S).
 \label{eq:median-single-center-error}
\end{equation}
Their logarithmic sizes are, respectively,
$\textup{(i) }\widetilde O(d+1)$,
$\textup{(ii) }\widetilde O(\alpha^{-4})$, and
$\textup{(iii) }\widetilde O(k+\alpha^{-2})$.
Here $\widetilde O$ hides polylogarithmic factors in $M,k,1/\alpha$.
\end{lemma}

After the finite choices are fixed, we must still cover vectors depending
on the prices, distance floors, and normalization. The following common
lemma handles these parameters. Its key point is that scalar normalization
preserves the linear space containing each family of affine vectors.

\begin{lemma}[Affine-arrangement covering]\label{lem:affine}
At each of $M$ points, select one of at most $K$ affine expressions in
$p$ shared real parameters. Suppose the selections, including ties, are
determined by comparisons at each point and at most $MK^2$ additional
affine tests. Apply a fixed linear map to $N$ coordinates, optionally cap
each coordinate to a fixed interval, and multiply by an arbitrary
query-dependent scalar. For $\alpha>0$, the resulting vectors of norm at
most $R$ have a Euclidean $\alpha$-net $\mathcal N$ with
\begin{equation}\label{eq:affine-cover}
 \log|\mathcal N|
 \lesssim(p+1)\log\bigl((M+N+1)(K+1)(1+R/\alpha)\bigr).
\end{equation}
\end{lemma}
\begin{proof}
The selections are fixed by the signs of $O(MK^2)$ affine expressions.
For $H$ affine tests in $p$ variables, the number of realizable sign
patterns, including zero signs, is at most
$\sum_{i=0}^p2^i\binom Hi\le(1+2H)^p$.
To see the first bound, add the hyperplanes one at a time: each new
hyperplane creates at most twice as many new patterns as the preceding
hyperplanes induce on it. Induction on $H$ and $p$ gives the sum.
Thus the selections have $((M+1)(K+1))^{O(p)}$ possible patterns.

Fix one pattern. The selected values, and hence their image under the
fixed linear map, are affine in the parameter vector $\theta\in\R^p$.
Capping adds at most $2N$ affine tests, with at most $(N+1)^{O(p)}$
patterns. On each resulting parameter range the capped vector has the
form $A\theta+b$. Every scalar multiple of this vector lies in
$\operatorname{span}(b,\text{columns of }A)$, a fixed linear space of
dimension at most $p+1$. This remains true even when the scalar depends
on information not determined by $\theta$.

The vectors of norm at most $R$ therefore lie in a ball in that space.
A maximal $\alpha$-separated subset covers the ball and has at most
$(1+2R/\alpha)^{p+1}$ points: disjoint balls of radius $\alpha/2$
about its points fit inside the ball of radius $R+\alpha/2$.
Taking the union of these nets over both sets of sign patterns proves
\eqref{eq:affine-cover}.\qedhere
\end{proof}

We can now combine the single-center estimates and discretize their
remaining parameters to prove the cover bound.

\begin{proof}[Proof of Lemma~\ref{lem:median-cover}]
Apply Lemma~\ref{lem:median-single-center} at accuracy a sufficiently
small constant multiple of $\alpha$, independently for each center.
The resulting estimates give $\|\widetilde v-v\|_2\le\alpha/2$ by
Lemma~\ref{lem:median-clipping-stability}.

Fix a choice of the vectors $(b_i,e_i)$ for all $k$ centers. At each sampled point,
\[
 \widehat f(x)=\min_i\{\max\{u_i,b_i(x)\}+e_i(x)+\beta_i\}
\]
selects one of the $2k$ affine expressions
$u_i+e_i(x)+\beta_i$ and $b_i(x)+e_i(x)+\beta_i$ in the parameters
$(u_1,\ldots,u_k,\beta_1,\ldots,\beta_k)$.
Comparing these expressions fixes every selected value. Weighted pair
differences are then affine in the same parameters, and capping adds
only two affine tests per coordinate.

Apply Lemma~\ref{lem:affine} with $2k$ parameters, $2k$ candidate
expressions per sampled point, and the fixed linear map taking weighted
pair differences. The capping intervals are $[-2/T,2/T]$, and the scalar
is $1/D$. By Lemma~\ref{lem:median-clipping-stability}, the relevant
vectors have norm $O(1)$. Thus the common lemma gives an $\alpha/2$-net
of logarithmic size $O(k\log(2Mk/\alpha))$ for each fixed choice of
$(b_i,e_i)$. In particular, we need not approximate $D$ or the assignment costs.
Taking the union over all choices gives a finite net.
For each fixed $C,\beta$, it contains a vector $\widehat v$ with
\[
 \|\widehat v-v\|_2
 \le\|\widehat v-\widetilde v\|_2
   +\|\widetilde v-v\|_2\le\alpha.
\]
It remains to count the choices. There are $|\mathcal B|^k$ choices of
$(b_i,e_i)_{i\in[k]}$. For each, Lemma~\ref{lem:affine} gives logarithmic
net size $O(k\log(2Mk/\alpha))$, since the samples have $O(M)$ endpoints
and pair coordinates. Thus the total logarithmic size is
$k\log|\mathcal B|+O(k\log(2Mk/\alpha))$.
The three bounds in Lemma~\ref{lem:median-single-center} therefore give
parts (i)--(iii) of Lemma~\ref{lem:median-cover}.\qedhere
\end{proof}

\subsection{Single-center nets in fixed dimension}
\label{sec:median-fixed-dimension}

We begin with the dimension-dependent construction. A ball in
$\mathbb R^d$ of radius $s$ has a Euclidean $t$-net of size at most
$(1+2s/t)^d$. We use these ball nets at finitely many scales, with one
free scalar to cover the gaps between scales.

\begin{lemma}\label{lem:euclidean-distance-nets}
Let $S\subseteq\R^d$ contain $M\ge1$ points and let $0<\rho<1/2$.
There is a finite collection $\mathcal B$ of vectors on $S$, with
$\log|\mathcal B|=\widetilde O(d+1)$, such that every center $c$
admits $b\in\mathcal B$ and $u\ge0$ satisfying
\[
 \|x-c\|\le\max\{u,b(x)\}\le(1+\rho)\|x-c\|
 \qquad(x\in S).
\]
Only logarithms of $M$ and $1/\rho$ are suppressed.
\end{lemma}
\begin{proof}
\emph{Construction.}
For each $y\in S$ and each nonzero distance $L=\|y-z\|$, $z\in S$,
choose the distance range $[\rho L/4,4L/\rho]$. Retain every geometric
scale $s=2^t$, $t\in\mathbb Z$, whose interval $[s,2s]$ meets one of
these ranges. At each retained scale, take a $(\rho s/4)$-net of
$B(y,2s)$. For each point $\widehat c$ in this ball net, include the
vector $b(x)=\|x-\widehat c\|+\rho s/4$ in $\mathcal B$.
Also include the two vectors $\|x-y\|$ and
$b_y(x)=(1+\rho/4)\|x-y\|$ for each $y\in S$.

\emph{Approximation error.}
Fix a center $c$ and let $y\in S$ be nearest to it, so
$\dist(c,S)=\|y-c\|$. If $c=y$, the exact distance vector works with
$u=0$. Otherwise there are two cases.

If $\dist(c,S)$ lies in a chosen distance range for $y$, the scale
$s$ with $s\le\dist(c,S)<2s$ was retained. Its ball net contains
$\widehat c$ within $\rho s/4$ of $c$. The corresponding vector satisfies
\[
 \|x-c\|\le b(x)\le\|x-c\|+\rho s/2
 \le(1+\rho)\|x-c\|,
\]
because $\|x-c\|\ge\dist(c,S)\ge s$. Again take $u=0$.

If $\dist(c,S)$ lies in none of the chosen distance ranges for $y$,
every sampled point satisfies either
$\|x-y\|<\rho\dist(c,S)/4$ or $\|x-y\|>4\dist(c,S)/\rho$.
Use $b_y$ and choose $u=(1+\rho/4)\dist(c,S)$.
For a near point, the maximum is $u$, and
$\dist(c,S)\le\|x-c\|\le(1+\rho/4)\dist(c,S)$.
For a far point, the maximum is $b_y(x)$, and
\[
 (1-\rho/4)\|x-y\|\le\|x-c\|\le(1+\rho/4)\|x-y\|.
\]
In both cases the estimate is an upper bound with relative factor at most
$(1+\rho/4)/(1-\rho/4)\le1+\rho$.

\emph{Counting the choices.}
For each ordered pair of sampled points, we retain $O(\log(1/\rho))$
scales. Thus there are $O(M^2\log(1/\rho))$ ball nets, each with at most
$(1+16/\rho)^d$ points, and two additional vectors per $y$.
Thus $\log|\mathcal B|=O(\log(M+1)+(d+1)\log(1/\rho))$.\qedhere
\end{proof}

\begin{proof}[Proof of Lemma~\ref{lem:median-single-center}, part (i)]
Apply Lemma~\ref{lem:euclidean-distance-nets} to $S$ with $\rho=\alpha^2$,
and set $e(x)=0$. The estimate $\max\{u,b(x)\}$ has relative error
at most $\alpha^2$, so it satisfies~\eqref{eq:median-single-center-error}.
The logarithmic size is $\widetilde O(d+1)$.\qedhere
\end{proof}

\subsection{Dimension-independent nets}
\label{sec:median-dimension-free-nets}

For the other two bounds, we apply the preceding construction in a
smaller space. The following projection lemma lets us retain any
fixed initial subspace and add only a few sampled directions.
Let $\Pi_V$ denote orthogonal projection onto $V$.

\begin{lemma}[Projection lemma~{\cite[full version, Lemma~E.6]{BCPSS24}}]
\label{lem:median-projection}
For every center $c$, subspace $V_0$, and $0<\tau<1/2$, there is a
subspace $V$ spanned by $V_0$ and at most $1+\lceil\tau^{-2}\rceil$
points of $S$, including a point nearest to $c$, such that
\[
 |\langle x-\Pi_Vx,c-\Pi_Vc\rangle|
 \le\tau\|x-\Pi_Vx\|\dist(c,S)
 \qquad(x\in S).
\]
\end{lemma}
\begin{proof}
Choose $y\in S$ nearest to $c$ and start with
$V=\operatorname{span}(V_0,y)$. While a point $x$ violates the desired
inequality, enlarge $V$ to include it. Each addition decreases
$\|c-\Pi_Vc\|^2$ by
\[
 \frac{|\langle x-\Pi_Vx,c-\Pi_Vc\rangle|^2}
 {\|x-\Pi_Vx\|^2}>\tau^2\dist(c,S)^2.
\]
Initially $\|c-\Pi_Vc\|^2\le \dist(c,S)^2$, so there are fewer than
$\tau^{-2}$ additions. If $\dist(c,S)=0$, the initial subspace already contains
$c$ and no addition is needed.\qedhere
\end{proof}

\paragraph{Projected distances.}
Fix $V_0$ and apply Lemma~\ref{lem:median-projection} to a center $c$.
Put $p_V(x)=\|x-\Pi_Vx\|$ and define
\[
 d_V(x)^2=\|\Pi_Vx-\Pi_Vc\|^2+p_V(x)^2+\|c-\Pi_Vc\|^2.
\]
Compared with $\|x-c\|^2$, this omits just the cross term between
the two perpendicular components. The projection lemma and
$\dist(c,S)\le\|x-c\|$ give
\[
 |d_V(x)^2-\|x-c\|^2|\le2\tau p_V(x)\|x-c\|,
 \qquad |d_V(x)-\|x-c\||\le2\tau p_V(x).
\]
The last inequality follows by dividing by $d_V(x)+\|x-c\|$ when
$\|x-c\|>0$; when $x=c$, both distances are zero.

We can realize $d_V(x)$ as the Euclidean distance between
\[
 (\Pi_Vx,p_V(x),0)\quad\text{and}\quad
 (\Pi_Vc,0,\|c-\Pi_Vc\|)
\]
in $\dim V+2$ dimensions.
For fixed $V$, the first vector depends only on $x$.
Apply Lemma~\ref{lem:euclidean-distance-nets} with $\rho=\alpha^2/2$.
It supplies a finite collection of vectors $b$ such that an appropriate
$b$ and $u\ge0$ satisfy
$d_V(x)\le\max\{u,b(x)\}\le(1+\alpha^2/2)d_V(x)$ for all $x\in S$.
Adding the projection error gives the upper estimate
\begin{equation}
 \widehat d(x)=\max\{u,b(x)\}+2\tau p_V(x),
 \qquad
 0\le\widehat d(x)-\|x-c\|
 \le6\tau p_V(x)+\frac{\alpha^2}{2}\|x-c\|.
 \label{eq:median-projection-error}
\end{equation}

\paragraph{Counting the choices.}
Although the chosen subspace $V$ depends on $c$, it is generated by
$V_0$ and only $O(\tau^{-2})$ sampled points. Hence only finitely many
subspaces can occur: there are at most $(|S|+1)^{O(\tau^{-2})}$ choices.
For each subspace, the preceding distance construction has logarithmic
size $\widetilde O(\dim V_0+\tau^{-2})$.
Taking their union gives the same logarithmic bound for the pairs
$(b,e)$, where $e(x)=2\tau p_V(x)$.
We now choose $V_0$ and $\tau$ to obtain the two remaining estimates.

\begin{proof}[Proof of Lemma~\ref{lem:median-single-center}, parts (ii) and (iii)]
\leavevmode\par
\textup{(ii)} Set $V_0=\{0\}$. The subspace $V$ contains a sampled point $y$
nearest to $c$, so
$p_V(x)\le\|x-y\|\le\|x-c\|+\|y-c\|\le2\|x-c\|$.
Taking $\tau=\alpha^2/24$
in~\eqref{eq:median-projection-error} gives
$0\le\widehat d(x)-\|x-c\|\le\alpha^2\|x-c\|$.
The logarithmic size is $\widetilde O(\tau^{-2})
=\widetilde O(\alpha^{-4})$.

\medskip\noindent
\textup{(iii)} Set $V_0=\operatorname{span}\{a_1,\ldots,a_k\}$.
For $x\in P_j$, we now have $p_V(x)\le\|x-a_j\|=r_x$.
Taking $\tau=\alpha/6$
in~\eqref{eq:median-projection-error} gives
$0\le\widehat d(x)-\|x-c\|\le\alpha r_x+\alpha^2\|x-c\|$.
The logarithmic size is $\widetilde O(k+\alpha^{-2})$.
Including the reference centers thus permits a coarser projection
accuracy, at the cost of at most $k$ additional dimensions.\qedhere
\end{proof}

\section{\texorpdfstring{$k$-median}{k-median} in doubling metrics}
\label{sec:median-doubling}\label{sec:metrics}

In this section we prove a coreset bound for capacitated $k$-median
in doubling metrics. A metric space $(X,\dist)$ has \emph{doubling
dimension} at most $q$ if every ball can be covered by at most $2^q$
balls of half its radius~\cite{HPM06}. The assumption is on the ambient
space $X$, from which both input points and query centers are drawn.

\begin{theorem}
\label{thm:median-doubling}
For every finite weighted point set $P$ in a metric space of doubling
dimension at most $q$ and $0<\varepsilon<1/2$, there is a capacitated
$\varepsilon$-coreset for $P$ of size
$\widetilde O(kq\varepsilon^{-2})$.
Only polylogarithmic factors in $k,q,1/\varepsilon$ are suppressed.
\end{theorem}

The same weighted subset works for all center tuples in $X^k$ and all
feasible prescribed loads. We use the median sampler and error vectors
from Section~\ref{sec:framework}, with no modification to the costs.
As in the dimension-dependent Euclidean construction, we approximate
distances to one center by nets of metric balls. Doubling dimension
bounds their sizes; the treatment of dual prices and normalization is
unchanged.

\begin{lemma}
\label{lem:doubling-median-cover}
For fixed samples $Q,Q'$ with at most $M$ sampled points each and
$0<\alpha\le1$, the vectors $v_{C,\beta}$
in~\eqref{eq:overview-error-vector}, for $C\in X^k$ and
$\beta\in\mathbb R^k$, have an $\alpha$-net $\mathcal N_\alpha$ with
\[
 \log|\mathcal N_\alpha|
 =O\!\left(kq\log\frac{2Mk}{\alpha}\right).
\]
\end{lemma}

\begin{proof}[Proof of Theorem~\ref{thm:median-doubling}]
The cover bound in Lemma~\ref{lem:doubling-median-cover} satisfies
Theorem~\ref{cor:common-criterion} with $b=kq$, since
$\alpha\le1$. Balanced-pair sampling with budget
$T=\widetilde O(kq\varepsilon^{-2})$ therefore returns a
capacitated $\varepsilon$-coreset with constant probability.
Its size is $O(T)$ by Proposition~\ref{prop:invariants}.\qedhere
\end{proof}

We first construct distance estimates for a single center. Iterating
the doubling property shows that a ball of radius $s$ has a $t$-cover
of size at most $(2s/t)^q$, for $0<t\le s$: repeatedly halve the radius
until it is at most $t$, and take the centers of the resulting balls.
We use these ball covers at finitely many geometric scales.

\begin{lemma}
\label{lem:doubling-distance-nets}
Let $S\subseteq X$ contain $m\ge1$ points and let $0<\rho<1/2$.
There is a finite family $\mathcal B$ of nonnegative vectors on $S$,
with $\log|\mathcal B|=O(q\log(2m/\rho))$, such that
every $c\in X$ admits $b\in\mathcal B$ and $u\ge0$ satisfying
\[
 \dist(x,c)\le\max\{u,b(x)\}\le(1+\rho)\dist(x,c)
 \qquad(x\in S).
\]
\end{lemma}
\begin{proof}
Use the construction of Lemma~\ref{lem:euclidean-distance-nets},
replacing Euclidean distances by $\dist$. For completeness, its choices
are as follows. For each $y\in S$ and each nonzero $L=\dist(y,z)$,
$z\in S$, retain the geometric scales $s=2^t$, $t\in\mathbb Z$,
whose intervals $[s,2s]$ meet $[\rho L/4,4L/\rho]$.
At each scale, cover $B(y,2s)$ within distance $\rho s/4$ using at most
$(16/\rho)^q$ points. Each such point $\widehat c$ gives the vector
$b(x)=\dist(x,\widehat c)+\rho s/4$.
Also include $b(x)=\dist(x,y)$ and
$b_y(x)=(1+\rho/4)\dist(x,y)$ for every $y\in S$.

Fix a center $c$ and let $y\in S$ be nearest to it.
If $c=y$, the exact vector works with $u=0$.
If $\dist(c,S)$ lies in a chosen distance range, a retained scale
satisfies $s\le\dist(c,S)<2s$. Its ball cover contains a point
$\widehat c$ within $\rho s/4$ of $c$, so
\[
 \dist(x,c)\le b(x)\le\dist(x,c)+\rho s/2
 \le(1+\rho)\dist(x,c).
\]
Here the last inequality uses $\dist(x,c)\ge\dist(c,S)\ge s$.
Take $u=0$.

Otherwise every $x\in S$ satisfies either
$\dist(x,y)<\rho\dist(c,S)/4$ or
$\dist(x,y)>4\dist(c,S)/\rho$.
Use $b_y$ and $u=(1+\rho/4)\dist(c,S)$.
For a near point the maximum is $u$, while
$\dist(c,S)\le\dist(x,c)\le(1+\rho/4)\dist(c,S)$.
For a far point the maximum is $b_y(x)$, while
\[
 (1-\rho/4)\dist(x,y)\le\dist(x,c)
 \le(1+\rho/4)\dist(x,y).
\]
Thus the estimate is an upper bound with relative factor at most
$(1+\rho/4)/(1-\rho/4)\le1+\rho$.
All these comparisons use only the triangle inequality.

There are $O(m^2\log(1/\rho))$ ball covers, each of size at most
$(16/\rho)^q$, and two additional vectors per sampled point.
Taking the logarithm gives the asserted bound.\qedhere
\end{proof}

\begin{proof}[Proof of Lemma~\ref{lem:doubling-median-cover}]
Fix $Q,Q'$ and let $S$ be their sampled points, so $|S|\le2M$.
For each center, apply Lemma~\ref{lem:doubling-distance-nets} with
$\rho=\alpha^2/16$ to obtain
$\widehat d_i(x)=\max\{u_i,b_i(x)\}$.
For a fixed query, write $v,f,\ell,D$ for the quantities from
Section~\ref{sec:framework}, and define
\[
 \widehat f(x)=\min_i\{\widehat d_i(x)+\beta_i\},\qquad
 \widetilde v(j,b)=
 \frac{\clip(\widehat f(R_{jb})-\widehat f(R'_{jb}),[-2/T,2/T])}{D}.
\]
We keep the true denominator
$D=((1+\ell(Q)+\ell(Q'))/T)^{1/2}$.

\emph{Approximation error.}
The upper distance estimates give $0\le\widehat f-f\le\rho\ell$.
Let $E_{jb}$ be the error in the capped numerator.
Claim~\ref{clm:median-numerator-bound} puts the true numerator in the
same interval, so capping cannot increase its error. Consequently,
\[
 |E_{jb}|\le\min\{4/T,\rho\bigl(\ell(R_{jb})+\ell(R'_{jb})\bigr)\},\qquad
 |E_{jb}|^2\le\frac{4\rho}{T}\bigl(\ell(R_{jb})+\ell(R'_{jb})\bigr).
\]
Summing and dividing by $D^2$ gives
\[
 \|\widetilde v-v\|_2^2
 \le4\rho\frac{\ell(Q)+\ell(Q')}{1+\ell(Q)+\ell(Q')}
 \le4\rho=\frac{\alpha^2}{4}.
\]
Also, the cap and $N\le2T$ give $\|\widetilde v\|_2^2\le4N/T\le8$.
This is the same argument as Lemma~\ref{lem:median-clipping-stability};
no Euclidean structure is needed.

\emph{Counting the net.}
Fix the $k$ vectors $b_i$. The approximate dual cost at each sampled
point selects among the $2k$ affine expressions
$u_i+\beta_i$ and $b_i(x)+\beta_i$.
Weighted pair differences and capping therefore satisfy
Lemma~\ref{lem:affine}, with $2k$ parameters.
That lemma supplies an $\alpha/2$-net for the bounded vectors
$\widetilde v$, of logarithmic size $O(k\log(2Mk/\alpha))$.
It allows the exact normalizing scalar $D$, so the assignment costs
need not be discretized.

Take the union over all $|\mathcal B|^k$ choices of $(b_1,\ldots,b_k)$.
Every $v$ is within $\alpha/2$ of its intermediate vector and another
$\alpha/2$ of this finite net. Its logarithmic size is
\[
 k\log|\mathcal B|+O\!\left(k\log\frac{2Mk}{\alpha}\right)
 =O\!\left(kq\log\frac{2Mk}{\alpha}\right).\qedhere
\]
\end{proof}

\section{\texorpdfstring{$k$-median}{k-median} in metrics of bounded pseudodimension}
\label{sec:median-pseudodimension}

In this section we replace the doubling assumption by a bound on the
pseudodimension of the distance functions. The sampling framework and
the passage from distance estimates to geometric covers remain unchanged.
The only new step is to count rounded distance vectors using the
Sauer--Shelah lemma.

\begin{definition}[Distance pseudodimension]
The distance pseudodimension of $(X,\dist)$ is the VC dimension of
\[
 \left\{\{(x,t)\in X\times\mathbb R:\dist(x,c)\le t\}:c\in X\right\}.
\]
Equivalently, it is the largest $m$ for which points $x_1,\ldots,x_m$
and thresholds $t_1,\ldots,t_m$ admit all $2^m$ truth patterns of
$\dist(x_i,c)\le t_i$ as $c$ varies.
\end{definition}

The thresholds may differ between points. This is the pseudodimension
of the real-valued distance functions, rather than an assumption about
balls with one common radius.

\begin{theorem}
\label{thm:median-pseudodimension}
For every finite weighted point set $P$ in a metric space of distance
pseudodimension at most $q$ and $0<\varepsilon<1/2$, there is a
capacitated $\varepsilon$-coreset for $P$ of size
$\widetilde O(kq\varepsilon^{-2})$.
\end{theorem}

As before, the guarantee holds simultaneously for every center tuple
in $X^k$ and every feasible prescribed load. The following lemma supplies
the single-center estimates needed by the framework.

\begin{lemma}
\label{lem:pseudodimension-distance-nets}
Let $S\subseteq X$ contain $m\ge1$ points and let $0<\rho<1/2$.
There is a finite family $\mathcal B$ of nonnegative vectors on $S$,
with $\log|\mathcal B|=O(q\log(2m/\rho))$, such that every
$c\in X$ admits $b\in\mathcal B$ and $u\ge0$ satisfying
\[
 \dist(x,c)\le\max\{u,b(x)\}\le(1+\rho)\dist(x,c)
 \qquad(x\in S).
\]
\end{lemma}

\begin{proof}[Proof of Theorem~\ref{thm:median-pseudodimension}]
Fix samples $Q,Q'$ with at most $M$ sampled points each. Apply
Lemma~\ref{lem:pseudodimension-distance-nets} to their sampled points
with $\rho=\alpha^2/16$. The proof of
Lemma~\ref{lem:doubling-median-cover} uses only the single-center
estimates and their count, so it applies without change. It gives an
$\alpha$-net for the vectors in~\eqref{eq:overview-error-vector} with
\[
 \log|\mathcal N_\alpha|
 =O\!\left(kq\log\frac{2Mk}{\alpha}\right).
\]
Theorem~\ref{cor:common-criterion}, with $b=kq$, therefore gives
the claimed size using balanced-pair sampling with constant success
probability.\qedhere
\end{proof}

We use the same finite selection of scales as before. At a chosen scale,
we round each relevant distance upward. Pseudodimension bounds how many
rounded vectors can arise, even though the center can vary over all of $X$.

\begin{proof}[Proof of Lemma~\ref{lem:pseudodimension-distance-nets}]
Put $\gamma=\rho/16$. For each $y\in S$ and nonzero distance
$L=\dist(y,z)$, $z\in S$, retain the geometric scales $s=2^t$ whose
intervals $[s,2s]$ meet $[\gamma L,L/\gamma]$.
There are $O(m^2\log(1/\gamma))$ choices of $y,s$.
Also include the vectors $\dist(x,y)$ and
$(1+\gamma)\dist(x,y)$ for every $y$.

\emph{Rounding at a chosen scale.}
Fix $y,s$ and consider centers whose nearest point in $S$ is $y$ and
whose distance to $y$ lies in $[s,2s)$.
For points with $\dist(x,y)\le s/\gamma$, their distances to such a
center lie in $[s,3s/\gamma]$. Round each distance upward to the first
threshold $s(1+\gamma)^h$, $h\ge0$, that is at least that distance.
Use thresholds through the first one at least $3s/\gamma$.
For the remaining points, set the vector entry to
$(1+2\gamma)\dist(x,y)$, independently of the center.
Include all vectors obtained this way in $\mathcal B$.

On the near points, rounding gives an upper estimate within a factor
$1+\gamma$. On the far points, $\dist(y,c)<2s<2\gamma\dist(x,y)$,
so the triangle inequality gives
\[
 (1-2\gamma)\dist(x,y)\le\dist(x,c)
 \le(1+2\gamma)\dist(x,y).
\]
Thus the whole vector is an upper estimate with relative factor at most
$(1+2\gamma)/(1-2\gamma)\le1+\rho$; take $u=0$.

\emph{Centers between the chosen ranges.}
Now fix any center $c$ and a nearest point $y\in S$.
If $c=y$, its exact distance vector works. If $\dist(c,S)$ lies in a
chosen range, the preceding construction applies at a retained scale
$s\le\dist(c,S)<2s$.
Otherwise every point has either
$\dist(x,y)<\gamma\dist(c,S)$ or
$\dist(x,y)>\dist(c,S)/\gamma$.
Use $b(x)=(1+\gamma)\dist(x,y)$ and
$u=(1+\gamma)\dist(c,S)$.
For a near point the maximum is $u$ and the true distance lies between
$\dist(c,S)$ and $(1+\gamma)\dist(c,S)$.
For a far point the maximum is $b(x)$ and the true distance lies between
$(1-\gamma)\dist(x,y)$ and $(1+\gamma)\dist(x,y)$.
The relative factor is therefore at most
$(1+\gamma)/(1-\gamma)\le1+\rho$.

\emph{Counting the vectors.}
At a fixed $y,s$, there are $G=O(\gamma^{-1}\log(1/\gamma))$
thresholds. The rounded vector is determined by at most $mG$ tests
of the form $\dist(x,c)\le t$; the far-point entries are fixed.
By the Sauer--Shelah lemma~\cite{sauer}, a class of VC dimension at most
$q$ has at most $\sum_{i=0}^{\min\{q,mG\}}\binom{mG}{i}$ truth patterns
on these tests. This is at most $(mG+1)^{q+1}$.
Taking the union over the choices of $y,s$ and the $2m$ additional
vectors yields
$\log|\mathcal B|=O(q\log(2m/\gamma))
=O(q\log(2m/\rho))$.\qedhere
\end{proof}

\section{\texorpdfstring{$(k,z)$-clustering}{(k,z)-clustering}}
\label{sec:powers}

In this section we extend the balanced-pair construction to every fixed
integer $z\ge2$, including $k$-means when $z=2$. Most of the work follows the arguments from the previous sections. For doubling dimension and pseudo-dimension, once the framework is in place there is no difference in either net construction aside from a small rescaling of the parameters. 
We therefore focus on the Euclidean setting and give the corresponding doubling-dimension and pseudodimension bounds at the end of the section.

\begin{theorem}[Euclidean coresets for integer powers]
\label{thm:power-high-precision}
For every weighted point set $P\subseteq\mathbb R^d$, fixed integer
$z\ge2$, and $0<\varepsilon<1/2$, there is a capacitated
$\varepsilon$-coreset for $P$ of size
\[
 \widetilde O_z\!\left(
 k\varepsilon^{-z}\min\{k,\,\varepsilon^{-2}\}\right).
\]
\end{theorem}

The
$k\varepsilon^{-(z+2)}$ bound is smaller when $\varepsilon\ge k^{-1/2}$,
and the $k^2\varepsilon^{-z}$ bound is smaller otherwise.
For $k$-means specifically, the bounds are
$\widetilde O(k\varepsilon^{-2}\min\{k,\varepsilon^{-2}\})$.

The net constructions follow the same steps as for $k$-median:
approximate distances to each center, use them to approximate the error
vectors, and count the possible approximations. The additional difficulty
is that power costs induce a greater variance within a reference cluster. 
We first modify the costs of sufficiently distant centers; this changes every
assignment cost by only a small relative error and lets us bound the
variance. We state the needed bounds and derive the theorem before
proving them.

\paragraph{Reference clustering and sampling.}
Choose an $O_z(1)$-approximate reference clustering $A=(a_1,\ldots,a_k)$
for the unconstrained power-$z$ objective. Such a solution can be chosen
from the input: in each cluster, replace its center by a point whose cost
to that center is at most the cluster average. The inequality
$(u+v)^z\le2^{z-1}(u^z+v^z)$ bounds the increase by $2^z$.
Assign each point to its nearest reference center and put
$r(x)=r_x=\|x-a_j\|$, $n_j=\mathbf 1(P_j)$, and $\Phi_j=(r^z)(P_j)$.
Retain zero-cost clusters exactly as before. If their union is all of $P$,
it is already an exact coreset; otherwise rescale distances so that
$\sum_j\Phi_j=1$. Every feasible clustering of $P$ then costs
$\Omega_z(1)$.

Apply Lemma~\ref{lem:pair-decomposition} to $r_x^z$ and run the sampler
with $m_j=\lceil T\Phi_j\rceil$, where $T\ge k$.
It preserves each cluster's mass and power cost and satisfies
$\mathbb E Q=P$. For two independent samples $Q,Q'$, write
$R_{jb}=(n_j/m_j)B_{jb}$ and $R'_{jb}=(n_j/m_j)B'_{jb}$ as before.
In particular,
\[
 (r^z)(R_{jb})=(r^z)(R'_{jb})=\frac{\Phi_j}{m_j}\le\frac1T,
 \qquad \sum_{j,b}\frac{\Phi_j}{m_j}=1,
 \qquad |\supp Q|=O(T).
\]

\paragraph{Modified assignment costs.}
Fix $0<\eta<1/2$, to be chosen proportional to $\varepsilon$.
For $x\in P_j$, write $d_i(x)=\|x-c_i\|$ and
$A_{ij}=\|a_j-c_i\|^z$, and define
\begin{equation}
 L_i(x)=
 \begin{cases}
 d_i(x)^z,&\eta^z A_{ij}\le r_x^z,\\
 A_{ij},&\eta^z A_{ij}>r_x^z.
 \end{cases}
 \label{eq:power-truncation}
\end{equation}
Thus we use the reference center's cost when $c_i$ is far from $a_j$
compared with $r_x$. This modification is only for the analysis;
the sampler still balances the original costs $r_x^z$. The difference is captured in the following lemma.

\begin{lemma}
\label{lem:power-truncation}
For every $x\in P_j$ and $i\in[k]$, the costs
in~\eqref{eq:power-truncation} satisfy
$|L_i(x)-d_i(x)^z|\lesssim_z\eta d_i(x)^z$ and
$|L_i(x)-A_{ij}|\lesssim_z\eta^{1-z}r_x^z$.
\end{lemma}

Define the dual cost and assignment cost by
\[
 f_{C,\beta}(x)=\min_i\{L_i(x)+\beta_i\},\qquad
 \ell_{C,\beta}(x)=\min_{i:L_i(x)+\beta_i=f_{C,\beta}(x)}L_i(x).
\]
The duality and transfer arguments of Section~\ref{sec:framework}
apply to these nonnegative assignment costs as well. For fixed samples,
define the error vectors by
\begin{equation}
 v_{C,\beta}(j,b)=\frac{f_{C,\beta}(R_{jb})-f_{C,\beta}(R'_{jb})}{D_{C,\beta}},
 \qquad
 D_{C,\beta}=\left(
 \frac{1+\ell_{C,\beta}(Q)+\ell_{C,\beta}(Q')}{T\eta^{z-2}}
 \right)^{1/2}.
 \label{eq:power-normalized-class}
\end{equation}
Compared with~\eqref{eq:overview-error-vector}, the denominator includes
an additional factor $\eta^{-(z-2)/2}$. The next lemma shows that this
keeps the variance bounded; at $z=2$, the factor is one.

\begin{lemma}[Variance bound]
\label{lem:power-variance}
For every fixed $Q,Q'$ and every $C,\beta$, we have
$\mathbb E_\sigma|\langle\sigma,v_{C,\beta}\rangle|^2
=\|v_{C,\beta}\|_2^2=O_z(1)$.
\end{lemma}

\begin{lemma}[Geometric covers for integer powers]
\label{lem:power-fine-cover}
For fixed samples $Q,Q'$ with at most $M$ points each and
$0<\alpha\le1$, the vectors in~\eqref{eq:power-normalized-class}
have an $\alpha$-net whose logarithmic size is
$\widetilde O_z(k^2+k\alpha^{-2})$.
Here $\widetilde O_z$ hides polylogarithmic factors in $M,k,1/\alpha,1/\eta$.
\end{lemma}

The following dimension-dependent estimate will be used to derive the
$k\varepsilon^{-(z+2)}$ bound by dimension reduction.
We prove it in Section~\ref{sec:power-dimension-dependent} by constructing covers of logarithmic size $\widetilde O_z(kd)$.

\begin{lemma}[Dimension-dependent coreset bound]
\label{lem:power-dimension-dependent}
For every weighted point set $P\subseteq\mathbb R^d$ and
$0<\varepsilon<1/2$, there is a capacitated $\varepsilon$-coreset for
power-$z$ clustering of size $\widetilde O_z(kd\varepsilon^{-z})$.
\end{lemma}

We now use these bounds to prove Theorem~\ref{thm:power-high-precision}.

\begin{proof}[Proof of Theorem~\ref{thm:power-high-precision}]
\leavevmode\par
\begin{enumerate}[label=\textup{(\roman*)},leftmargin=*,itemsep=4pt]
\item For the $k^2\varepsilon^{-z}$ bound, choose $\eta$ to be a sufficiently small $z$-dependent constant times
$\varepsilon$, so that Lemma~\ref{lem:power-truncation} changes each
assignment cost by at most an $\varepsilon/10$ fraction.
For $\alpha\le1$, the logarithmic net size in
Lemma~\ref{lem:power-fine-cover} is at most
$\widetilde O_z(k^2\alpha^{-2})$.
The symmetrization and chaining argument from
Section~\ref{sec:cover-size-proof}, with the normalization
in~\eqref{eq:power-normalized-class}, gives
\[
 \mathbb E\sup_{C,\beta}
 \frac{|f_{C,\beta}(Q)-f_{C,\beta}(P)|}
 {(1+\ell_{C,\beta}(P)+\ell_{C,\beta}(Q))^{1/2}}
 \le\widetilde O_z\!\left(
 \left(\frac{k^2}{T\eta^{z-2}}\right)^{1/2}\right).
\]
This is the rescaled version of the framework, also recorded in
Appendix~\ref{sec:general-sampling}. Since $\eta=\Theta_z(\varepsilon)$,
taking $T=\widetilde O_z(k^2\varepsilon^{-z})$ with a sufficiently
large constant makes the right-hand side a small constant times $\varepsilon$. The modified optimum cost on $P$ is still
$\Omega_z(1)$, so the transfer argument of
Lemma~\ref{lem:dual-error-coreset} gives relative error at most
$\varepsilon/3$ for all modified clustering costs with constant probability.

For fixed centers and loads, let $V_W$ and $\widetilde V_W$ be the
original and modified optimum costs on $W\in\{P,Q\}$.
Every feasible assignment satisfies the pointwise cost comparison, so
$(1-\varepsilon/10)V_W\le\widetilde V_W\le(1+\varepsilon/10)V_W$.
Combining this with the coreset guarantee for the modified costs gives
\begin{equation}
 \frac{(1-\varepsilon/3)(1-\varepsilon/10)}{1+\varepsilon/10}V_P
 \le V_Q\le
 \frac{(1+\varepsilon/3)(1+\varepsilon/10)}{1-\varepsilon/10}V_P.
 \label{eq:power-return}
\end{equation}
These factors lie between $1-\varepsilon$ and $1+\varepsilon$ for
$0<\varepsilon<1/2$. The sampled set has size $O(T)$, proving the $k^2\varepsilon^{-z}$ bound.

\item For the $k\varepsilon^{-(z+2)}$ bound, set $\theta=\varepsilon/10$.
Part (i) gives a capacitated $\theta$-coreset $S$ of size polynomial in
$k/\varepsilon$. Apply Lemma~\ref{lem:terminal-embedding} to $S$ with
distance distortion $(1+\theta)^{1/z}$, so that every power-$z$ cost
is preserved within a factor $1+\theta$. The target dimension is
$d'=\widetilde O_z(\varepsilon^{-2})$.
Apply Lemma~\ref{lem:power-dimension-dependent} to the embedded set
with error $\theta$ and return the selected points to their original
locations. The resulting weighted subset has size
\[
 \widetilde O_z(kd'\theta^{-z})
 =\widetilde O_z(k\varepsilon^{-(z+2)}).
\]
The embedding preserves feasible assignments. Combining its distortion
with the two coreset guarantees bounds the final cost between
$(1-\theta)^2/(1+\theta)$ and $(1+\theta)^3$ times the original cost,
which gives the required $1\pm\varepsilon$ guarantee.\qedhere
\end{enumerate}
\end{proof}

It remains to prove the modification, variance, and covering bounds.

\subsection{Modified costs and variance: Lemmas~\ref{lem:power-truncation} and~\ref{lem:power-variance}}
\label{sec:power-variance-proof}

We first check the cost modification. We then bound a pair difference
in two ways: by its reference-cluster cost and by its assignment cost.
Combining the two estimates gives the variance bound.

\begin{proof}[Proof of Lemma~\ref{lem:power-truncation}]
If $\eta^z A_{ij}>r_x^z$, then $r_x<\eta\|a_j-c_i\|$.
The triangle inequality gives
$(1-\eta)\|a_j-c_i\|\le d_i(x)\le(1+\eta)\|a_j-c_i\|$,
so replacing $d_i(x)^z$ by $A_{ij}$ incurs relative error $O_z(\eta)$.
Otherwise the cost is unchanged and $\|a_j-c_i\|\le r_x/\eta$, so
\[
 |d_i(x)^z-A_{ij}|
 \lesssim_z r_x(\|a_j-c_i\|+r_x)^{z-1}
 \lesssim_z\eta^{1-z}r_x^z.\qedhere
\]
\end{proof}

The following pair estimate also applies to other modifications of
power costs, so we state it in that form.

\begin{lemma}
\label{lem:power-fluctuation}
Suppose $L_i(x)$ lies between $\|x-c_i\|^z$ and $A_{ij}$ and
$|L_i(x)-A_{ij}|\le\lambda r_x^z$ for all $x\in P_j$, where
$\lambda\ge1$. For nonnegative weighted sets $R,R'$ in $P_j$ with
equal mass and $(r^z)(R)=(r^z)(R')=c>0$, we have
\begin{equation}
 |f(R)-f(R')|^2\lesssim_z
 \lambda^{(z-2)/(z-1)}c\bigl(c+\ell(R)+\ell(R')\bigr).
 \label{eq:power-pair}
\end{equation}
Here $f=\min_i(L_i+\beta_i)$ and $\ell$ is its assignment cost.
\end{lemma}
\begin{proof}
Write $E=|f(R)-f(R')|$ and $S=\ell(R)+\ell(R')$.
Every $L_i(x)$ is within $\lambda r_x^z$ of $A_{ij}$, so
$|f(x)-\min_i(A_{ij}+\beta_i)|\le\lambda r_x^z$.
Equal mass cancels this common constant, giving $E\le2\lambda c$.

We also show that $E\lesssim_z c+c^{1/z}S^{1-1/z}$.
For $x,y\in P_j$, the assumptions on $L_i$ give
\[
 \|a_j-c_i\|\le r_y+L_i(y)^{1/z},\qquad
 |L_i(x)-A_{ij}|\lesssim_z r_x(\|a_j-c_i\|+r_x)^{z-1}.
\]
Applying the second inequality at both points and then the first gives
\[
 |L_i(x)-L_i(y)|\lesssim_z
 (r_x+r_y)^z+(r_x+r_y)L_i(y)^{1-1/z}.
\]
The same bound holds with $L_i(x)$ on the right. If $f(x)\le f(y)$,
choose a center attaining $f(x)$ with cost $\ell(x)$; its price cancels
when comparing the two points. Exchanging $x,y$ in the other case yields
\[
 |f(x)-f(y)|\lesssim_z (r_x+r_y)^z
 +(r_x+r_y)(\ell(x)+\ell(y))^{1-1/z}.
\]
Let $a$ be the common mass of $R,R'$, and average over independent
$x\sim R/a$ and $y\sim R'/a$. H\"older's inequality gives
\[
 E\le a\mathbb E|f(x)-f(y)|
 \lesssim_z c+a(c/a)^{1/z}(S/a)^{1-1/z}
 =c+c^{1/z}S^{1-1/z}.
\]
Put $t=1+S/c$. Combining the two bounds,
\[
 (E/c)^2\lesssim_z\min\{\lambda^2,t^{2-2/z}\}
 \le\lambda^{(z-2)/(z-1)}t.
\]
For the last inequality, split at $t=\lambda^{z/(z-1)}$.
At $z=2$ it follows directly from the second term.\qedhere
\end{proof}

\begin{proof}[Proof of Lemma~\ref{lem:power-variance}]
Lemma~\ref{lem:power-truncation} lets us take
$\lambda=O_z(\eta^{1-z})$ in~\eqref{eq:power-pair}.
Thus each matched pair satisfies
\[
 |f(R_{jb})-f(R'_{jb})|^2\lesssim_z
 \eta^{-(z-2)}\frac{\Phi_j}{m_j}
 \left(\frac{\Phi_j}{m_j}+\ell(R_{jb})+\ell(R'_{jb})\right).
\]
Use $\Phi_j/m_j\le1/T$ and $\sum_{j,b}\Phi_j/m_j=1$, then divide by
$D^2=(1+\ell(Q)+\ell(Q'))/(T\eta^{z-2})$, to obtain
\[
 \|v\|_2^2
 \lesssim_z\frac{1+\sum_{j,b}\bigl(\ell(R_{jb})+\ell(R'_{jb})\bigr)}
 {1+\ell(Q)+\ell(Q')}\le1.
\]
Independence and the zero mean of the signs give
$\mathbb E_\sigma|\langle\sigma,v\rangle|^2=\|v\|_2^2$.\qedhere
\end{proof}

\subsection{Constructing geometric covers: Lemma~\ref{lem:power-fine-cover}}
\label{sec:power-cover-proof}

Our goal is to approximate the vectors in~\eqref{eq:power-normalized-class}
by a finite net. Fix $Q,Q'$ and let $S$ be their sampled points.
For a fixed $C,\beta$, write $v,f,\ell,D$ for the corresponding quantities.
As in the median construction, we first approximate distances to each
center. Here we retain the reference-center costs $A_{ij}$ and the tests
in~\eqref{eq:power-truncation} exactly. Given upper estimates
$\widehat d_i(x)$, put
\[
 \widehat L_i(x)=
 \begin{cases}
 \widehat d_i(x)^z,&\eta^z A_{ij}\le r_x^z,\\
 A_{ij},&\eta^z A_{ij}>r_x^z,
 \end{cases}
 \qquad \widehat f(x)=\min_i\{\widehat L_i(x)+\beta_i\}.
\]
Define the intermediate vector by
$\widetilde v(j,b)=\bigl(\widehat f(R_{jb})-\widehat f(R'_{jb})\bigr)/D$.
We keep the denominator exact and discretize the remaining parameters
at the end. The following estimate controls the squared error directly,
so no capping of pair differences is needed here.

\begin{lemma}[From distance error to vector error]
\label{lem:power-distance-error}
If $0\le\widehat d_i(x)-d_i(x)\le\gamma r_x+\eta\gamma d_i(x)$
for every $x\in S$ and $i\in[k]$, where $0<\gamma<1/2$, then
$\|\widetilde v-v\|_2\lesssim_z\gamma$ and
$\|\widetilde v\|_2=O_z(1)$.
\end{lemma}
\begin{proof}
Write $h=\widehat f-f\ge0$. If a center attaining $f(x)$ with cost
$\ell(x)$ uses $A_{ij}$, its cost is unchanged, so $h(x)=0$.
Otherwise $\ell(x)=d_i(x)^z$ and
$d_i(x)\le r_x+\|a_j-c_i\|\le2r_x/\eta$. The assumed error then
satisfies $\widehat d_i(x)-d_i(x)\le3\gamma r_x$, giving
\[
 h(x)\lesssim_z\gamma r_x(d_i(x)+r_x)^{z-1},\qquad
 h(x)^2\lesssim_z\gamma^2\eta^{-(z-2)}
 r_x^z(r_x^z+\ell(x)).
\]
For the second bound, use
$(d_i(x)+r_x)^{2z-2}=(d_i(x)+r_x)^{z-2}(d_i(x)+r_x)^z$
and $d_i(x)+r_x\le3r_x/\eta$.

For a sampled pair $R$ with $(r^z)(R)=c$, Cauchy--Schwarz gives
\[
 h(R)^2\le (r^z)(R)\sum_{x\in\supp R}R(x)\frac{h(x)^2}{r_x^z}
 \lesssim_z\gamma^2\eta^{-(z-2)}c(c+\ell(R)).
\]
Here $h=0$ at $r_x=0$, and the quotient $h(x)^2/r_x^z$ is taken to be zero.
Since $h\ge0$, we have
$|h(R)-h(R')|^2\le h(R)^2+h(R')^2$.
Summing over matched pairs and dividing by $D^2$ gives
\[
 \|\widetilde v-v\|_2^2
 \lesssim_z\gamma^2
 \frac{T\sum_{j,b}\frac{\Phi_j}{m_j}
 (2\frac{\Phi_j}{m_j}+\ell(R_{jb})+\ell(R'_{jb}))}
 {1+\ell(Q)+\ell(Q')}
 \lesssim_z\gamma^2.
\]
The variance bound and the triangle inequality give
$\|\widetilde v\|_2=O_z(1)$.\qedhere
\end{proof}

Thus we need upper distance estimates with additive error $\gamma r_x$
and relative error $\eta\gamma$. We obtain them from the projection
construction in Section~\ref{sec:median-dimension-free-nets}, using
these two accuracies in place of the median choices.

\begin{proof}[Proof of Lemma~\ref{lem:power-fine-cover}]
\emph{Distance estimates for one center.}
Choose $\gamma$ to be a sufficiently small $z$-dependent constant times
$\alpha$. Apply Lemma~\ref{lem:median-projection} with
$V_0=\operatorname{span}\{a_1,\ldots,a_k\}$ and $\tau=\gamma/6$.
The resulting subspace has dimension $O(k+\gamma^{-2})$ and
$p_V(x)=\|x-\Pi_Vx\|\le r_x$.
As in Section~\ref{sec:median-dimension-free-nets}, the distance
$d_V(x)$ in the projected space satisfies
$|d_V(x)-d_i(x)|\le2\tau p_V(x)$.
Apply Lemma~\ref{lem:euclidean-distance-nets} in that space with
relative accuracy $\rho=\eta\gamma/2$. With $e(x)=2\tau p_V(x)$,
the estimates satisfy
\[
 \widehat d(x)=\max\{u,b(x)\}+e(x),\qquad
 0\le\widehat d(x)-d_i(x)
 \le6\tau p_V(x)+\rho d_i(x)
 \le\gamma r_x+\eta\gamma d_i(x).
\]
Each possible subspace is generated by the reference centers and
$O(\gamma^{-2})$ sampled points. Taking the union over these choices
and their distance nets gives a finite collection of pairs $(b,e)$
of logarithmic size $\widetilde O_z(k+\gamma^{-2})$.

\emph{Approximating the error vector.}
Apply this construction to all $k$ centers. By
Lemma~\ref{lem:power-distance-error}, the resulting vector
$\widetilde v$ is within $\alpha/2$ of $v$ and has norm $O_z(1)$.
It remains to handle the continuous parameters: the scalars $u_i$,
the prices $\beta_i$, and the reference-center costs $A_{ij}$.

\emph{Obtaining a finite net.}
Fix the pairs $(b_i,e_i)$ for all centers. At a sampled point $x\in P_j$,
the approximate dual cost selects among the expressions
\[
 A_{ij}+\beta_i,\qquad (b_i(x)+e_i(x))^z+\beta_i,\qquad
 (u_i+e_i(x))^z+\beta_i \quad(i\in[k]).
\]
The selection is determined by the tests
$\eta^z A_{ij}\le r_x^z$, $u_i\le b_i(x)$, and comparisons between
the resulting costs. Since $z$ is an integer, we can expand
\[
 (u_i+e_i(x))^z
 =\sum_{q=0}^z\binom zq e_i(x)^{z-q}u_i^q.
\]
Treat $\beta_i$, $A_{ij}$, and $u_i^q$ for $1\le q\le z$ as
independent parameters. There are $O_z(k^2)$ of them, and every
expression and comparison above is affine in these parameters.
Within each parameter range where the comparisons have the same outcomes,
the weighted pair differences therefore lie in a linear subspace of
dimension $O_z(k^2)$. Dividing by the common scalar $D$ leaves them in
that subspace. Restricting to the vectors of norm $O_z(1)$,
Lemma~\ref{lem:affine} gives an $\alpha/2$-net with logarithmic size
$\widetilde O_z(k^2)$ for each fixed choice of the pairs $(b_i,e_i)$.

Choose $\widehat v$ from this net within $\alpha/2$ of $\widetilde v$.
Then $\|\widehat v-v\|_2\le\alpha$.
The $k$ single-center choices contribute
$\widetilde O_z(k^2+k\gamma^{-2})$ to the logarithm of the total size;
the remaining parameters contribute $\widetilde O_z(k^2)$.
Since $\gamma$ is proportional to $\alpha$, the total is
$\widetilde O_z(k^2+k\alpha^{-2})$.\qedhere
\end{proof}

\subsection{Dimension-dependent covers: Lemma~\ref{lem:power-dimension-dependent}}
\label{sec:power-dimension-dependent}

To obtain a logarithmic cover size linear in $k$, we approximate each
center's distances to both the sampled points and the reference centers.
We therefore need to allow small errors in $A_{ij}$ as well.
The test in~\eqref{eq:power-truncation} can change abruptly under such
errors. For this construction, we instead clip each cost to an interval
around $A_{ij}$; its endpoints move continuously with $A_{ij}$.

\begin{proof}[Proof of Lemma~\ref{lem:power-dimension-dependent}]
\emph{Modified costs and variance.}
Use the same power-$z$ sampler and normalization as above.
Choose $\eta$ to be a sufficiently small $z$-dependent constant times
$\varepsilon$, put $\lambda=\eta^{1-z}$, and replace
\eqref{eq:power-truncation} by
\begin{equation}
 L_i(x)=\clip\bigl(d_i(x)^z,
 [A_{ij}-\lambda r_x^z,A_{ij}+\lambda r_x^z]\bigr)
 \qquad(x\in P_j).
 \label{eq:power-euclidean-clip}
\end{equation}
Here $\clip(t,I)$ is the closest point to $t$ in the interval $I$.
The clipped cost lies between $d_i(x)^z$ and $A_{ij}$ and satisfies
$|L_i(x)-A_{ij}|\le\lambda r_x^z$.
We use $f,\ell,v,D$ as defined above, with these new costs.
Lemma~\ref{lem:power-fluctuation} and the proof of
Lemma~\ref{lem:power-variance} give $\|v\|_2^2=O_z(1)$.

Clipping changes a cost only when
$\lambda r_x^z<|d_i(x)^z-A_{ij}|$.
For $r_x>0$, the triangle inequality and the power-difference bound give
\[
 \eta^{1-z}r_x^z<|d_i(x)^z-A_{ij}|
 \lesssim_z r_x(d_i(x)+r_x)^{z-1}.
\]
Thus $r_x\lesssim_z\eta(d_i(x)+r_x)$, which implies
$r_x\lesssim_z\eta d_i(x)$ for sufficiently small $\eta$.
Consequently $|L_i(x)-d_i(x)^z|\lesssim_z\eta d_i(x)^z$.
When $r_x=0$, the cost is unchanged. Our choice of $\eta$ makes the
relative error at most $\varepsilon/10$.

\emph{Distance estimates.}
Fix $Q,Q'$ with at most $M$ points each and let $S$ contain their
sampled points and all reference centers. Apply
Lemma~\ref{lem:euclidean-distance-nets} to $S$ at relative accuracy
$(1+\rho)^{1/z}-1$, where $\rho$ will be chosen below.
Raising its estimates to the power $z$ gives a finite family
$\mathcal B$ of nonnegative vectors with
$\log|\mathcal B|=\widetilde O_z(d)$, such that each center admits
$b_i\in\mathcal B$ and $u_i\ge0$ with
\[
 \|x-c_i\|^z\le\max\{u_i,b_i(x)\}
 \le(1+\rho)\|x-c_i\|^z\qquad(x\in S).
\]
Use the same choice at every point, including the reference centers:
\[
 \widehat Y_i(x)=\max\{u_i,b_i(x)\},\qquad
 \widehat A_{ij}=\max\{u_i,b_i(a_j)\}.
\]
Define $\widehat L_i$ by clipping $\widehat Y_i$ around $\widehat A_{ij}$
with width $\lambda r_x^z$, and put
$\widehat f=\min_i(\widehat L_i+\beta_i)$ and
$\widetilde v(j,b)=\bigl(\widehat f(R_{jb})-\widehat f(R'_{jb})\bigr)/D$.

\emph{Approximation error.}
Clipping is monotone in the value and both endpoints, and changing all
three by at most $a$ changes the result by at most $a$.
Therefore
\[
 0\le\widehat L_i(x)-L_i(x)
 \le\rho\max\{d_i(x)^z,A_{ij}\}
 \lesssim_z\rho(r_x^z+L_i(x)).
\]
The last inequality follows from the triangle inequality and the fact
that $L_i(x)$ lies between the two true costs.
Evaluating at a center attaining $f(x)$ with cost $\ell(x)$ gives
$0\le h(x):=\widehat f(x)-f(x)\lesssim_z\rho(r_x^z+\ell(x))$.
For a matched pair $R,R'$ of cost $c$, this gives
$|h(R)-h(R')|\lesssim_z\rho(2c+\ell(R)+\ell(R'))$.

There is also a bound independent of the assignment cost. By clipping,
$f(x)$ is within $\lambda r_x^z$ of $\min_i(A_{ij}+\beta_i)$,
and $\widehat f(x)$ is within the same distance of
$\min_i(\widehat A_{ij}+\beta_i)$.
Equal pair masses cancel both constants, so $|h(R)-h(R')|\le4\lambda c$.
Multiplying the two bounds gives
\[
 |h(R)-h(R')|^2\lesssim_z
 \rho\lambda c\bigl(2c+\ell(R)+\ell(R')\bigr).
\]
Summing over matched pairs and using the denominator
in~\eqref{eq:power-normalized-class}, we obtain
\[
 \|\widetilde v-v\|_2^2
 \lesssim_z\rho\lambda\eta^{z-2}
 \frac{2+\ell(Q)+\ell(Q')}{1+\ell(Q)+\ell(Q')}
 \lesssim_z\frac{\rho}{\eta}.
\]
For a desired net accuracy $\alpha$, choose $\rho$ to be a sufficiently
small $z$-dependent constant times $\eta\alpha^2$.
Then $\|\widetilde v-v\|_2\le\alpha/2$ and
$\|\widetilde v\|_2=O_z(1)$.

\emph{Counting the net.}
Fix one vector $b_i$ for each center. The only remaining parameters
are the $k$ scalars $u_i$ and the $k$ prices $\beta_i$.
At a point $x\in P_j$, the approximate dual cost selects among
\[
 u_i+\beta_i,\quad b_i(x)+\beta_i,\quad
 u_i+\beta_i\pm\lambda r_x^z,\quad
 b_i(a_j)+\beta_i\pm\lambda r_x^z
 \qquad(i\in[k]).
\]
These are affine in $2k$ parameters. Comparisons among them determine
the maxima, clipping, and minimum. Lemma~\ref{lem:affine} gives an
$\alpha/2$-net for the bounded vectors $\widetilde v$ of logarithmic
size $\widetilde O_z(k)$, including the exact normalizing scalar $D$.
Taking the union over all $|\mathcal B|^k$ choices gives an
$\alpha$-net for $v$ with logarithmic size
$\widetilde O_z(kd)$. Only polylogarithmic factors in
$M,k,1/\alpha,1/\eta$ are suppressed.

The variance and cover bounds now give
\[
 \mathbb E\sup_{C,\beta}
 \frac{|f_{C,\beta}(Q)-f_{C,\beta}(P)|}
 {(1+\ell_{C,\beta}(P)+\ell_{C,\beta}(Q))^{1/2}}
 \le\widetilde O_z\!\left(
 \left(\frac{kd}{T\eta^{z-2}}\right)^{1/2}\right)
\]
by the same symmetrization and chaining argument used above.
Taking $T=\widetilde O_z(kd\varepsilon^{-z})$ and applying the
transfer argument gives relative error at most $\varepsilon/3$ for the
clipped costs with constant probability. Their $\varepsilon/10$
comparison with the original costs, followed by~\eqref{eq:power-return},
gives the required coreset guarantee.\qedhere
\end{proof}

\begin{corollary}[Doubling dimension and pseudodimension]
Fix an integer $z\ge2$. If the metric has doubling dimension at most
$q$, or distance pseudodimension at most $q$, then there is a capacitated
$\varepsilon$-coreset for power-$z$ clustering of size
\[
    \widetilde O_z(kq\varepsilon^{-z}).
\]
\end{corollary}

\begin{proof}
Repeat the clipped-cost proof above, with the terminal set containing
both the sampled points and the reference centers. In place of the
Euclidean distance net, use the single-center net from Section \ref{sec:metrics} or
Section \ref{sec:median-pseudodimension}, respectively. In either case the logarithmic cover size is
$\widetilde O_z(kq)$, and the remainder of the proof is unchanged, with
$d+1$ replaced by $q$.
\end{proof}

\section{Lower Bounds for Coresets for Capacitated Clustering}
\label{sec:lb_full}

We present lower bounds on the size of coresets for capacitated
Euclidean clustering, allowing arbitrary coreset locations and
nonnegative weights. Throughout, $z\ge1$ is a fixed integer, and we
use the notation from the preliminaries: $C\in\mathcal C$ is a center
tuple, $h\in\mathcal H$ is a feasible load vector, and
$\operatorname{cost}_P(C,h)$ is the capacitated clustering cost.
Whenever a query below uses fewer than $k$ distinct centers, we pad it
to a $k$-tuple using zero-load centers. Note that $\widetilde O_z$ and
$\widetilde\Omega_z$ suppress constants depending only on $z$ and
polynomial factors in $\log(ek/\varepsilon)$.

\begin{theorem}\label{thm:unified-lower-bound}
Fix an integer $z\ge1$. For every integer $k\ge2$ and $0<\varepsilon<1/4$,
there is an unweighted set $P$ of $n\ge k/\varepsilon$ distinct
Euclidean points such that every capacitated $\varepsilon$-coreset
$Q$ for $P$ has size
\[
\begin{cases}
\widetilde\Omega_z\!\left(
k\varepsilon^{-2}\min\{k^{z/2},\varepsilon^{-z}\}
\right), & z\in\{1,2\},\\[4pt]
\widetilde\Omega_z\!\left(
k\varepsilon^{-z}\min\{k,\varepsilon^{-2}\}
\right), & z>2.
\end{cases}
\]
The dimension is unrestricted.
\end{theorem}

\paragraph{Overview.}
We use many copies of the same local point pattern and prove the lower
bound through three lemmas. Lemma~\ref{lem:lb-localization} shows that
almost all coreset weight must lie near the input. Lemma~\ref{lem:lb-measurement}
then bounds the projection error on any selected groups. Finally,
Lemma~\ref{lem:lb-counting} shows that if too many groups contain few
coreset points, these projection errors must be too large, contradicting
Lemma~\ref{lem:lb-measurement}. We first describe the instance, state
the three lemmas, and deduce the theorem; their proofs follow afterward.

\subsection{The hard instance}\label{sec:lb-input}

For $k\ge4$, we first build one collection of baseline clusters.
Inside every cluster we place the same small point pattern at $q$
orthogonal row positions, and then take translated copies of the whole
collection. We index the row positions by $i$ and the baseline clusters
by $j$.

To define the small pattern, fix an even integer $d\ge2$ and take one
vector from each opposite pair among the vectors whose $d$ coordinates
are $\pm1/\sqrt d$. Denote this set by $G$, so $|G|=N=2^{d-1}$.
For each $x\in G$, the pattern has the two locations $\xi x$
and $-\xi x$, where $\xi>0$ is the radius of this local pattern.

Choose a separation parameter $t\ge2$. Each cluster has
$q=\lfloor k/4\rfloor$ row positions, and one copy has
$B=\min\{q,\lfloor t^2\rfloor\}$ baseline clusters. Take orthonormal
vectors $e_1,\ldots,e_B$ for the cluster positions and
$f_1,\ldots,f_q$ for the row positions. The positions in
cluster $j$ are $te_j+f_i$, for $i=1,\ldots,q$.
When $q=1$, we use a single row position. The baseline queries use
$te_1,\ldots,te_B$ as their centers.

For the copies, let their number $A\ge2$ be a power of two, set
$D=\log_2 A$, and let $u_1,\ldots,u_A$ enumerate all vectors whose
$D$ coordinates are $\pm1/\sqrt D$. The copy, cluster, row,
and pattern coordinates are mutually orthogonal. Copy $a$ is
translated by $u_a$.

For every copy $a$, baseline cluster $j$, row $i$, and
pattern vector $x\in G$, define the two locations
\begin{equation}\label{eq:lb-cell}
p^\pm_{aij,x}=u_a+te_j+f_i\pm\xi x.
\end{equation}
Every location in column $j$ has squared distance $2+\xi^2$
from the baseline center $te_j$, independently of the copy index.

Assign each of these two locations the same positive integer
multiplicity $m_x$, depending only on $x$. Realize each multiplicity
by $m_x$ distinct, equally spaced points on a circle centered at its
location, using two new orthogonal coordinates and a common
sufficiently small radius. Choose the multiplicities large enough
that the resulting unweighted set $P$ has
\[
n=\mathbf 1(P)=|P|=2AqB\sum_{x\in G}m_x\ge k/\varepsilon.
\]
For fixed $(a,i,j)$, call the resulting points the group $P_{aij}$.
The circle construction preserves all original-coordinate projections
and adds the same squared-radius term to the baseline squared
distances. Its radius is fixed sufficiently small after the other
parameters.

\subsection{Three main lemmas}\label{sec:lb-three-lemmas}

The first two lemmas use the main construction with the common
parameter choices specified in Section~\ref{sec:lb-preparation}.
All choices, including the neighborhood radius, are fixed before
considering $Q$.

\paragraph{Localization.}
For each triple $(a,i,j)$, recall that $P_{aij}$ is the group of input
points in copy $a$, row $i$, and column $j$. We choose a small radius
$\eta>0$ so that different groups are separated by more than
$2\eta$. Thus every coreset point can lie within distance $\eta$ of
at most one group.

Lemma~\ref{lem:lb-localization} shows that almost all coreset weight must lie
within distance $\eta$ of one of the input points. Equivalently, only
a small amount of coreset weight can be placed far from the entire
input.

\begin{lemma}\label{lem:lb-localization}
For these parameter choices, there is a radius $\eta>0$ such that
the $\eta$-neighborhoods of the sets $P_{aij}$ are pairwise disjoint.

Let $Q$ be a capacitated $\varepsilon$-coreset for $P$ with fewer
than $n$ support points, and let $Q_{\mathrm{far}}$ be the restriction
of the weighted set $Q$ to the points $y$ satisfying
$\operatorname{dist}(y,P)>\eta$. Thus $Q_{\mathrm{far}}$ contains
exactly the coreset mass that is not within distance $\eta$ of any
input point. Then
\[
\mathbf 1(Q_{\mathrm{far}})
\le \widetilde O_z(\varepsilon tn).
\]
\end{lemma}

\paragraph{Measurement.}
We compare the input and coreset inside selected groups through their
projections onto the pattern coordinates. For a unit direction
$\theta$, define $\varphi_\theta(y)=|\langle\theta,y\rangle|$.
Let $Q_{aij}$ be the restriction of the weighted set $Q$ to the
$\eta$-neighborhood of $P_{aij}$, and define
\[
E_{aij}(\theta)
:=
\varphi_\theta(Q_{aij})-\varphi_\theta(P_{aij}).
\]
Thus $E_{aij}(\theta)$ is exactly the difference between the coreset
and input projection sums for group $(a,i,j)$. Lemma~\ref{lem:lb-measurement}
bounds the total error for arbitrary selected columns and one direction
per row.

\begin{lemma}\label{lem:lb-measurement}
For every $Q$ as in Lemma~\ref{lem:lb-localization}, at least $9A/10$
copies $a$ satisfy
\[
\left|
\sum_{i=1}^{q}\sum_{j\in J_i}E_{aij}(\theta_i)
\right|
\le
\widetilde O_z\!\left(\frac{\varepsilon n}{t^{z-1}}\right)
\]
simultaneously for all sets $J_i\subseteq[B]$ and all unit directions
$\theta_i$ in the pattern coordinates.
\end{lemma}

\paragraph{Counting.}
There are $A$ copies, with $q$ rows and $B$ columns in each copy, so
there are $AqB$ groups in total. Recall that each group contains the
same pattern built from the $N=2^{d-1}$ vectors in $G$.

We show that many of these groups must contain many coreset points.
If a group contains fewer than $\Omega(N/d^2)$ coreset points, Lemma~\ref{lem:lb-pattern} implies that its average absolute projection
error over $\theta\in G$ is large. If this happened in too many groups,
then in each row we could choose one direction $\theta_i$ for which
the total absolute error is large. We could then select separately
the columns with positive and negative error. Lemma~\ref{lem:lb-measurement}
bounds both selected sums, giving a contradiction.

Thus a constant fraction of the $AqB$ groups must contain
$\Omega(N/d^2)$ coreset points. Since the neighborhoods of different
groups are disjoint, these are distinct representatives, giving
$\Omega(AqBN/d^2)$ representatives in total. If the coreset already
has at least $n$ representatives, the conclusion is immediate, since
$n\ge2AqBN$.

\begin{lemma}\label{lem:lb-counting}
For every $k\ge4$ and every separation parameter $t\ge2$ satisfying
the parameter conditions in Section~\ref{sec:lb-preparation}, there is
an unweighted set $P$ of $n\ge k/\varepsilon$ distinct points such that
every capacitated $\varepsilon$-coreset $Q$ for $P$ has size
\[
\widetilde\Omega_z\!\left(
k\varepsilon^{-2}\min\{k,t^2\}\,t^{z-2}
\right).
\]
For $k=2,3$, the standard unconstrained lower bound gives the required
result for $z\in\{1,2\}$, while
Section~\ref{sec:lb-small-k} handles $z>2$.
\end{lemma}

\begin{proof}[Proof of Theorem~\ref{thm:unified-lower-bound}]
The case $k=2,3$ follows from the small-$k$ part of
Lemma~\ref{lem:lb-counting}, so assume $k\ge4$.

We choose the separation parameter $t$ to maximize the bound supplied
by Lemma~\ref{lem:lb-counting}, up to logarithmic factors. The parameter
condition $\varepsilon tH\le\kappa_t$, where
$H=\log^{z+20}(ek/\varepsilon)$, allows us to take $t$ within a
polylogarithmic factor of the scales below. Such losses are absorbed
by $\widetilde\Omega_z$.

First suppose $z\in\{1,2\}$. Take $t$ within a polylogarithmic factor of
\[
\min\{\sqrt{k},\varepsilon^{-1}\}.
\]
In particular, we have $t^2\le k$, so
Lemma~\ref{lem:lb-counting} gives
\[
|\operatorname{supp}Q|
\ge
\widetilde\Omega_z\!\left(
k\varepsilon^{-2}t^z
\right)
=
\widetilde\Omega_z\!\left(
k\varepsilon^{-2}
\min\{k^{z/2},\varepsilon^{-z}\}
\right).
\]

Now suppose $z>2$. Take $t$ within a polylogarithmic factor of
$\varepsilon^{-1}$. Then
\[
\begin{aligned}
|\operatorname{supp}Q|
&\ge
\widetilde\Omega_z\!\left(
k\varepsilon^{-2}\min\{k,t^2\}t^{z-2}
\right)\\
&=
\widetilde\Omega_z\!\left(
k\varepsilon^{-z}\min\{k,\varepsilon^{-2}\}
\right).
\end{aligned}
\]

If the parameter condition does not permit even the fixed choice
$t=2$, then $\varepsilon^{-1}$ is only polylogarithmic in
$k/\varepsilon$. In this regime the elementary $\Omega(k)$
construction from the proof of Lemma~\ref{lem:lb-counting} already gives the stated bounds
up to the logarithmic factors hidden by $\widetilde\Omega_z$.
\end{proof}

\subsection{Parameters and auxiliary facts}\label{sec:lb-preparation}

We now fix the parameters used by Lemmas~\ref{lem:lb-localization}
and~\ref{lem:lb-measurement}. Write
\[
\alpha=\frac z2,
\qquad
\Lambda=\log(ek/\varepsilon),
\qquad
H=\Lambda^{z+20}.
\]
The separation parameter $t\ge2$ is chosen so that
$\varepsilon tH\le\kappa_t$.

The construction uses $A$ copies and a pattern of size $N$.
Choose $D$ minimally so that
\[
A=2^D\ge C_z(tD)^z,
\]
and choose even $d\ge d_0$, where $d_0$ is from
Lemma~\ref{lem:lb-pattern}, so that
\[
N=2^{d-1}
\]
is the largest such value below
$\kappa_N/(\varepsilon tH)^2$.
Thus
\begin{equation}\label{eq:lb-parameters}
A=\Theta_z(t^zD^z),
\qquad
N=\Theta_z\bigl((\varepsilon tH)^{-2}\bigr),
\qquad
D,d=O_z(\Lambda).
\end{equation}

The remaining parameters only provide enough separation and
approximation accuracy:
\[
\xi=\frac{\kappa_\xi}{d},
\qquad
M=\lceil C_z\Lambda\rceil,
\qquad
\eta=\frac{\kappa_\eta}{DMd^2},
\qquad
K_0=C_zt^2D^2.
\]
Here $C_z$ is sufficiently large and
$\kappa_\xi,\kappa_\eta,\kappa_N,\kappa_t$ are sufficiently small
constants depending only on $z$. In particular,
$D,d,M=O_z(\Lambda)$, so all losses introduced by these parameters are
only logarithmic.

We next choose how many input points are placed at each location.
Let $\omega_x$ be the weights supplied by
Lemma~\ref{lem:lb-pattern}. Choose an integer $W_0$ so that
\[
m_x=\frac{W_0\omega_x}{2N}
\]
is an integer for every $x\in G$. Each group then has total weight
$\mathbf 1(P_{aij})=W\in(W_0,2W_0)$, and
\begin{equation}\label{eq:lb-pattern-sum}
n=AqBW,
\qquad
\varphi_\theta(P_{aij})
=
W_0\xi\Phi(\theta).
\end{equation}
Increase $W_0$ if necessary so that $n\ge k/\varepsilon$.

To make all input points distinct, replace repeated points by points on
a sufficiently small circle of radius $\tau$, where
\[
\tau\le\eta/4,
\qquad
\tau^2\le\varepsilon.
\]
This does not change their projections onto the original coordinates.
Write
\[
r_0^2=2+\xi^2+\tau^2,
\]
and let $P^0$ denote the corresponding ideal locations before this
perturbation.

Finally, we reserve one direction for positioning the query centers.
Add $n+1$ coordinates that are zero on every input point. If
$|\operatorname{supp}Q|<n$, there is a unit vector $e$ in these new
coordinates orthogonal to every coreset point. Hence
\[
\operatorname{supp}P\cup\operatorname{supp}Q\subset e^\perp.
\]
Let $\pi$ denote projection onto $e^\perp$. We may then specify both
the projection $\pi c$ and the squared norm $\|c\|^2$ of a query
center independently, provided $\|c\|^2\ge\|\pi c\|^2$, by choosing
its component in the direction $e$. The input itself remains fixed;
only this auxiliary direction and the query centers may depend on $Q$.

We record one consequence of the dual notation from the preliminaries.
For $C=(c_1,\ldots,c_k)\in\mathcal C$ and
$\beta\in\mathbb R^k$, recall
\[
f_{C,\beta}(y)=\min_{i\in[k]}\{\|y-c_i\|^z+\beta_i\}.
\]
If only $m<k$ distinct centers are needed, we repeat existing centers
with the same price; this does not change $f_{C,\beta}$.

\begin{lemma}\label{lem:lb-prices}
For each $p\in P$, choose a center minimizing
$(1-\varepsilon)\|p-c_i\|^z+\beta_i$, and let $L$ be the clustering
cost of this assignment before adding the prices. Then
\[
|f_{C,\beta}(Q)-f_{C,\beta}(P)|\le\varepsilon L.
\]
\end{lemma}

\begin{proof}
$S$ will be either $P$ or $Q$. For fixed loads, the prices contribute
$h\cdot\beta$. Minimizing over
$h\in\mathcal H$ therefore lets each point choose the center with
minimum distance-plus-price independently. For $\gamma>0$, define
\[
V_S(\gamma)
=\min_{h\in\mathcal H}\{\gamma\operatorname{cost}_S(C,h)+h\cdot\beta\}
= f^{(\gamma)}_{C,\beta}(S),
\]
where
$ f^{(\gamma)}_{C,\beta}(y)=\min_i\{\gamma\|y-c_i\|^z+\beta_i\}$.
The coreset inequalities give
$V_P(1-\varepsilon)\le V_Q(1)\le V_P(1+\varepsilon)$.
The chosen assignment gives an affine upper bound for the increasing,
concave function $V_P$, touching it at $1-\varepsilon$ with slope
$L$. Hence each increment from $1-\varepsilon$ to $1$ and from $1$
to $1+\varepsilon$ is at most $\varepsilon L$. Since
$V_S(1)=f_{C,\beta}(S)$, the claim follows.
\end{proof}

The next lemma gives a projection pattern that cannot be reproduced
using only a small number of vectors. Nonnegative coefficients cause
no difficulty because they can be absorbed into the vectors $y_r$.

\begin{lemma}\label{lem:lb-pattern}
There are absolute constants $c>0$ and $d_0$ such that, for every
even $d\ge d_0$, there are weights $1<\omega_x<2$ for which
\[
\Phi(\theta)=\frac1N\sum_{x\in G}\omega_x|\langle\theta,x\rangle|
\]
has the following property. Any approximation built from at most
$cN/d^2$ vectors must incur the following average error: for every
$m\le cN/d^2$ and every $y_1,\ldots,y_m\in\mathbb R^d$,
\begin{equation}\label{eq:lb-hard-pattern}
\frac1N\sum_{\theta\in G}
\left|\Phi(\theta)-\sum_{r=1}^{m}|\langle\theta,y_r\rangle|\right|
\ge\frac{c}{\sqrt{Nd^3}}.
\end{equation}
\end{lemma}

The final fact lets us recover a change in squared distance from
changes in the $z$th-power clustering cost. Recall that
$\alpha=z/2$.

\begin{lemma}\label{lem:lb-interpolation}
For $\alpha>0$, $K_0>0$, and integer $M\ge1$, there are
$K_\ell\in[K_0,K_0M^2]$ and real coefficients $\gamma_\ell$ such that
whenever $u\ge0$ and $|h|,|h-u|\le K_0/4$,
\begin{equation}\label{eq:lb-interpolation}
\left|\sum_{\ell=1}^{M}\gamma_\ell
\bigl((K_\ell+h)^\alpha-(K_\ell+h-u)^\alpha\bigr)-u\right|
\le C_\alpha2^{-M}u.
\end{equation}
Thus the linear combination recovers $u$ up to exponentially small
relative error. The coefficients also satisfy
\begin{equation}\label{eq:lb-coefficients}
\sum_\ell|\gamma_\ell|K_\ell^\alpha\le C_\alpha K_0M^2,
\qquad
\sum_\ell|\gamma_\ell|\le C_\alpha K_0^{1-\alpha}M^2,
\qquad
\sum_\ell|\gamma_\ell|K_\ell^{\alpha-1}\le C_\alpha M.
\end{equation}
\end{lemma}

The proofs of these two auxiliary lemmas appear in
Section~\ref{sec:lb-analytic}.

\subsection{Proof of localization}\label{sec:lb-localization-proof}

\begin{proof}[Proof of Lemma~\ref{lem:lb-localization}]
We construct a nonnegative function whose zeros are the ideal points.
We form it from nearest-center costs so that the coreset guarantee
controls its total value. The center families encode each ideal
point as a projected weighted average of one center from each family;
the cost coefficients make that point the minimizer of the sum for
that choice.

Let $g_1,\ldots,g_D$ and $v_1,\ldots,v_d$ be orthonormal bases
for the copy and pattern coordinates. Put
$T=C_zt(1+\sqrt D+\xi\sqrt d)$ and
$\lambda_0=1-(1+\sqrt D+\xi\sqrt d)/T$.
Use the following center families and coefficients:
\[
\begin{array}{lll}
\text{family}&\text{centers}&\text{coefficient}\\[2pt]
\text{baseline}&\{(t/\lambda_0)e_j+e:j\in[B]\}&\lambda_0\\
\text{rows}&\{Tf_i:i\in[q]\}&1/T\\
\text{copy coordinate }r&\{-Tg_r,Tg_r\}&1/(T\sqrt D)\\
\text{pattern coordinate }r&\{-Tv_r,Tv_r\}&\xi/(T\sqrt d).
\end{array}
\]
The coefficients sum to one. Choosing one center from each family
gives a projected weighted barycenter in $P^0$, and every point of
$P^0$ occurs. For each family $C_\ell$, its nearest-center distance
$\rho_\ell$ is constant on $P^0$. Define, on $e^\perp$,
\[
\Psi(y)=\sum_\ell\lambda_\ell\rho_\ell^{2-z}
\bigl(\operatorname{dist}(y,C_\ell)^z-\rho_\ell^z\bigr).
\]
For a fixed tuple $\mathbf c=(c_\ell)$, let $F_{\mathbf c}$ be the
expression obtained by replacing each $\operatorname{dist}(y,C_\ell)$
in $\Psi$ with $\|y-c_\ell\|$. It vanishes at its projected
barycenter $p$. Its gradient there is
$z(p-\sum_\ell\lambda_\ell\pi c_\ell)=0$.
Convexity therefore makes it nonnegative. Minimizing independently
over the families gives $\Psi=\min_{\mathbf c}F_{\mathbf c}\ge0$
and $\Psi(P^0)=0$.

We next show that every fixed choice of centers grows at the same rate
away from its minimizing point.
Its baseline center is $c_0=(t/\lambda_0)e_j+e$. Taking the
constant in $T$ at least one gives $\lambda_0\ge1/2$ and
$t/\lambda_0-t\le2$. Since $\xi\le1$,
$\rho_0^2=3+\xi^2+(t/\lambda_0-t)^2\le8$.
For $\|y-p\|\le1$, put $w=y-\pi c_0$ and
$R=\|y-c_0\|=\sqrt{1+\|w\|^2}<4$.
On $e^\perp$, the weighted baseline term has Hessian
\[
z\lambda_0\rho_0^{2-z}R^{z-4}
\bigl(R^2I+(z-2)ww^\top\bigr)\succeq\mu_z I,
\qquad
\mu_z=\frac z2\min\{1,3^{2-z}\}\min\{1,4^{z-4}\}>0.
\]
Indeed, the matrix in parentheses has eigenvalues
$1+\|w\|^2$ and $1+(z-1)\|w\|^2$, both at least one.
The bounds $1\le\rho_0<3$ and $1\le R<4$ then give the stated
$\mu_z$, uniformly over all tuples and dimensions, including $z=1$.
The other summands are convex, so the zero gradient at $p$ gives
$F_{\mathbf c}(y)\ge(\mu_z/2)\|y-p\|^2$ on this unit ball.
For $\|y-p\|\ge1$, convexity of this same branch gives
\[
F_{\mathbf c}(y)
\ge\|y-p\|\,F_{\mathbf c}\!\left(p+\frac{y-p}{\|y-p\|}\right)
\ge\frac{\mu_z}{2}\|y-p\|.
\]
The corresponding minimizing points run through $P^0$, and the same
constant works for every choice of centers. Taking the minimum of these
bounds gives, with
$c_z=\mu_z/2$,
\begin{equation}\label{eq:lb-certificate-growth}
\Psi(y)\ge c_z\min\{\operatorname{dist}(y,P^0)^2,
                            \operatorname{dist}(y,P^0)\}.
\end{equation}

We now bound the total value of $\Psi$ on the coreset.
Each family has at most $k$ centers, so
Lemma~\ref{lem:lb-prices} applies with zero prices. The input-cost
budget is controlled by
\[
\sum_\ell\lambda_\ell\rho_\ell^2
\le C_z\bigl[1+T(1+\sqrt D+\xi\sqrt d)\bigr]
\le C_ztD.
\]
On the circle realization, every family distance is
$\sqrt{\rho_\ell^2+\tau^2}$. Thus $\Psi(P)=O_z(n\tau^2)$.
Applying the priced comparison to each family and using the equal
total masses yields $\Psi(Q)\le C_z\varepsilon ntD$.

Every point farther than $\eta$ from $P$ is farther than
$\eta-\tau\ge3\eta/4$ from $P^0$. Consequently,
\begin{equation}\label{eq:lb-far-mass}
\mathbf 1(Q_{\mathrm{far}})\le C_z\varepsilon ntD\eta^{-2}
=\widetilde O_z(\varepsilon tn).
\end{equation}
Different groups are separated by at least
$\min\{\sqrt2,2/\sqrt D\}$. Since $\eta\ll D^{-1/2}$,
their $\eta$-neighborhoods are disjoint.
\end{proof}

\subsection{Proof of measurement}\label{sec:lb-measurement-proof}

\begin{proof}[Proof of Lemma~\ref{lem:lb-measurement}]
We construct queries that select the required groups in one copy.
Fix $a$, the sets $J_i$, and the directions $\theta_i$. Put
$\sigma_0=1/16$ and
$\zeta_i=\sum_{j\in J_i}e_j-\sum_{j\notin J_i}e_j$.

The reference center $b_a$ favors copy $a$. The terms $tf_i$ and
$\sigma_0\zeta_i$ favor row $i$ and its selected columns, while the
pair $c_i^\pm$ measures the absolute projection in direction $\theta_i$.
Giving $c_i^0,c_i^+,c_i^-$ equal squared norms makes the decrease
in squared distance from
$c_i^0$ to the nearer of $c_i^\pm$ exactly
$2t|\langle\theta_i,y\rangle|$ for $y\in e^\perp$.
For $K\in[K_0,K_0M^2]$, prescribe
\begin{equation}\label{eq:lb-query-centers}
\begin{aligned}
\pi b_a&=128tD u_a,
&\|b_a\|^2&=K-(t^2+r_0^2)+256tD,\\
\pi c_i^0&=\pi b_a+tf_i+\sigma_0\zeta_i,
&\|c_i^0\|^2&=\|b_a\|^2+(2+\sigma_0)t,\\
\pi c_i^\pm&=\pi c_i^0\pm t\theta_i,
&\|c_i^\pm\|^2&=\|c_i^0\|^2.
\end{aligned}
\end{equation}
Varying $K$ changes only the heights, providing the distance levels
used later for interpolation.
The restriction $B\le t^2$ makes every squared projected norm
$O(t^2D^2)$. The choice of $K_0$ therefore makes these centers
realizable by heights along $e$.

On a point of copy $b$, the squared distance to $b_a$ is
$K+256tD(1-\langle u_a,u_b\rangle)$. It equals $K$ when $b=a$
and is at least $K+512t$ otherwise. On row $i$ of copy $a$,
the remaining squared distances are
\[
\begin{array}{c|cc}
&\|p-c_i^0\|^2&\min_\pm\|p-c_i^\pm\|^2\\ \hline
j\in J_i&K-\sigma_0 t&K-\sigma_0 t-2t\xi|\langle\theta_i,x\rangle|\\
j\notin J_i&K+3\sigma_0 t&K+3\sigma_0 t-2t\xi|\langle\theta_i,x\rangle|.
\end{array}
\]
Other row centers have squared distance at least
$K+(2-\sigma_0)t-2t\xi>K$. These identities are exact after
the circle realization because $r_0^2$ includes $\tau^2$.

We use prices to leave the other copies on their baseline centers.
Write $b(y)=\min_j\|y-te_j\|^z$ and
$\beta_K=r_0^z-(K+128t)^\alpha$. Give the baseline centers price
zero and the auxiliary centers price $\beta_K$. Define
\[
\begin{aligned}
R_a^K(y)&=\min\{b(y),\|y-b_a\|^z+\beta_K\},\\
F_0^K(y)&=\min\{R_a^K(y),\min_i(\|y-c_i^0\|^z+\beta_K)\},\\
F_1^K(y)&=\min\{R_a^K(y),\min_{i,\pm}(\|y-c_i^\pm\|^z+\beta_K)\}.
\end{aligned}
\]
Every query uses at most $B+2q+1\le k$ centers.

We cap each point's contribution without changing the selected groups.
Put $L_K=((K+128t)^\alpha-K^\alpha)/2
=\Theta_z(tK^{\alpha-1})$, and let $(R_a^K)^-$ lower the price
of $b_a$ by $L_K$. Define
\[
\Delta_a^K
=\max\{F_0^K,(R_a^K)^-\}-\max\{F_1^K,(R_a^K)^-\},
\qquad U_a^K=R_a^K-(R_a^K)^-.
\]
Equal center norms give $F_1^K\le F_0^K\le R_a^K$ on
$e^\perp$, so $0\le\Delta_a^K\le U_a^K\le L_K$.
Moreover,
\[
\Delta_a^K
=F_0^K-F_1^K-\min\{F_0^K,(R_a^K)^-\}
                 +\min\{F_1^K,(R_a^K)^-\},
\]
a combination of four legitimate priced comparisons.

On a selected input group, the decrease from the reference center
to a row center is at most
$K^\alpha-(K-(\sigma_0+2\xi)t)^\alpha<L_K$.
Thus the cap leaves both row costs unchanged. On an unselected
group the two capped costs agree. The gaps deciding the row, copy,
and clipping comparisons are
$\Omega_z(tK^{\alpha-1})$. Within distance $2\eta$ of an ideal
point, auxiliary cost comparisons change by
$O_z(tD\eta K^{\alpha-1})$ and baseline costs by $O_z(\eta)$.
Our choices preserve every comparison, including when $z=1$,
where the smallest cost gap is $\Omega_z((DM)^{-1})$.
Hence $U_a^K=L_K$ on the near groups of copy $a$ and is zero
on all other near groups. Also, $\Delta_a^K$ vanishes on
unselected near groups, while on $Q_{aij}$ with $j\in J_i$,
\begin{equation}\label{eq:lb-near-decrement}
\Delta_a^K(y)=(K+h(y))^\alpha-(K+h(y)-u(y))^\alpha,
\qquad u(y)=2t|\langle\theta_i,y\rangle|.
\end{equation}
Here $h(y)=-\sigma_0 t+O_z(tD\eta)$ is independent of $K$,
and $|h(y)|,|h(y)-u(y)|\le K_0/4$.

We bound the error of every priced comparison used above.
Multiplying costs by $1-\varepsilon$ changes the input comparisons
by $O_z(\varepsilon K^\alpha)$. Since
$\varepsilon K/t\le C_z\varepsilon tD^2M^2\ll1$, only the active
copy can use auxiliary centers. The unpriced input cost is at most
$C_zn(1+K^\alpha/A)$. Lemma~\ref{lem:lb-prices} therefore gives
\begin{equation}\label{eq:lb-priced-budget}
|\Delta_a^K(Q)-\Delta_a^K(P)|
\le C_z\varepsilon n(1+K^\alpha/A),
\end{equation}
and the same bound holds for $U_a^K$.

We sum the far contributions using the equality of total masses.
Let $\nu_a=\sum_{i,j}\mathbf 1(Q_{aij})$. The near-group identities and
the bound for $U_a^K$ give
\[
L_K\nu_a+U_a^K(Q_{\mathrm{far}})
\le\frac{nL_K}{A}+C_z\varepsilon n(1+K^\alpha/A).
\]
Since $\sum_a\nu_a=n-\mathbf 1(Q_{\mathrm{far}})$, summing yields
\begin{equation}\label{eq:lb-far-cancellation}
\sum_aU_a^K(Q_{\mathrm{far}})
\le L_K\mathbf 1(Q_{\mathrm{far}})+C_z\varepsilon n(A+K^\alpha).
\end{equation}
This bound is independent of the selected groups and directions.

We recover their projection sums by interpolation.
Apply Lemma~\ref{lem:lb-interpolation} to
$\sum_\ell\gamma_\ell\Delta_a^{K_\ell}$.
On selected near points and selected input points it recovers
$2t|\langle\theta_i,y\rangle|$ with relative error
$C_z2^{-M}$. Since $|\langle\theta_i,y\rangle|\le\xi+\eta\le1$
on near points, the total interpolation error for copy $a$ is at
most $C_z2^{-M}t(\nu_a+n/A)$. Its far contribution is at most
$\sum_\ell|\gamma_\ell|U_a^{K_\ell}(Q_{\mathrm{far}})$.
For each copy define
$\mathcal E_a=\sup_{(J_i,\theta_i)}
|\sum_i\sum_{j\in J_i}E_{aij}(\theta_i)|$.
The priced error bound and the two preceding estimates give
\[
\begin{aligned}
2t\mathcal E_a\le{}&
C_z\varepsilon n\sum_\ell|\gamma_\ell|
\left(1+\frac{K_\ell^\alpha}{A}\right)\\
&+\sum_\ell|\gamma_\ell|U_a^{K_\ell}(Q_{\mathrm{far}})
+C_z2^{-M}t\left(\nu_a+\frac nA\right).
\end{aligned}
\]
Taking the supremum is valid because the entire right-hand side
is independent of $(J_i,\theta_i)$: in particular, $U_a^K$ uses
only the baseline centers and $b_a$.

We now average over $a$. Use
$\sum_a\nu_a=n-\mathbf 1(Q_{\mathrm{far}})\le n$ for the interpolation
error and~\eqref{eq:lb-far-cancellation} separately at each
$K_\ell$ for the far contribution. The coefficient bounds
\eqref{eq:lb-coefficients} and $A=\Theta_z(K_0^\alpha)$ give
\begin{equation}\label{eq:lb-average-error}
\frac1A\sum_a2t\mathcal E_a
\le C_z\varepsilon nK_0^{1-\alpha}M^2
+\frac{C_ztM}{A}\mathbf 1(Q_{\mathrm{far}})
+C_z2^{-M}\frac{tn}{A}.
\end{equation}
This bounds the average of the per-copy suprema; no interchange
of supremum and averaging is used.

Substituting~\eqref{eq:lb-far-mass}, the first two terms are
$O_z(\varepsilon nt^{2-z}D^{2-z}M^2)$ and
$O_z(\varepsilon nt^{2-z}D^{3-z}M^3d^4)$.
Both are at most $C_z\varepsilon nt^{2-z}\Lambda^{10}$.
The choice of $M$ absorbs the last term. Dividing by $2t$ and
applying Markov's inequality proves that at least $9A/10$ copies
satisfy $\mathcal E_a\le C_z\varepsilon nt^{1-z}\Lambda^{10}$.
\end{proof}

\subsection{Proof of counting}\label{sec:lb-counting-proof}

\begin{proof}[Proof of Lemma~\ref{lem:lb-counting} for $k\ge4$]
We show that too few representatives would force many groups to
have large projection errors. Choosing columns according to the
sign of their errors prevents these errors from cancelling.

The case $|\operatorname{supp}Q|\ge n$ is immediate from
$n\ge2AqBN$. Otherwise set $m_0=\lfloor cN/d^2\rfloor$,
where $c$ is from Lemma~\ref{lem:lb-pattern}; increase $d_0$
so that $m_0\ge cN/(2d^2)$.
Suppose $|\operatorname{supp}Q|<AqBm_0/10$.
Disjointness implies that at least $4A/5$ copies have at least
$qB/2$ groups containing at most $m_0$ representatives.
Choose such a copy that also satisfies
Lemma~\ref{lem:lb-measurement}, and call its
groups with at most $m_0$ representatives light.

Each light group has a large average projection error.
Absorb the nonnegative weights into the vectors
$Q(y)\operatorname{proj}_V(y)/(W_0\xi)$, where $V$ is the
pattern space. Equations~\eqref{eq:lb-pattern-sum}
and~\eqref{eq:lb-hard-pattern} give an average absolute error
of at least $cW_0\xi/\sqrt{Nd^3}$ over $\theta\in G$.
In each row choose one $\theta_i\in G$ maximizing the sum of
absolute errors over its light groups. Apply
Lemma~\ref{lem:lb-measurement} separately
to the positive-error and negative-error columns. We obtain
\[
\frac{cW_0\xi qB}{\sqrt{Nd^3}}
\le\sum_{(i,j)\,\mathrm{light}}|E_{aij}(\theta_i)|
\le C_z\varepsilon nt^{1-z}\Lambda^{10}.
\]
Since $n<2W_0AqB$, $A=O_z(t^zD^z)$, and
$\xi=\kappa_\xi/d$, this implies
\[
1\le\frac{C_z}{\kappa_\xi}
\varepsilon t\sqrt N\,d^{5/2}D^z\Lambda^{10}
\le\frac{C_z\sqrt{\kappa_N}}{\kappa_\xi}
\Lambda^{-15/2}<1.
\]
This contradiction proves
\begin{equation}\label{eq:lb-count-at-t}
|\operatorname{supp}Q|\ge c_z\frac{AqBN}{d^2}
=\widetilde\Omega_z\!\left(
k\varepsilon^{-2}\min\{k,t^2\}t^{z-2}\right).
\end{equation}

Equation~\eqref{eq:lb-count-at-t} proves Lemma~\ref{lem:lb-counting} for every
admissible value of $t$. We also record the following elementary
instance for the parameter regime used in the proof of
Theorem~\ref{thm:unified-lower-bound}.

We give a fixed elementary instance for the remaining scales.
Take $m=\lceil1/\varepsilon\rceil$, orthonormal vectors
$e_1,\ldots,e_k$, and centers $a_i=4e_i$, $i\in[k]$.
Around each $a_i$, put $m$ distinct circle points of
radius $\tau=(4k)^{-1/z}$ in two new orthogonal coordinates.
The query with centers $a_i$ and loads $m$ has input cost at most
$km\tau^z=m/4$. If a coreset has fewer than $k$ representatives,
one of the disjoint unit balls around the $a_i$ is empty. Sending
the required mass $m$ to that center costs at least $m$, a
contradiction. This instance has $n=km\ge k/\varepsilon$.

\end{proof}

\subsection{The cases $k=2,3$}\label{sec:lb-small-k}

For $z\in\{1,2\}$, the claimed bound is
$\widetilde\Omega_z(\varepsilon^{-2})$.
The standard $\Omega_z(k\varepsilon^{-2})$ lower bound for
unconstrained Euclidean $(k,z)$-clustering applies even when the
coreset may use arbitrary locations~\cite{CLSS22}.
It also applies here: for every fixed center tuple $C$,
\[
\operatorname{cost}_S(C)
=
\min_{h\in\mathcal H} \operatorname{cost}_S(C,h),
\]
where the minimum ranges over nonnegative loads summing to the total
mass. Thus a coreset preserving every prescribed-load cost also
preserves the ordinary clustering cost.

It remains to prove
$\widetilde\Omega_z(\varepsilon^{-z})$ for $z>2$.
We use a construction with at most two centers per query.
Whenever several input points are required near one location, we
place them at distinct, equally spaced positions on a sufficiently
small circle centered there, using two new coordinate directions.
We take enough points to ensure $n\ge k/\varepsilon$.

It suffices to consider coresets with fewer than $n$ distinct points:
otherwise, $n\ge A$ already gives the required bound. We also append
$n+1$ coordinates, all zero, to every input point. For any such
coreset $Q$, these extra coordinates allow us to choose a unit vector
$e$ perpendicular to every point of $P$ and $Q$.

We use many separated copies.
We build one bounded test for each vertex neighborhood. Far
representatives cannot supply the missing contribution for many
empty neighborhoods.
Choose $D\ge1$ maximal subject to
$\varepsilon2^{D/z}D^4\le\kappa$, and put $A=2^D$ and
$R=A^{1/z}$. The ideal input consists of the $A$ normalized
sign vectors $u_a$, with the same number of input points at each
vertex. Maximality gives
$A=\Theta_z(\varepsilon^{-z}D^{-4z})$ and
$D=O_z(\log(e/\varepsilon))$. If no such $D$ exists, the
elementary construction above suffices.

Localize around these vertices using the height-one singleton
$\{e\}$ with coefficient $1-\sqrt D/T$ and the $D$ pairs
$\{\pm Tg_r\}$ with coefficient $1/(T\sqrt D)$, where
$T=100\sqrt D$. The proof of Lemma~\ref{lem:lb-localization}
applies with total input-cost bound
$O_z(nD)$. For $\eta=\kappa_\eta/D$ and circle radius
$\tau\le\eta/4$, $\tau^2\le\varepsilon$, let
$Q_{\mathrm{far}}$ denote the restriction of $Q$ to points farther
than $\eta$ from every realized vertex group. The same argument gives
$\mathbf 1(Q_{\mathrm{far}})\le C_z\varepsilon nD^3$.
Put $r_0^2=1+\tau^2$.

For each $a$, choose $b_a$ with projection $(R/2)u_a$ and
squared norm $R^2-r_0^2+R$. Its squared distance is $R^2$ on
group $a$ and at least $R^2+2R/D$ on every other group.
Put $L_*=\kappa_*R^{z-1}/D$,
$\beta=r_0^z-R^z-2L_*$, and define
\[
U_a(y)=\min\{\|y\|^z,\|y-b_a\|^z+\beta+L_*\}
      -\min\{\|y\|^z,\|y-b_a\|^z+\beta\}.
\]
Then $0\le U_a\le L_*$, with value $L_*$ near group $a$
and zero near all other groups. Choose $\kappa_*$ small and
$\kappa_\eta\ll\kappa_*$ to preserve these comparisons.
They also survive multiplication of costs by $1-\varepsilon$,
since $\varepsilon RD\ll1$. Each input assignment costs
$O_z(n+nR^z/A)=O_z(n)$, so
$|U_a(Q)-nL_*/A|\le C_z\varepsilon n$.

The same total-mass calculation as in~\eqref{eq:lb-far-cancellation}
gives
\[
\sum_aU_a(Q_{\mathrm{far}})
\le L_*\mathbf 1(Q_{\mathrm{far}})+C_z\varepsilon nA.
\]
If $E$ vertex neighborhoods are empty, their tests receive weight
only from $Q_{\mathrm{far}}$. Summing the lower bounds for these
tests therefore gives
\[
\frac EA
\le\frac{\mathbf 1(Q_{\mathrm{far}})}n
             +C_z\frac{\varepsilon A}{L_*}
\le C_z(\varepsilon D^3+\varepsilon RD)<\frac12.
\]
At least $A/2$ disjoint neighborhoods contain representatives,
proving the $\widetilde\Omega_z(\varepsilon^{-z})$ bound for integer $z>2$ and
completing the proof of Lemma~\ref{lem:lb-counting}.

\subsection{Proofs of the analytic facts}\label{sec:lb-analytic}

\begin{proof}[Proof of Lemma~\ref{lem:lb-pattern}]
Varying the input weights produces a family of target projection
sums. We bound its volume from below, then show that approximations
using few vectors cover less volume.

We first bound the eigenvalues of the matrix
$Z_{\theta x}=|\langle\theta,x\rangle|/N$.
Identify $G$ with sign vectors where $x$ and $-x$ represent the same
element. Propositions~\ref{prop:fourier-symmetry}
and~\ref{prop:fourier-matrix} give the eigenvalue at each even level $\ell$:
\[
a_\ell=\frac1d\mathbb E\!\left[
\left|\sum_{r=1}^d s_r\right|\prod_{r=1}^{\ell}s_r\right],
\]
where the $s_r$ are independent uniform signs.
Put $\nu=d/2-1$. Averaging the first two signs uses
$(|v+2|+|v-2|-2|v|)/4=\mathbf1_{\{v=0\}}$ for even $v$.
Consequently,
\[
a_{2j+2}=\frac{[X^\nu](1-X)^{2j}(1+X)^{2\nu-2j}}
                    {d\,4^\nu},\qquad 0\le j\le\nu.
\]
Double-counting pairs of subsets of sizes $2j$ and $\nu$, with
sign $(-1)^{|\text{intersection}|}$, gives
\[
\binom{2\nu}{2j}[X^\nu](1-X)^{2j}(1+X)^{2\nu-2j}
=\binom{2\nu}{\nu}[X^{2j}](1-X^2)^\nu.
\]
It follows that
\begin{equation}\label{eq:lb-eigenvalues}
a_{2j+2}
=\frac{(-1)^j}{d\,4^\nu}
  \frac{\binom{2j}{j}\binom{2(\nu-j)}{\nu-j}}{\binom{\nu}{j}}.
\end{equation}
The estimates $\binom{2r}{r}\ge c4^r/\sqrt{r+1}$ and
$\binom{\nu}{j}\le C2^\nu/\sqrt{\nu+1}$ give
$|a_{2j+2}|\ge c/(d2^\nu\sqrt{\nu+1})
\ge c/\sqrt{Nd^3}$. Also $a_0\ge a_2>0$.
Thus every eigenvalue has magnitude at least
$\sigma=c/\sqrt{Nd^3}$.

We compare the volume of all target vectors with that of sparse
approximations.
The set $Z((1,2)^G)$ has volume at least $\sigma^N$.
Put $\rho=\sigma/100$ and
$\|b\|_*=N^{-1}\sum_{\theta\in G}|b_\theta|$.
The second and fourth moments of a sign sum imply
\[
\frac{\|y\|}{\sqrt{3d}}
\le\frac1N\sum_{\theta\in G}|\langle\theta,y\rangle|
\le\frac{\|y\|}{\sqrt d}.
\]
Every target has coordinate average at most $2/\sqrt d$.
Thus any list approximating a target within $\rho$ satisfies
$\sum_r\|y_r\|\le10$.

Put $m_*=\lfloor cN/d^2\rfloor\ge1$, increasing $d_0$ if
necessary, and pad every shorter list by zero. Round each vector
to a finite Euclidean net with resolution $\rho/(8m_*)$ in the ball
of radius ten.
The projection error changes by at most $\rho/8$. For sufficiently
small $c$, there are at most
$(1+160m_*/\rho)^{m_*d}\le2^N$ rounded lists.
A closed radius-$2\rho$ ball in $\|\cdot\|_*$ has volume at most
$(4e\rho)^N$. The union of these balls therefore has volume at
most $(8e\rho)^N<\sigma^N$. Some target lies outside their union
and hence at distance greater than $\rho$ from every such list.
The complement is open, so its weights can be chosen rational.
Adjusting $c$ proves the lemma.
\end{proof}

\begin{samepage}
\begin{proof}[Proof of Lemma~\ref{lem:lb-interpolation}]
We normalize the cost difference and view it as a function of
$r=1/K$. Its value at zero is the desired decrement $u$, which
we approximate by interpolation at finitely many positive values of $r$.
For $0\le r\le K_0^{-1}$, put
\[
g(r)=\int_{h-u}^{h}(1+rv)^{\alpha-1}\,dv,\qquad g(0)=u.
\]
For $r>0$, this is
$((1+rh)^\alpha-(1+r(h-u))^\alpha)/(\alpha r)$.
On $0\le r\le K_0^{-1}$, truncating its Taylor expansion at
degree $M-1$ has error at most
$C_\alpha M^{C_\alpha}4^{-M}u$.

Use the nodes $r_\ell=K_0^{-1}\sin^2(\ell\pi/(2M))$,
$\ell=1,\ldots,M$. Their Lagrange weights for evaluation at zero
are $b_\ell=2(-1)^{\ell+1}$ for $\ell<M$ and
$b_M=(-1)^{M+1}$, as follows by substituting the nodes in
$b_\ell=\prod_{j\ne\ell}(-r_j)/(r_\ell-r_j)$.
Polynomial exactness and $\sum_\ell|b_\ell|\le2M$ give
$|\sum_\ell b_\ell g(r_\ell)-u|\le C_\alpha2^{-M}u$.
Set $K_\ell=1/r_\ell$ and
$\gamma_\ell=b_\ell K_\ell^{1-\alpha}/\alpha$ to obtain
\eqref{eq:lb-interpolation}.

Finally, $\sin(\ell\pi/(2M))\ge\ell/M$, so
$K_\ell\le K_0M^2/\ell^2$ and
$\sum_\ell K_\ell\le CK_0M^2$.
This proves the first bound in~\eqref{eq:lb-coefficients}.
For the second, use $K_\ell^{1-\alpha}\le K_0^{1-\alpha}$
when $\alpha\ge1$, and
$K_\ell^{1-\alpha}\le K_0^{1-\alpha}M^2/\ell^2$ when
$0<\alpha<1$. The last bound follows directly from
$|\gamma_\ell|K_\ell^{\alpha-1}=|b_\ell|/\alpha$.
\end{proof}
\end{samepage}

\providecommand{\eps}{\varepsilon}
\providecommand{\R}{\mathbb R}
\providecommand{\E}{\mathbb E}
\providecommand{\cost}{\operatorname{cost}}
\providecommand{\dist}{\operatorname{dist}}
\providecommand{\supp}{\operatorname{supp}}
\providecommand{\sgn}{\operatorname{sgn}}
\providecommand{\ip}[2]{\langle #1,#2\rangle}
\providecommand{\norm}[1]{\lVert #1\rVert}
\providecommand{\pos}[1]{(#1)_+}
\providecommand{\avnorm}[1]{\lVert #1\rVert_{1,\mathrm{av}}}

\section{Lower Bounds for Unconstrained Clustering}
\label{sec:unconstrained-lower-bounds}

We prove coreset lower bounds for unconstrained Euclidean $(k,z)$-clustering.
Here $\widetilde\Omega_z$ suppresses constants depending only on $z$
and factors polynomial in $\log(ek/\varepsilon)$.

\begin{theorem}\label{thm:unc-main}
For every fixed real $z\ge1$, every integer $k\ge2$, and every $0<\eps<1$,
there is a finite unweighted Euclidean point set $P$ such that
every $\eps$-coreset $Q$ with arbitrary locations and nonnegative weights
has size
\begin{equation}\label{eq:unc-main-bound}
 \widetilde\Omega_z\!\left(
 k\eps^{-2}\min\bigl\{\eps^{-z},\,k^{z/(z+2)}\bigr\}\right).
\end{equation}
\end{theorem}

We construct a rationally weighted instance. Clearing denominators and
replacing integer weights by repeated points gives an unweighted instance;
rescaling any coreset's weights back preserves its size and guarantee.

We place a hard point pattern in many cells. A cell represented by too
few coreset points has a noticeable error for some center query. We
design queries that select cells with errors of the same sign, making
those errors add. The coreset guarantee then forces many cells to have
many representatives.

We first explain this argument for $k$-means and for coresets supported
on the input, where every representative already belongs to a cell.
A localization lemma then extends the argument to arbitrary coreset
locations: it assigns representatives to cells while approximately
preserving the particular cost differences used in the proof. We state
the two main lemmas and complete the $k$-means argument before proving
them. Finally, we explain the changes for general $z$.

\subsection{The $k$-means construction and main argument}
\label{sec:unc-input}\label{sec:unc-main-lemmas}

The input consists of the points
\begin{equation}\label{eq:unc-point}
 p_{hij,a}^{\pm}=
 \underbrace{Lg_h}_{\text{copy}}
 +\underbrace{\ell e_j}_{\text{column}}
 +\underbrace{f_i}_{\text{row}}
 \ \pm\underbrace{\delta x_a}_{\text{pattern}},
\end{equation}
where
\[
 L=\Theta(\sqrt k/\varepsilon),\qquad
 \ell=\Theta(k^{1/4}),\qquad
 \delta=\Theta(1/d),
\]
and $d$ is the dimension of the pattern space, specified below.
Each point has weight $w_a/2$. Here $h,i,j$ index the copies, rows, and
columns, respectively, and $a$ indexes the pattern vectors.
The four families $\{g_h\}$, $\{e_j\}$, $\{f_i\}$, and $\{x_a\}$
lie in mutually orthogonal subspaces. Vectors within a family need
not be orthogonal; in particular, the row vectors $f_i$ need not be.
The reserve directions for the query centers are orthogonal to all
four subspaces.
There are $\Theta(\sqrt k)$ copies, $\Theta(k)$ rows, and
$\Theta(\sqrt k)$ columns, giving $\Theta(k^2)$ cells $(h,i,j)$.
This construction applies in the small-$\varepsilon$ regime
$\varepsilon<k^{-1/4}$; simpler constructions handle the boundary
cases below.

\paragraph{Cell positions.}
Let $g_h$ be the vertices of a centered regular simplex of side length
$1$, one per copy, and set $o_h=Lg_h$.
Choose orthonormal column vectors $e_j$ spanning $E$, and unit row
vectors $f_i$ in $F$ satisfying
\[
 \dim F=d_{\rm row}=\Theta(\log k),
 \qquad \langle f_i,f_{i'}\rangle\le\tfrac12\quad(i\ne i').
\]
Such row vectors exist by applying the Johnson--Lindenstrauss lemma
to orthonormal vectors and the origin, with constant distortion,
and normalizing the images of the vectors.
Cell $(h,i,j)$ is centered at $o_h+\ell e_j+f_i$: the copy origins
are distance $L$ apart, columns are separated at scale $\ell$, and
rows at scale $1$. The reserve dimension is specified in the
localization proof.

\paragraph{The pattern in a cell.}
In the $d$-dimensional pattern space $U$, take one
representative from each opposite pair of normalized sign vectors:
\[
 \Sigma=\{\pm d^{-1/2}\}^d,\qquad
 x_1,\ldots,x_N\in\Sigma,\qquad N=2^{d-1}.
\]
Choose $d$ so that, in the regime where this construction is used,
\[
 N=\widetilde\Theta\!\left(\frac{1}{\varepsilon^2\sqrt k}\right),
 \qquad d=1+\log_2N=O(\log(k/\varepsilon)).
\]
The precise choice of $d$ is made in the theorem proof.
The weights $w\in(1,2)^N$ are chosen by Lemma~\ref{lem:unc-cell-hardness}
and are the same in every cell. Each cell contains $2N$ points within
distance $\delta$ of its center, so the input has
$\Theta(k^2N)=\widetilde\Theta(k^{3/2}\varepsilon^{-2})$ points in
total. Their weights are $\Theta(1)$, so the total input weight $n$
has the same order.

The symmetric pairs let center queries measure absolute inner products.
The following elementary identity explains why.
\begin{claim}[Cost reduction for a symmetric pair]
\label{clm:unc-symmetric-pair}
If $\|a\|=\|b\|$, then
$\|x-a\|^2-\|x-b\|^2=2\langle x,b-a\rangle$.
Consequently, adding $b$ to the baseline center set $\{a\}$ reduces
the total squared cost of the two unit-weight points $x,-x$ by
$2|\langle x,b-a\rangle|$.
\end{claim}
\begin{proof}
Expand the two squared distances. Their constant terms cancel, and
the differences for $x$ and $-x$ are opposite. Each point switches
only when its difference is positive, so the total reduction is
$[2\langle x,b-a\rangle]_++[-2\langle x,b-a\rangle]_+
=2|\langle x,b-a\rangle|$.\qedhere
\end{proof}

\paragraph{Selecting cells when the coreset is supported on the input.}
Write $H$, $q$, and $B$ for the
numbers of copies, rows, and columns. We take
\[
 H=\lceil\ell^2\rceil,\qquad
 q=\Theta(k),\qquad
 B=\lfloor\ell^2\rfloor,
\]
with constants chosen so that every query uses at most $k$ centers.
The total number of cells is $J=H\,q\,B$,
and their total weight is $n=J\sum_a w_a$.

Temporarily suppose that $Q$ is supported on $P$. We test one copy
at a time, using one test center per row to select cells and keeping
the other copies' costs fixed. Fix a copy $h$. For each row
$i$, choose a unit direction $v_i\in U$ and signs
$\sigma_{ij}\in\{-1,1\}$ for its columns. A positive sign selects
cell $(h,i,j)$; a negative sign leaves it untested. Write
$\sigma_i=\sum_j\sigma_{ij}e_j$, and take $u_0$ orthogonal to the
input. Set $s=1/64$ and
$\Gamma^2=2\ell^2+Bs^2-2\ell(1+s)>0$. Compare the center sets
\begin{equation}\label{eq:unc-selecting-centers}
 \begin{aligned}
 C_h^0&=\{o_{h'}+\ell e_j:h'\ne h,\ j\in[B]\}
       \cup\{o_h+\Gamma u_0\},\\
 C_h^1&=C_h^0\cup\{o_h+s\sigma_i+\ell f_i+\ell v_i:i\in[q]\}.
 \end{aligned}
\end{equation}
The baseline set $C_h^0$ has one center for the active copy and column
anchors for the others. The larger set adds one test center per row.
In that center, $s\sigma_i$ selects columns, $\ell f_i$ distinguishes
rows, and $\ell v_i$ measures inner products in the pattern space.
Both queries use at most $k$ centers. We can pad smaller center sets
with sufficiently distant centers without changing their costs on
the finite sets under consideration.

The choice of $\Gamma$ makes the baseline center and row $i$'s test
center equally far from the origin of every selected cell in row $i$.
For a point with pattern coordinate $\pm\delta x_a$ in that row and
column $j$, baseline squared cost minus test-center squared cost is
\begin{equation}\label{eq:unc-input-score}
 2\ell s(\sigma_{ij}-1)\ \pm\ 2\ell\delta\langle x_a,v_i\rangle.
\end{equation}
If the cell is selected, the first term vanishes and
Claim~\ref{clm:unc-symmetric-pair} applies. If it is unselected,
the first term is $-4\ell s$ and neither point switches, since $\delta<2s$.
Wrong-row centers give negative differences because
$\langle f_i,f_{i'}\rangle\le1/2$, and the other copies keep their
nearest column anchors. Thus a selected cell's total cost reduction is
\[
 S_w(v)=\ell\delta\sum_{a=1}^Nw_a|\langle x_a,v\rangle|.
\]
For the coreset, let $u_y=\pm\delta x_a$ be the pattern coordinate of
a point $y$ in cell $(h,i,j)$, and let $\omega_y$ be its weight.
The same query reduces that cell's coreset cost by
\[
 g_{ij}(v)=2\ell\sum_{y\text{ in cell }(h,i,j)}
 \omega_y\langle u_y,v\rangle_+.
\]
Both input queries have cost $O(n)$: only the active copy pays
distances of order $\ell$, and its mass is $n/H$ with $H\ge \ell^2$.
Subtracting their coreset guarantees therefore gives, for every
choice of signs and directions,
\begin{equation}\label{eq:unc-supported-error}
 \left|\sum_{i,j:\sigma_{ij}=1}
 \bigl(g_{ij}(v_i)-S_w(v_i)\bigr)\right|\le C\varepsilon n.
\end{equation}

\paragraph{Adding the cell errors.}
For fixed directions $(v_i)$, select the cells with positive error in
\eqref{eq:unc-supported-error}, then those with negative error.
The two bounds imply
$\sum_{i,j}|g_{ij}(v_i)-S_w(v_i)|\le C\varepsilon n$.
We average this inequality over independent uniform $v_i\in\Sigma$.
Since $S_w(v)=S_w(-v)$, averaging each cell's cost reductions for
$v$ and $-v$ cannot increase its average absolute error. This gives
\[
 f_{ij}(v):=\frac{g_{ij}(v)+g_{ij}(-v)}2
 =\ell\sum_{y\text{ in cell }(h,i,j)}\omega_y|\langle u_y,v\rangle|,
 \qquad
 \sum_{i,j}\avnorm{f_{ij}-S_w}\le C\varepsilon n,
\]
where $\avnorm g=N^{-1}\sum_{a=1}^N|g(x_a)|$.
For even $g$, this is also its average absolute value on $\Sigma$.
Although cells in one row share a direction, averaging controls the
sum of their individual average errors. We do not need to choose a
different direction for every cell.

The next lemma makes this inequality incompatible with too few
representatives. We allow arbitrary bounded vectors $u_r$ in its
statement, because these are what remain after localization.
Fix a sufficiently small absolute constant $c_0>0$, and choose the
constant in $\delta=\Theta(d^{-1})$ sufficiently small relative to
$c_0$. Set
\begin{equation}\label{eq:unc-counting-parameters}
 \begin{aligned}
 L_0&=\log\frac{CJNd}{\delta},
 &m_0&=\left\lfloor\frac{N}{100dL_0}\right\rfloor,\\
 \Lambda&=\ell\delta,
 &\eta&=\frac{\Lambda\sqrt N}{100d^3}.
 \end{aligned}
\end{equation}
Thus $m_0$ is $N$ up to logarithmic factors, and $\eta$ is the error
forced by using at most $m_0$ representatives.

\begin{lemma}[One cell needs many representatives]
\label{lem:unc-cell-hardness}
There is a $w\in(1,2)^N$ such that
$\avnorm{S_w-f}>\eta$ for every function
\[
 f(v)=\ell\sum_{r=1}^m\omega_r|\langle u_r,v\rangle|,
 \qquad m\le m_0,\quad
 \omega_r\ge0,\quad \sum_r\omega_r\le4JN,\quad \|u_r\|\le c_0.
\]
\end{lemma}

\paragraph{Extending the argument to arbitrary locations.}
A point of an arbitrary coreset need not lie in any input cell. We
prove separately that we can assign the relevant points to cells and
retain a bounded pattern vector for each one, while preserving the
selected-cell inequality. This uses only the special center queries
above and auxiliary queries controlling the column, row, and pattern
coordinates. Put $\kappa=C(1+\sqrt{d_{\rm row}}+\sqrt d)$.

\begin{lemma}[Localization for the selecting queries]
\label{lem:unc-localization}\label{lem:unc-cell-error}
For every $\varepsilon$-coreset $Q$ with at most $JN$ points, there
are at least $H/2$ copies $h$ with disjoint subsets $Q'_h\subseteq Q$,
fixed cell labels $(i_y,j_y)$, and fixed vectors $\|u_y\|\le c_0$.
Their retained weights have total at most $2n$. For each such copy,
put $g_{ij}(v)=2\ell\sum_{y\in Q'_h:(i_y,j_y)=(i,j)}
\omega_y\langle u_y,v\rangle_+$. Then, for every sign array $\sigma$
and unit directions $v_i\in U$,
\begin{equation}\label{eq:unc-localized}
 \left|\sum_{i,j:\sigma_{ij}=1}
 \bigl(g_{ij}(v_i)-S_w(v_i)\bigr)\right|
 \le\kappa\varepsilon n.
\end{equation}
\end{lemma}

This is the only extra ingredient needed for arbitrary coreset
locations. The representatives need not become input points: their
pattern vectors may be arbitrary. Since their cell labels are fixed,
the preceding positive/negative selection and opposite-direction
averaging apply without change. Writing
$f_{ij}(v)=\ell\sum_{y\in Q'_h:(i_y,j_y)=(i,j)}
\omega_y|\langle u_y,v\rangle|$, they give, for each retained copy,
\begin{equation}\label{eq:unc-cell-errors}
 \sum_{i,j}\avnorm{f_{ij}-S_w}\le2\kappa\varepsilon n.
\end{equation}
Every cell function has total weight at most $2n<4JN$, as required
by Lemma~\ref{lem:unc-cell-hardness}.

\paragraph{Counting representatives.}
Each cell with at most $m_0$ representatives contributes more than
$\eta$ to the sum in~\eqref{eq:unc-cell-errors}. If
\begin{equation}\label{eq:unc-precision}
 \varepsilon\le\frac{\Lambda}{1600\kappa H\sqrt N\,d^3},
\end{equation}
then $n<2H\,q\,B\,N$ gives $2\kappa\varepsilon n<q\,B\eta/4$.
Thus fewer than $q\,B/2$ cells in each of these copies can have at most
$m_0$ representatives. Since their subsets are disjoint,
$|Q|>Jm_0/4$. If $|Q|>JN$ to begin with, this conclusion already holds.

Two simpler constructions handle the remaining parameter ranges.
We state them for all $z\ge1$, since we will also use them in the extension
below, and prove them in Section~\ref{sec:unc-endpoints}.

\begin{lemma}[Coarse precision and the baseline]\label{lem:unc-endpoints}
For every fixed $z\ge1$, every $k\ge2$, and every $0<\eps<1$, there are
finite point sets for which every
$\varepsilon$-coreset with arbitrary locations and nonnegative weights
has size at least, respectively,
\begin{equation}\label{eq:unc-endpoint-bounds}
 c_z k\min\{k,\eps^{-(z+2)}\}
 \qquad\text{and}\qquad c_z k\eps^{-2}.
\end{equation}
The two bounds may use different inputs.
\end{lemma}

\begin{proof}[Proof of Theorem~\ref{thm:unc-main} for $k$-means]
For sufficiently large $k$, choose
\[
 \begin{aligned}
 \ell&=(k/4096)^{1/4}, &H&=\lceil \ell^2\rceil,\\
 q&=\lfloor k/32\rfloor, &B&=\lfloor \ell^2\rfloor.
 \end{aligned}
\]
Then $\ell$ is sufficiently large, the center budget holds, and $J\asymp k^2$.
For $\varepsilon<k^{-1/4}$, choose the largest even $d\ge8$, if one
exists, for which
\begin{equation}\label{eq:unc-d-choice}
 \varepsilon \ell\,2^{(d-1)/2}d^4\kappa(d)\le a,
 \qquad \kappa(d)=C(1+\sqrt{d_{\rm row}}+\sqrt d),
\end{equation}
where $a>0$ is sufficiently small. Since $\Lambda/H\asymp\delta/\ell$
and $\delta=\Theta(1/d)$, this implies~\eqref{eq:unc-precision}.
Maximality, by considering $d+2$, gives
\begin{equation}\label{eq:unc-d-scale}
 Nd^8\kappa^2\asymp(\varepsilon \ell)^{-2},
 \qquad d,L_0,\kappa^2=O(\log(ek/\varepsilon)).
\end{equation}
If $N\ge200dL_0$, then $m_0\ge N/(200dL_0)$, and the two lemmas give
\begin{equation}\label{eq:unc-fine-bound}
 |Q|>\frac{Jm_0}{4}
 =\widetilde\Omega\!\left(\frac{J}{\varepsilon^2\ell^2}\right)
 =\widetilde\Omega(k^{3/2}\varepsilon^{-2}).
\end{equation}

If no $d$ satisfies~\eqref{eq:unc-d-choice}, its failure at $d=8$
gives $(\varepsilon \ell)^{-2}=O(\log(ek/\varepsilon))$.
If $d$ exists but $N<200dL_0$, then~\eqref{eq:unc-d-scale} gives
$(\varepsilon \ell)^{-2}=O(d^9L_0\kappa^2)$, again a polylogarithmic
factor. In either case the target is at most $k^2$ times such a factor,
and the coarse bound gives $\Omega(k^2)$.

For $\varepsilon\ge k^{-1/4}$, the coarse bound gives
$\Omega(k\varepsilon^{-4})$. For bounded $k$, the baseline
$\Omega(k\varepsilon^{-2})$ suffices. This proves
$\widetilde\Omega(k\varepsilon^{-2}\min\{\varepsilon^{-2},\sqrt k\})$.
\end{proof}

\subsection{Hardness of one cell: Lemma~\ref{lem:unc-cell-hardness}}

\begin{proof}[Proof of Lemma~\ref{lem:unc-cell-hardness}]
Evaluate each cell's cost reduction at the $N$ directions $x_b$.
Varying the input weights produces a full-dimensional set of these
$N$-dimensional vectors. Sums from few coreset points have a small net.
We show that the neighborhoods of this net have too little volume to
cover the input vectors, giving the required weights.

\paragraph{Cost reductions of the input pattern.}
Let $\mathsf M$ be the $N\times N$ matrix with entries
\begin{equation}\label{eq:unc-response-matrix}
 \mathsf M_{ba}=|\langle x_b,x_a\rangle|,
 \qquad (S_w(x_b))_{b=1}^N=\Lambda\mathsf M w.
\end{equation}
Column $a$ corresponds to a pattern point and row $b$ to a test
direction. Thus the input vectors fill $\Lambda\mathsf M[1,2]^N$.
To bound its volume, we lower-bound the singular values of $\mathsf M$.
The Fourier facts used here are recalled in
Appendix~\ref{sec:unc-fourier-basics}.

Put $\psi(y)=d^{-1}\sum_{j=1}^d y_j$ for $y\in\{-1,1\}^d$.
The inner product of two normalized sign vectors is $\psi$ evaluated
at the coordinatewise product of their signs. By
Propositions~\ref{prop:fourier-symmetry} and~\ref{prop:fourier-matrix},
the eigenvalues of $\mathsf M$ are $Na_t$ at even levels $t$,
where $a_t$ is the Fourier coefficient of $|\psi|$ at that level.
The calculation in~\eqref{eq:lb-eigenvalues} gives
\begin{equation}\label{eq:unc-walsh-coefficients}
 a_t=(-1)^{t/2-1}
 \frac{(t-3)!!(d-t-1)!!}{d(d-2)!!}
 \quad(2\le t\le d,\ t\text{ even}),
 \qquad a_0=(d-1)a_2.
\end{equation}
Here $m!!=m(m-2)\cdots$, with $(-1)!!=0!!=1$.
Writing $r=d/2-1$ and $t=2j+2$, the central-binomial estimate gives
\[
 |a_{2j+2}|=
 \frac{\binom{2j}{j}\binom{2(r-j)}{r-j}}{d\,4^r\binom rj}
 \ge\frac1{d(2j+1)(2(r-j)+1)2^r}
 \ge\frac1{d^3\sqrt N}.
\]
We used $\binom{2u}{u}\ge4^u/(2u+1)$ and $\binom rj\le2^r$.
Also $a_2\ge1/[d(d-1)]$ and $a_0\ge d^{-1}$.
Consequently,
\begin{equation}\label{eq:unc-walsh-lower}
 \min_{t\text{ even}}|a_t|\ge\frac1{d^3\sqrt N},
 \qquad s_{\min}(\mathsf M)\ge\frac{\sqrt N}{d^3}.
\end{equation}

\paragraph{Cost reductions of few representatives.}
Let $W_0=4JN$, and let $\mathcal F_m$ be the function family in the
lemma with at most $m$ points. Write $K(u;v)=\ell|\langle u,v\rangle|$.
For unit $v$ and $\|u\|,\|u'\|\le c_0$,
\[
 |K(u;v)|\le \ell,\qquad
 |K(u;v)-K(u';v)|\le \ell\|u-u'\|.
\]
For $m=m_0\ge1$, round each weight down to a multiple of
$\eta/(16m\ell)$, and approximate each $u$ by a net inside its ball at
accuracy $\eta/(16mW_0\ell)$. The resulting finite family $\mathcal G$
approximates every $f\in\mathcal F_m$ within $\eta/4$, uniformly in $v$.
Its size satisfies
\[
 \log|\mathcal G|
 \le m(d+1)\log\left(1+\frac{CmW_0\ell}{\eta}\right)
 \le5mdL_0\le N/20.
\]
Indeed, substituting $\eta=\ell\delta\sqrt N/(100d^3)$ and $m\le N$
bounds the quantity inside the logarithm by
$1+CJN^{3/2}d^3/\delta$. Choose the constant in $L_0$ large enough
to bound this logarithm by $4L_0$, and use $d+1\le5d/4$.
If $m_0=0$, take $\mathcal G=\{0\}$.

\paragraph{Choosing the weights.}
The set $\Lambda\mathsf M[1,2]^N$ has volume at least
$(\Lambda\sqrt N/d^3)^N$. A ball of radius $2\eta$ in
$\avnorm{\cdot}$ is an ordinary $\ell_1$ ball of radius $2N\eta$,
whose volume is at most $(4e\eta)^N$. Since $|\mathcal G|<2^N$,
the union of these balls around $\mathcal G$ has volume at most
\[
 (8e\eta)^N
 =\left(\frac{8e\Lambda\sqrt N}{100d^3}\right)^N
 <\left(\frac{\Lambda\sqrt N}{2d^3}\right)^N.
\]
The closed balls cannot cover its interior.
Because $\mathsf M$ is invertible, the uncovered vectors correspond
to a nonempty open set of weights in $(1,2)^N$; choose a rational $w$ there.
Every $f\in\mathcal F_{m_0}$ is within $\eta/4$ of some
$g\in\mathcal G$, whereas $\avnorm{S_w-g}>2\eta$. Thus
\begin{equation}\label{eq:unc-hard-cloud}
 \avnorm{S_w-f}>\eta\qquad(f\in\mathcal F_{m_0}).\qedhere
\end{equation}
\end{proof}

\subsection{Localizing arbitrary coreset points: Lemma~\ref{lem:unc-localization}}
\label{sec:unc-cell-error-proof}

\begin{proof}[Proof of Lemma~\ref{lem:unc-localization}]
We show that the selecting queries from~\eqref{eq:unc-selecting-centers}
approximately measure cell cost reductions even when the coreset
points have arbitrary locations. Auxiliary queries leave the input
cost unchanged but reward deviations from the intended columns and
rows, or large pattern coordinates. Their coreset guarantees bound
the total effect of these deviations. We can then replace the
relevant coordinates in the cost-reduction formula and recover the
same selected-cell inequality as in the supported case.

\paragraph{Associating points with cells.}
Choose the reserve space in the input construction to have dimension
$JN+2$. Fix a coreset $Q$ with $|Q|\le JN$. The reserve space then
contains a unit vector $u_0$ orthogonal to every
point of $Q$. It is also orthogonal to the input by construction.
Thus moving a center in this direction adds the same squared-distance
term at every input and coreset point, with no cross term.
The input and reserve space were fixed before $Q$; the coreset
guarantee allows us to choose $u_0$ after seeing $Q$.
All queries below use at most $k$ centers;
when needed, pad them with distant centers on the $u_0$-axis without
changing costs on $P$ or $Q$.
Let
\[
 \mathcal A=\{o_h+\ell e_j:h\in[H],\ j\in[B]\},\qquad
 \rho(y)=\dist(y,\mathcal A),\qquad
 \rho_0=(1+\delta^2)^{1/2}.
\]
Every input point is at distance $\rho_0$ from its nearest anchor.
The anchor query and a center sent to infinity imply
\begin{equation}\label{eq:unc-mass-moment}
 \sum_Q\omega_y\rho(y)^2=(1\pm\varepsilon)\rho_0^2n,
 \qquad \sum_Q\omega_y=(1\pm\varepsilon)n\le2n.
\end{equation}

Let $Q_h=\{y\in Q:\|y-o_h\|\le L/10\}$, and call the other points
far. Since $\|o_h-o_{h'}\|=L$ for $h\ne h'$, the sets $Q_h$ are
disjoint. For $y\in Q_h$, write
\[
 E_y=\Pi_E(y-o_h),\qquad F_y=\Pi_F(y-o_h),\qquad U_y=\Pi_U(y-o_h),
\]
and fix nearest-column and nearest-row labels
\[
 j_y\in\arg\min_j\|E_y-\ell e_j\|,\qquad
 i_y\in\arg\min_i\|F_y-f_i\|,\qquad b_y=E_y-\ell e_{j_y}.
\]
The nearest row also maximizes $\langle F_y,f_i\rangle$.

All local queries below retain the inactive copies' anchors, and their
active centers lie within $C\ell$ of the active origin. A point of
$Q_h$ has distance at most $L/10+C\ell$ to its local centers and at
least $9L/10-C\ell$ to the other copies' centers. Thus near points
stay in their own copy, and inactive near points have unchanged costs.
Far points have $\rho(y)\ge L/20$. Two such queries differ in squared
cost there by at most $C\ell\rho(y)$, so their total far difference is
at most $C(\ell/L)n\le\varepsilon n$ by~\eqref{eq:unc-mass-moment}.
Every query has input cost $O(n)$: the active copy has mass $n/H$,
its distances are $O(\ell)$, and $H\ge \ell^2$.

\paragraph{Controlling the column coordinates.}
For each anchor $a$, choose a unit vector $\theta_a\in E$.
Compare the baseline $\mathcal A+u_0$ with the query that also includes
$a\pm\theta_a$ for every anchor. These at most $3H\,B$ centers leave
the input cost unchanged. At a coreset point with nearest anchor $a(y)$,
the squared gain is at least
$2|\langle \Pi_E(y-a(y)),\theta_{a(y)}\rangle|$.
All gains are nonnegative, so their weighted sum is $O(\varepsilon n)$.
Averaging normalized sign vectors $\theta_a$, then using
$\|b\|_1\le\sqrt{B}\|b\|$, gives
\[
 \sum_Q\omega_y\|\Pi_E(y-a(y))\|_1\le CB\varepsilon n.
\]
Since $B\le H$, at least $H/2$ copies form a set $\mathcal H$ with
\begin{equation}\label{eq:unc-quadratic-column}
 D_h^{\rm col}:=\sum_{Q_h}\omega_y\|b_y\|_1\le C\varepsilon n
 \qquad(h\in\mathcal H).
\end{equation}

\paragraph{Controlling the row and pattern coordinates.}
Work relative to an active origin $o_h$, keeping the inactive anchors.
Use row baselines $\ell f_i+\ell u_0$ and put $\ell_{\rm test}=\ell/16$.
For arbitrary unit $\theta_i\in F$, add
\[
 \ell f_i\pm\ell_{\rm test}\theta_i+\lambda_i^\pm u_0,
 \qquad
 (\lambda_i^\pm)^2=\ell^2-\ell_{\rm test}^2
 \mp2\ell_{\rm test}(\ell-1)\langle f_i,\theta_i\rangle>0.
\]
The pair improves row $i$'s squared distance by
$2\ell_{\rm test}|\langle F_y-f_i,\theta_i\rangle|$.
An input's own-row gain is zero. Each wrong row starts at least $\ell$
farther in squared distance and improves by at most
$4\ell_{\rm test}=\ell/4$, so the input cost is unchanged.
Using the coreset point's winning row $i_y$ and averaging normalized
sign vectors in $F$ yields
\begin{equation}\label{eq:unc-quadratic-row}
 \sum_{Q_h}\omega_y\|F_y-f_{i_y}\|
 \le C\sqrt{d_{\rm row}}\,\varepsilon n/\ell.
\end{equation}

Similarly, add $\ell f_i\pm\ell_{\rm test}v_i+\lambda u_0$ to the row
baselines, where $v_i\in U$ is unit and
$\lambda^2=\ell^2-\ell_{\rm test}^2+2\ell_{\rm test}\delta$.
The input gains nothing, whereas a coreset point gains at least
$2\ell_{\rm test}(|\langle U_y,v_{i_y}\rangle|-\delta)_+$.
For a normalized random sign vector $v$, we have
$\E|\langle u,v\rangle|\ge\|u\|/\sqrt{2d}$.
When $\|u\|>c_0$, our sufficiently small choice of $\delta$ makes the expected
positive part at least $\|u\|/(2\sqrt{2d})$. Hence
\begin{equation}\label{eq:unc-quadratic-pattern}
 \sum_{\substack{y\in Q_h\\\|U_y\|>c_0}}\omega_y\|U_y\|
 \le C\sqrt d\,\varepsilon n/\ell.
\end{equation}
These tests use at most $(H-1)B+3q\le k$ centers. The coreset guarantee
and the far-point bound justify all the local gain estimates above.

\paragraph{Approximating the selecting queries.}
Fix $h\in\mathcal H$, a sign array $\sigma\in\{-1,1\}^{q\times B}$,
and unit directions $v_1,\ldots,v_{q}\in U$. Use the center sets
$C_h^0,C_h^1$ from~\eqref{eq:unc-selecting-centers}, with the reserve
direction chosen above. Their squared-cost reduction at $y\in Q_h$
is $\max\{0,\max_i a_i(y)\}$, where
\begin{equation}\label{eq:unc-affine-score}
 a_i(y)=2s\langle\sigma_i,E_y\rangle
 +2\ell\langle F_y,f_i\rangle+2\ell\langle U_y,v_i\rangle-2\ell(1+s).
\end{equation}
On the input, this reduces to~\eqref{eq:unc-input-score}; its total
cost reduction is exactly $\sum_{\sigma_{ij}=1}S_w(v_i)$.
We now approximate the coreset reduction by the same cellwise formula.
Replace $F_y$ by $f_{i_y}$ in every score, and set $u_y=U_y$ when
$\|U_y\|\le c_0$ and $u_y=0$ otherwise.
Equations~\eqref{eq:unc-quadratic-row} and~\eqref{eq:unc-quadratic-pattern}
bound the change in total gain by
$C(\sqrt{d_{\rm row}}+\sqrt d)\varepsilon n$.
The modified gain at each point is at most $2s\|E_y\|_1$.
Discard points with $\|b_y\|_1\ge \ell/2$; their total modified gain is
at most $6sD_h^{\rm col}=O(\varepsilon n)$, since
$\|E_y\|_1\le \ell+\|b_y\|_1\le3\|b_y\|_1$ there.
Let $Q'_h$ be the retained set.

For a retained point, $\|E_y\|_1<3\ell/2$, so its fixed row $i_y$ beats
every other row by more than $\ell/2$. Replacing $E_y$ by $\ell e_{j_y}$
in that row changes its score by less than $s\ell$ and keeps the same
winning row. Its total effect is at most
$2sD_h^{\rm col}=O(\varepsilon n)$.
The final score is
$2\ell s(\sigma_{i_yj_y}-1)+2\ell\langle u_y,v_{i_y}\rangle$.
Since $\|u_y\|\le c_0<2s$, its positive part is zero for a negative
cell sign and $2\ell\langle u_y,v_{i_y}\rangle_+$ for a positive sign.

Writing $g_{ij}$ as in the lemma, the final cellwise formula therefore
approximates the original coreset cost reduction as follows:
\[
 \left|\cost_2(Q,C_h^0)-\cost_2(Q,C_h^1)
       -\sum_{i,j:\sigma_{ij}=1}g_{ij}(v_i)\right|
 \le C(1+\sqrt{d_{\rm row}}+\sqrt d)\varepsilon n.
\]
This includes the far-point contribution; inactive near points have
unchanged costs. Both input query costs are $O(n)$, so their coreset
guarantees give~\eqref{eq:unc-localized}, choosing the constant in
$\kappa$ sufficiently large. The retained points, their labels, and
$u_y$ were fixed independently of $\sigma$ and $(v_i)$.
The sets $Q'_h$ lie in disjoint $Q_h$ and retain their weights, whose
total is at most $2n$.\qedhere
\end{proof}

\subsection{Extension to general powers}
\label{sec:unc-general-powers}

We now prove Theorem~\ref{thm:unc-main} for every fixed $z\ge1$ with
$z\ne2$. We use the same selecting queries and the same argument
adding the cell errors. Two ingredients change: a cell's cost reduction
is now nonlinear, and localization must also control a coreset point's
baseline distance. We state these changes and complete the parameter
calculation before proving them.

Put $\alpha=z/2$. Keep the construction and query centers above, but use
$H=\lceil \ell^z\rceil$ copies, take $\ell\ge \ell_z$ sufficiently large, and
choose the constant in $\delta=\Theta_z(1/d)$ sufficiently small.
Continue to require $3H\,B+3q+2\le k$ and reset $L=C_z\ell^2/\varepsilon$,
with $C_z$ sufficiently large.
The active input's squared baseline distance is
\begin{equation}\label{eq:unc-A}
 A=\ell^2+\rho_0^2+\Gamma^2,\qquad 2\ell^2\le A\le4\ell^2.
\end{equation}
The input pattern's cost reduction in a selected cell is now
\begin{equation}\label{eq:unc-pattern-response}
 S_w(v)=\sum_{a=1}^N\frac{w_a}{2}
 \left[A^\alpha-\bigl(A-2\ell\delta|\langle x_a,v\rangle|\bigr)^\alpha\right].
\end{equation}
A coreset point's cost reduction also depends on its squared baseline
distance $\beta$. Before and after averaging opposite directions, its
unit-weight contribution is
\begin{equation}\label{eq:unc-kernels}
 \begin{aligned}
 K_+(\beta,u;v)&=\beta^\alpha-
       \bigl(\beta-2\ell\langle u,v\rangle_+\bigr)^\alpha,\\
 K(\beta,u;v)&=\frac{K_+(\beta,u;v)+K_+(\beta,u;-v)}2
 =\frac{\beta^\alpha-(\beta-2\ell|\langle u,v\rangle|)^\alpha}{2}.
 \end{aligned}
\end{equation}
The allowed parameters will satisfy $\ell^2\le\beta\le8\ell^2$ and
$\|u\|\le c_0$, so all powered bases are positive.
Set
\[
 \Lambda=\alpha \ell\delta A^{\alpha-1},\qquad
 \eta=\frac{\Lambda\sqrt N}{100d^3},\qquad
 \kappa=C_z(1+\sqrt{d_{\rm row}}+\sqrt d).
\]
Keep $L_0$ and $m_0$ from~\eqref{eq:unc-counting-parameters}, allowing
the constant in $L_0$ to depend on $z$.

For a supported coreset point, $\beta=A$ and $u=\pm\delta x_a$.
Thus the selecting queries give the same exact supported-case argument,
with $K_+$ in place of the positive-part function and $K$ in place of the
absolute inner product. For arbitrary locations, we establish the
following extensions of the two lemmas:
\begin{enumerate}[label=\textup{(\roman*)},leftmargin=*]
\item Lemma~\ref{lem:unc-cell-hardness} holds with
$f(v)=\sum_{r=1}^m\omega_rK(\beta_r,u_r;v)$ and the additional
parameters $\beta_r\in[\ell^2,8\ell^2]$.
\item Lemma~\ref{lem:unc-localization} holds with additional fixed
parameters $\beta_y\in[\ell^2,8\ell^2]$, with
\[
 g_{ij}(v)=\sum_{\substack{y\in Q'_h\\(i_y,j_y)=(i,j)}}
 \omega_yK_+(\beta_y,u_y;v).
\]
\end{enumerate}
Since $S_w$ is even and $K$ averages the two opposite-direction
contributions, the same selection and averaging argument gives
\eqref{eq:unc-cell-errors}, now with
$f_{ij}(v)=\sum_y\omega_yK(\beta_y,u_y;v)$ over the corresponding
cell. The counting step is unchanged: under
\eqref{eq:unc-precision}, each of at least $H/2$ copies needs more
than $q\,B\,m_0/2$ representatives, giving $|Q|>Jm_0/4$.

\begin{proof}[Proof of Theorem~\ref{thm:unc-main} for general $z$]
For $k$ above a sufficiently large $z$-dependent constant, choose
\[
 \begin{aligned}
 \ell&=(k/4096)^{1/(z+2)}, &H&=\lceil \ell^z\rceil,\\
 q&=\lfloor k/32\rfloor, &B&=\lfloor \ell^2\rfloor.
 \end{aligned}
\]
The center budget holds and $J\asymp_z k^2$.
Since $A\asymp \ell^2$, we have
$\Lambda\asymp_z\delta \ell^{z-1}$ and $\Lambda/H\asymp_z\delta/\ell$.
Thus for $\varepsilon<k^{-1/(z+2)}$ we choose $d$ by
\eqref{eq:unc-d-choice}, with a sufficiently small $z$-dependent
constant $a_z$. It again ensures~\eqref{eq:unc-precision} and gives
\eqref{eq:unc-d-scale}, with constants depending on $z$.
Whenever $N\ge200dL_0$, the extended lemmas therefore yield
\[
 |Q|>\frac{Jm_0}{4}
 =\widetilde\Omega_z\!\left(\frac{k^2}{\varepsilon^2\ell^2}\right)
 =\widetilde\Omega_z\!\left(k^{(2z+2)/(z+2)}\varepsilon^{-2}\right).
\]
If $d$ does not exist or $N<200dL_0$, the same calculation as in the
$k$-means proof shows that $(\varepsilon \ell)^{-2}$ is polylogarithmic;
the coarse bound $\Omega_z(k^2)$ suffices.
For $\varepsilon\ge k^{-1/(z+2)}$, that bound instead gives
$\Omega_z(k\varepsilon^{-(z+2)})$. For bounded $k$, the baseline
$\Omega_z(k\varepsilon^{-2})$ suffices. This proves the theorem.
\end{proof}

It remains to justify the two extensions.

\subsubsection{Hardness of one cell for general powers}

The volume argument is unchanged once we verify a singular-value bound
for the new matrix of cost reductions and a net bound for sums of $K$.
For the matrix, put
\[
 \theta=\frac{2\ell\delta}{A},\qquad
 \Psi_\theta(t)=\frac{1-(1-\theta|t|)^\alpha}{\alpha\theta}.
\]
Now let $\mathsf M_{ba}=\Psi_\theta(\langle x_b,x_a\rangle)$.
Equation~\eqref{eq:unc-pattern-response} gives the same identity
$(S_w(x_b))_{b=1}^N=\Lambda\mathsf M w$.
By Proposition~\ref{prop:fourier-matrix}, its eigenvalues are
$N\widehat{\Psi_\theta\circ\psi}(S)$ at even levels.
We show that these coefficients differ from the $k$-means coefficients
$a_{|S|}$ by at most a small relative amount. An additive estimate would
not suffice, since some $a_t$ are very small.

We use the coefficients in~\eqref{eq:unc-walsh-coefficients}.
Besides the uniform lower bound in~\eqref{eq:unc-walsh-lower}, they satisfy
\[
 |a_t|\ge d^{-t}\qquad(2\le t\le d,\ t\text{ even}).
\]
Indeed, $a_2\ge d^{-2}$, and successive nonzero levels have ratio
$|a_{t+2}/a_t|=(t-1)/(d-t-1)\ge d^{-1}$.

We next bound the coefficients of odd powers of $|\psi|$ relative
to those of $|\psi|$. Let $g$ be invariant under coordinate permutations
and satisfy $g(-y)=g(y)$. Write its coefficients as $c_t$, according
to their even level, and measure their relative sizes by
\[
 \norm{g}_*=\max_{t\text{ even}}\frac{|c_t|}{|a_t|}.
\]
Since $\psi^2=d^{-1}+2d^{-2}\sum_{i<j}y_i y_j$, the level coefficients
$c'_t$ of $\psi^2g$ satisfy
\[
 c'_t=\frac{d+2t(d-t)}{d^2}c_t
 +\frac{t(t-1)}{d^2}c_{t-2}
 +\frac{(d-t)(d-t-1)}{d^2}c_{t+2},
\]
with nonexistent endpoint terms omitted. Divide by $|a_t|$ and
use~\eqref{eq:unc-walsh-coefficients}. For even $2\le t\le d$,
the diagonal term contributes at most $\norm g_*$.
For $t\ge4$, the lower coefficient after weighting is
$t(t-1)(d-t+1)/(d^2(t-3))\le1$; at $t=2$ it is
$2(d-1)/d^2\le1$. The upper coefficient is
$(d-t)(t-1)/d^2\le1/4$ when present.
At level zero, the total is at
most $(2/d)\norm{g}_*$. Thus
$\norm{\psi^2g}_*\le4\norm{g}_*$.
Starting with $g=|\psi|$ and iterating gives
\begin{equation}\label{eq:unc-odd-powers}
 \bigl|\widehat{|\psi|^{2j+1}}(S)\bigr|
 \le4^j|a_{|S|}|
 \qquad(j\ge0,\ |S|\text{ even}).
\end{equation}

We now compare $\Psi_\theta\circ\psi$ with $|\psi|$.
Put $C_{\rm ser}=e^\alpha/\alpha$ to bound the series coefficients of
$\Psi_\theta$.
Choose the constant in $\delta$ so that
$\delta\le\alpha e^{-\alpha}/(1000d)$. Since $A\ge2\ell^2$, we have
$0<\theta\le\delta/\ell\le(1000C_{\rm ser}d)^{-1}$.
The uniformly convergent binomial expansion is
\[
 \Psi_\theta(t)=|t|+\sum_{\nu\ge2}b_\nu\theta^{\nu-1}|t|^\nu,
 \qquad
 b_\nu=\frac{(-1)^{\nu+1}}{\alpha}\binom{\alpha}{\nu}.
\]
We have $|b_\nu|\le C_{\rm ser}$: up to $\nu=\lceil\alpha\rceil$,
use $|\binom{\alpha}{\nu}|\le\alpha^\nu/\nu!\le e^\alpha$;
thereafter the absolute binomial coefficients decrease, or the series
terminates.

Fix a nonempty even set $S$, and write $t=|S|$.
We bound the odd and even powers in this expansion separately.
By~\eqref{eq:unc-odd-powers}, the odd powers beyond the leading term
contribute at most
\[
 \frac{4C_{\rm ser}\theta^2}{1-4\theta^2}|a_t|
 \le\frac{|a_t|}{500}.
\]
For the even powers, note that every Fourier coefficient of
$\psi^{2j}$ is nonnegative: expanding into sign monomials and using
$y_i^2=1$ preserves nonnegative coefficients.
In the geometric series for $(1-\theta\psi)^{-1}$, the constant
term and all odd powers of $\psi$ have zero coefficient at our
nonempty even set $S$.
Consequently, the absolute contribution of the even powers is at most
\begin{align*}
 \frac{C_{\rm ser}}{\theta}
 \widehat{(1-\theta\psi)^{-1}}(S)
 &=\frac{C_{\rm ser}}{\theta}\int_0^\infty e^{-s}
   \sinh(\theta s/d)^t\cosh(\theta s/d)^{d-t}\,ds\\
 &\le\frac{C_{\rm ser}t!(\theta/d)^t}
              {\theta(1-\theta)^{t+1}}.
\end{align*}
The equality follows from the integral representation of
$(1-\theta\psi)^{-1}$ and independence of the signs. The inequality
uses $\sinh x\le xe^x$ and $\cosh x\le e^x$ for $x\ge0$.
Since $(1-\theta)^{t+1}\ge1/2$, $t!\le d^{t-1}$, and
$|a_t|\ge d^{-t}$, the last expression is at most
$2C_{\rm ser}(d\theta)^{t-1}|a_t|\le|a_t|/500$.

At level zero, it suffices to average the pointwise bound
$|\Psi_\theta(t)-|t||\le C_{\rm ser}\theta|t|^2/(1-\theta)
\le |t|/(500d)$.
Combining this with the two bounds above gives, for every even set $S$,
\begin{equation}\label{eq:unc-relative-perturbation}
 \bigl|\widehat{\Psi_\theta\circ\psi}(S)-a_{|S|}\bigr|
 \le\frac{|a_{|S|}|}{250}.
\end{equation}
In particular, the perturbed coefficient has magnitude at least
$|a_{|S|}|/2$.

Proposition~\ref{prop:fourier-matrix}, together with
\eqref{eq:unc-walsh-lower} and~\eqref{eq:unc-relative-perturbation}, gives
\begin{equation}\label{eq:unc-cloud-spectrum}
 s_{\min}(\mathsf M)\ge\frac{\sqrt N}{2d^3}.
\end{equation}

For the net bound, write $a=\beta/\ell^2\in[1,8]$. The kernel satisfies
\begin{align}
 |K(\ell^2a,u;v)|&\le C_z\ell^{z-1},\notag\\
 |K(\ell^2a,u;v)-K(\ell^2a',u';v)|
 &\le C_z\ell^{z-1}(|a-a'|+\|u-u'\|).
 \label{eq:unc-kernel-regularity}
\end{align}
To see this, write
$K(\ell^2a,u;v)=\tfrac12\ell^z[a^\alpha-(a-\xi)^\alpha]$, where
$\xi=2|\langle u,v\rangle|/\ell$.
Both bases lie in $[1/2,8]$. The derivatives of the bracketed
difference in $a$ and $\xi$ are $O_z(\xi)$ and $O_z(1)$,
respectively, giving both estimates.

Use the same rounding as in the proof of
Lemma~\ref{lem:unc-cell-hardness}, replacing the factor $\ell$ by
$C_z\ell^{z-1}$ and also rounding $a\in[1,8]$ at accuracy
$\eta/(16mW_0C_z\ell^{z-1})$. The net still has uniform error at most
$\eta/4$, and now
\[
 \log|\mathcal G|
 \le m(d+2)\log\left(1+\frac{C_zmW_0\ell^{z-1}}{\eta}\right)
 \le5mdL_0\le N/20.
\]
Here $\Lambda\asymp_z\delta \ell^{z-1}$ gives the same bound inside
the logarithm, and $d+2\le5d/4$.
The singular-value bound~\eqref{eq:unc-cloud-spectrum} gives input
volume at least $(\Lambda\sqrt N/(2d^3))^N$, still larger than the
volume covered by the net's $2\eta$-balls. The same choice of
weights therefore proves~\eqref{eq:unc-hard-cloud} for the new function
family. This establishes the first extension.

\subsubsection{Localization for general powers}

Use the same anchors, near sets $Q_h$, and cell labels as in the
$k$-means proof. The mass and anchor estimates now read
\[
 \sum_Q\omega_y=(1\pm\varepsilon)n,\qquad
 \sum_Q\omega_y\rho(y)^z=(1\pm\varepsilon)\rho_0^zn.
\]
The mean-value theorem bounds the difference of two query costs at a
far point by $C_z\ell\rho(y)^{z-1}$. Thus their total far difference is
at most $C_z(\ell/L)n\le\varepsilon n$.
Every input query still costs $O_z(n)$ because $H\ge \ell^z$.

\paragraph{Discarding unsuitable radii.}
For general powers we need to control a coreset point's distance from
the anchors. Define, for $t\ge0$,
\[
 \Phi_z(t)=\sgn(1-\alpha)
 \big[(1+t^2)^\alpha-2^{\alpha-1}(1+t^{2\alpha})\big].
\]
Strict convexity or concavity gives $\Phi_z(t)\ge0$, with equality
only at $t=1$. Also $\Phi_z(0)=|1-2^{\alpha-1}|>0$ and
$\Phi_z(t)/(1+t^z)\to|1-2^{\alpha-1}|$ as $t\to\infty$.
The query $\mathcal A+\rho_0u_0$ has squared coreset distances
$\rho(y)^2+\rho_0^2$ and input cost $2^\alpha\rho_0^zn$.
Combining its guarantee with the mass and anchor estimates gives
\[
 \sum_Q\omega_y\rho_0^z\Phi_z(\rho(y)/\rho_0)
 \le2^{\alpha+1}\rho_0^z\varepsilon n.
\]
Consequently,
\begin{equation}\label{eq:unc-bad-mass}
 \sum_{y:\rho(y)\notin[1/2,2]}\omega_y(1+\rho(y)^z)
 \le C_z\varepsilon n.
\end{equation}
Let $S_h=\{y\in Q_h:\rho(y)\in[1/2,2]\}$.
At least $H/2$ copies form a set $\mathcal H$ with discarded weight
and cost at most $C_z\varepsilon n/H$ in each copy.
Its contribution to a local gain is at most
$C_z\sum_{Q_h\setminus S_h}\omega_y(\ell^z+\rho(y)^z)
=O_z(\varepsilon n)$, since $\ell^z/H\le1$.

\paragraph{Controlling the projections.}
The row and pattern tests from the $k$-means proof still leave input
costs unchanged. On $S_h$, their squared distances lie in
$[\ell^2/1024,8\ell^2]$: points have norm at most $\ell+2$ relative to $o_h$,
and the test centers have reserve components at least $\ell/2$.
On this interval, a decrease $\Delta$ in squared distance gives a
decrease of at least $c_z\ell^{z-2}\Delta$ in power cost.
The same averaging arguments therefore give
\begin{align}
 \sum_{S_h}\omega_y\|F_y-f_{i_y}\|
 &\le C_z\sqrt{d_{\rm row}}\,\varepsilon n/\ell^{z-1},
 \label{eq:unc-flat-row}\\
 \sum_{\substack{y\in S_h\\\|U_y\|>c_0}}\omega_y\|U_y\|
 &\le C_z\sqrt d\,\varepsilon n/\ell^{z-1}.
 \label{eq:unc-flat-cloud}
\end{align}

For the columns we use two additional tests. First, compare the
baselines $\ell e_j+\ell_{\rm test}u_0$ with the query that also contains
$\ell e_j\pm\ell_{\rm test}e_j$, where $\ell_{\rm test}=\ell/16$.
Input costs are unchanged, and a point's nearest pair gives squared
gain at least $2\ell_{\rm test}|(b_y)_{j_y}|$.
On $S_h$ the relevant squared distances are at least
$(\ell_{\rm test}-2)^2\ge \ell^2/1024$, so the same conversion gives
\begin{equation}\label{eq:unc-flat-radial}
 \sum_{S_h}\omega_y|(b_y)_{j_y}|
 \le C_z\varepsilon n/\ell^{z-1}.
\end{equation}

Second, add $\ell f_i\pm s\sigma_i+\lambda u_0$ to the row baselines,
where $s=1/64$ and $\lambda^2=\ell^2+2\ell s-Bs^2$.
The pair's squared distance is its row baseline plus
$2\ell s-2s|\langle\sigma_i,E_y\rangle|$, so the input cost is unchanged.
At a coreset point's winning row, the squared gain is at least
$2s(\sigma_{i_yj_y}\langle\sigma_{i_y},b_y\rangle)_+$.
Therefore, for every sign array,
\begin{equation}\label{eq:unc-positive-column}
 P(\sigma):=\sum_{S_h}\omega_y
 (\sigma_{i_yj_y}\langle\sigma_{i_y},b_y\rangle)_+
 \le C_z\varepsilon n/\ell^{z-2}=:E_{\rm col}.
\end{equation}
We need absolute values, without losing a factor depending on $B$.
Fix $\sigma$ and independently flip its coordinates with probability
$1/4$. At one point write $i=i_y$, $j=j_y$, and put
\[
 X=\sum_{r\ne j}\sigma_{ij}\sigma_{ir}(b_y)_r,
 \qquad
 \widetilde X=\sum_{r\ne j}\xi_{ir}
 \sigma_{ij}\sigma_{ir}(b_y)_r,
\]
where the $\xi$ are the flip signs. Then $\E\widetilde X=X/2$ and
$\widetilde X$ is independent of $\xi_{ij}$. Jensen's inequality gives
\[
 \E\big((b_y)_j+\xi_{ij}\widetilde X\big)_+
 \ge\tfrac34(X/2)_++\tfrac14(-X/2)_+-|(b_y)_j|
 \ge |X|/8-|(b_y)_j|.
\]
Summing and applying~\eqref{eq:unc-positive-column} to every flipped
array yields
$\sum_{S_h}\omega_y|\langle\sigma_{i_y},b_y\rangle|
\le8E_{\rm col}+9\sum_{S_h}\omega_y|(b_y)_{j_y}|$.
Using~\eqref{eq:unc-flat-radial}, we obtain
\begin{equation}\label{eq:unc-flat-sign}
 \sup_\sigma\sum_{S_h}\omega_y|\langle\sigma_{i_y},b_y\rangle|
 \le C_z\varepsilon n/\ell^{z-2}.
\end{equation}
Points may share flips; only their marginal expectations were used.
The tests use at most $(H-1)B+3q$ or $(H+2)B$ centers and fit the
center budget.

\paragraph{Approximating the selecting query.}
Use the same $C_h^0,C_h^1$ and scores $a_i(y)$ as in
\eqref{eq:unc-affine-score}. Put $\beta_y=\|y-o_h\|^2+\Gamma^2$.
The gain at a near point is now
\[
 \beta_y^\alpha-
 \bigl(\beta_y-\max\{0,\max_i a_i(y)\}\bigr)^\alpha.
\]
The same calculation on the input gives exactly
$\sum_{i,j:\sigma_{ij}=1}S_w(v_i)$, with the new $S_w$.
The far and discarded points contribute only $O_z(\varepsilon n)$.

For $y\in S_h$, we have $\ell^2\le\beta_y\le8\ell^2$,
$\|F_y\|,\|U_y\|,\|b_y\|\le2$, and $\|E_y\|_1\le3\ell$.
Keep $\beta_y$ fixed while replacing $F_y$ by $f_{i_y}$ and replacing
$U_y$ by $u_y=0$ when $\|U_y\|>c_0$.
All scores before and after these changes have absolute value at most
$20\ell$. Thus the powered bases stay in $[\ell^2/2,8\ell^2]$, and the gain is
$C_z\ell^{z-2}$-Lipschitz in the maximum score.
Equations~\eqref{eq:unc-flat-row} and~\eqref{eq:unc-flat-cloud}
bound the total change by
$C_z(\sqrt{d_{\rm row}}+\sqrt d)\varepsilon n$.

The fixed row $i_y$ now beats every other row by at least
$\ell-4s\|E_y\|_1-4\ell c_0>\ell/2$.
Replace $E_y$ by $\ell e_{j_y}$ in that row's score. The change is at most
$2s\|b_y\|_1\le4s\ell=\ell/16$, so the row still wins, and
\eqref{eq:unc-flat-sign} bounds the total change in powered gain by
$O_z(\varepsilon n)$.
The final score is the same as in the quadratic proof. Its positive
part vanishes in an unselected cell and equals
$2\ell\langle u_y,v_{i_y}\rangle_+$ in a selected one.

Take $Q'_h=S_h$ and
$g_{ij}(v)=\sum_{y\in Q'_h:(i_y,j_y)=(i,j)}
\omega_yK_+(\beta_y,u_y;v)$.
We have proved~\eqref{eq:unc-localized} for these cost reductions.
All retained sets, labels, and parameters are fixed independently of
the selecting queries, and their total weight is at most $2n$.
This establishes the localization extension; the selection and averaging
argument above then gives~\eqref{eq:unc-cell-errors}.

\subsection{The remaining precision ranges: Lemma~\ref{lem:unc-endpoints}}
\label{sec:unc-endpoints}
\begin{proof}[Proof of Lemma~\ref{lem:unc-endpoints}]

Fix $z\ge1$ and put $\alpha=z/2$. We prove the two bounds using
separate inputs.

\subsubsection{The coarse-precision bound}

For coarse precision, use one point in each cell of an orthogonal grid.
We choose the parameters afresh for this construction.
Choose $\ell\ge \ell_{0,z}\ge4$ and take
\[
 \begin{aligned}
 q&=\lfloor k/2\rfloor, &B&=\lfloor \ell^2\rfloor,\\
 H&=\lceil \ell^z\rceil, &n&=H\,q\,B.
 \end{aligned}
\]
We require $H\,B\le k/16$ and $\varepsilon \ell\le c_{\rm coarse}$;
the constants $\ell_{0,z}$ and $c_{\rm coarse}>0$ will be fixed below.
Take mutually orthogonal unit vectors
$e_1,\ldots,e_{B},f_1,\ldots,f_{q}$ and an additional orthogonal reserve
space of dimension $n$. In a further orthogonal subspace, let
$g_1,\ldots,g_{H}$ be the vertices of a centered regular simplex of
side length $1$. Set
\[
 L=K_{\rm sep}\ell/\varepsilon,\qquad o_h=Lg_h.
\]
The input and its column anchors are
\[
 \begin{aligned}
 P&=\{p_{hij}=o_h+\ell e_j+f_i:h\in[H],\ i\in[q],\ j\in[B]\},\\
 \mathcal A&=\{o_h+\ell e_j:h\in[H],\ j\in[B]\}.
 \end{aligned}
\]
Suppose that a coreset $Q$ has fewer
than $n/16$ positive-weight sites. Choose a unit reserve vector $u_0$
orthogonal to every site of $Q$. It is also orthogonal to $P$ and
$\mathcal A$. As in Section~\ref{sec:unc-cell-error-proof}, sending a single center
to infinity gives
$\sum_Q\omega_y=(1\pm\eps)n$.

We first control points far from every copy.
Write $\rho_y=\dist(y,\mathcal A)$. As before, let $Q_h$ contain the
coreset points within distance $L/10$ of $o_h$, and put
$Q_{\mathrm{far}}=Q\setminus\bigcup_hQ_h$. The anchor query has input
cost $n$, so $\sum_Q\omega_y\rho_y^z\le(1+\eps)n$.
Every local query below retains the inactive anchors and replaces the
active anchors by a nonempty set of centers within $2\ell$ of $o_h$.
For sufficiently large $K_{\rm sep}$, a point of $Q_h$ stays in its own copy
under all such queries: its local distance is at most $L/10+2\ell$,
whereas any other copy is at distance at least $9L/10-2\ell$.
Each query is at Hausdorff distance at most $3\ell$ from $\mathcal A$.
Since $\rho_y\ge L/20$ on $Q_{\mathrm{far}}$, the mean-value theorem gives,
for any two such queries $C,C'$,
\begin{equation}\label{eq:unc-coarse-far}
 \sum_{Q_{\mathrm{far}}}\omega_y
 \big|\dist(y,C)^z-\dist(y,C')^z\big|
 \le C_z\frac \ell L\sum_Q\omega_y\rho_y^z
 \le C_z\frac \ell L n.
\end{equation}
All queries used below have at most $(H-1)B+q+1\le k$ centers and
input cost at most $C_zn$: active points cost at most $C_z\ell^z$ each,
and $H\ge \ell^z$. Their paired coreset error is therefore at most
$C_z\eps n$.

We use row centers to force most of the mass close to the grid.
In copy $h$, compare the baseline center $o_h+\ell u_0$ with the query that
also includes $o_h+\ell f_i$ for every $i\in[q]$.
For $y\in Q_h$, write $y'=y-o_h$. Its best row projection and
baseline squared distance are
\[
 a_y=\max\{0,\max_i\ip{y'}{f_i}\},\qquad \beta_y=\ell^2+\norm{y'}^2.
\]
Orthogonality of $u_0$ gives the exact gain
\[
 \begin{aligned}
 D_y&=\beta_y^\alpha-(\beta_y-2\ell a_y)^\alpha,\\
 G_\ell&=(2\ell^2+1)^\alpha-(2\ell^2+1-2\ell)^\alpha
 \end{aligned}
\]
for a coreset site and an input point, respectively.
The gain at an inactive near site is zero; the total far gain is bounded
by~\eqref{eq:unc-coarse-far}.

For $z=2$, these gains are $2\ell a_y$ and $2\ell$.
Summing the comparisons over all $H\le2\ell^2$ copies yields
$\sum_{\mathrm{near}}\omega_ya_y\ge n-C\eps \ell n$.
Snap each near site to a nearest column anchor, adding a maximizing $f_i$
when $a_y>0$. Write $\widehat{y}$ for its snap; when $a_y=0$, this is a dummy site.
Then
$\norm{y-\widehat{y}}^2\le\rho_y^2+1-2a_y$. The anchor and mass bounds imply
\begin{equation}\label{eq:unc-coarse-movement-two}
 \sum_{\mathrm{near}}\omega_y\norm{y-\widehat{y}}^2\le C\eps \ell n.
\end{equation}
In this case call every near site good. No bound on its norm is needed.

For $z\ne2$, we first control the distance from the anchors.
The query $\mathcal A+u_0$ has input cost $2^\alpha n$ and coreset
cost $\sum_Q\omega_y(1+\rho_y^2)^\alpha$.
Apply the function $\Phi_z$ from Section~\ref{sec:unc-general-powers}, now with
$\rho_0=1$.
Direct differentiation gives $\Phi_z''(1)=\alpha2^\alpha|1-\alpha|>0$.
Together with its positivity away from $1$ and the endpoint estimates
proved there, this gives $\Phi_z(t)\ge c_z(t-1)^2$ on $[1/2,2]$ and
$\Phi_z(t)\ge c_z(1+t^z)$ outside that interval.
The mass and two anchor estimates give
$\sum_Q\omega_y\Phi_z(\rho_y)\le2^{\alpha+1}\eps n$.
Call sites with $\rho_y\in[1/2,2]$ good and all others bad. Every good
site is near a copy, and
\begin{equation}\label{eq:unc-coarse-radial}
 \sum_{\mathrm{good}}\omega_y(\rho_y-1)^2\le C_z\eps n,
 \qquad
 \sum_{\mathrm{bad}}\omega_y(1+\rho_y^z)\le C_z\eps n.
\end{equation}
Consequently the good mass is $n+O_z(\eps n)$ and
$\sum_{\mathrm{good}}\omega_y\rho_y^2\le n+C_z\sqrt\eps\,n$;
the latter follows by expanding $\rho_y^2$ about $1$ and applying
Cauchy--Schwarz.

We now apply the row comparisons to these good sites.
Write $y-o_h=\ell e_j+v$ with $\norm v=\rho_y\le2$. Then $0\le a_y\le2$,
$|\beta_y-(2\ell^2+1)|\le C\ell$, and both squared distances in $D_y$ belong
to $[\ell^2,3\ell^2]$ for sufficiently large $\ell_{0,z}$.
With $c_\ell=2\alpha \ell(2\ell^2+1)^{\alpha-1}$, the mean-value theorem gives
$D_y=c_\ell a_y+O_z(\ell^{z-2})$ and $G_\ell=c_\ell+O_z(\ell^{z-2})$.
A near bad site's gain is at most $C_z(\ell^z+\rho_y^z)$.
When all copy comparisons are summed, each such site is charged only
in its own copy. Since $c_\ell$ is between positive $z$-dependent
multiples of $\ell^{z-1}$,~\eqref{eq:unc-coarse-far}
and~\eqref{eq:unc-coarse-radial} yield
\begin{align*}
 c_\ell\sum_{\mathrm{good}}\omega_ya_y
 &\ge nc_\ell-C_z\big[\eps H+\ell^{z-2}+\eps \ell^z+H\ell/L\big]n,\\
 \sum_{\mathrm{good}}\omega_ya_y
 &\ge n-C_z(\eps \ell+\ell^{-1})n.
\end{align*}
Using the same snapping rule as above gives
\[
 \sum_{\mathrm{good}}\omega_y\|y-\widehat y\|^2
 \le\sum_{\mathrm{good}}\omega_y(\rho_y^2+1-2a_y)
 \le C_z(\varepsilon \ell+\ell^{-1}+\sqrt\varepsilon)n.
\]
Together with the quadratic case, this yields
\begin{equation}\label{eq:unc-coarse-movement}
 E_{\mathrm{tot}}:=\sum_{\mathrm{good}}\omega_y\norm{y-\widehat{y}}^2
 \le\eta_z n,
 \qquad
 \eta_z=\begin{cases}
 C\eps \ell,&z=2,\\
 C_z(\eps \ell+\ell^{-1}+\sqrt\eps),&z\ne2.
 \end{cases}
\end{equation}
For $z=2$ this is~\eqref{eq:unc-coarse-movement-two}.

We select one sparse copy for which both approximation errors are small.
Let $S$ be the snapped good-site measure, combining equal locations.
It has fewer than $n/16$ occupied grid locations, so more than $7H/8$
copies contain at most $q\,B/2$ such locations. Dummy anchors are not
counted as grid locations. Write $W_h,E_h$ for the good mass and
movement energy in copy $h$. Cauchy--Schwarz gives
$\sum_h\sqrt{W_hE_h}\le C_z\sqrt{\eta_z}\,n$.
For $z\ne2$, set
$b_h=\sum_{Q_h\cap\mathrm{bad}}\omega_y(1+\rho_y^z)$; for $z=2$,
set $b_h=0$. Then $\sum_hb_h\le C_z\eps n$.
Averaging $\sqrt{W_hE_h}/\sqrt{\eta_z}+b_h/\eps$ over the sparse
copies selects one copy $h$ with
\begin{equation}\label{eq:unc-coarse-selected}
 \sqrt{W_hE_h}\le C_z\sqrt{\eta_z}\,q\,B,
 \qquad b_h\le C_z\eps q\,B.
\end{equation}

We distinguish the missing grid locations while leaving dummy costs unchanged.
In the selected copy use $s=1/8$ and put
$A_*=2\ell^2+Bs^2+1-2\ell$ and $K_*=\ell^2+Bs^2-2\ell>0$.
Take the baseline $o_h+\sqrt{K_*}u_0$ and the row centers
$o_h+s\sum_j\sigma_{ij}e_j+\ell f_i$, where
$\sigma_{ij}\in\{-1,1\}$. At a grid point, the baseline squared cost
is $A_*$, its own row's squared cost is $A_*-2\ell s\sigma_{ij}$,
and every other row is worse than baseline. Its powered cost is therefore
$A_*^\alpha-g_\ell\mathbf1_{\{\sigma_{ij}=1\}}$, where
$g_\ell=A_*^\alpha-(A_*-2\ell s)^\alpha\ge c_z\ell^{z-1}$.
At a dummy anchor the baseline squared cost is $A_*-1$, and every row
center is worse by at least $2\ell(1-s)>0$. Its cost is independent of
all signs.

Let $\omega_{ij}$ be the snapped mass at each actual grid point,
zero at a missing point. Choose $C^+$ to activate precisely the cells
with $\omega_{ij}<1$, and $C^-$ to activate precisely those with
$\omega_{ij}>1$. Inactive anchors belong to both queries.
Writing $\Delta_S(C)=\cost_z(S,C)-\cost_z(P,C)$, cancellation gives
\begin{equation}\label{eq:unc-coarse-witness}
 \Delta_S(C^+)-\Delta_S(C^-)
 =g_\ell\sum_{i,j}|\omega_{ij}-1|
 \ge c_z\ell^{z-1}q\,B,
\end{equation}
because at least $q\,B/2$ grid points are missing.

We transfer this discrepancy back to the coreset.
Put $\mathcal D(y)=\dist(y,C^+)^z-\dist(y,C^-)^z$.
The input costs cancel when comparing paired discrepancies, and
$\mathcal D(y)=\mathcal D(\widehat y)=0$ in inactive copies.
Thus the change in the paired good-site cost under snapping satisfies
\[
 \left|\sum_{\mathrm{good}}\omega_y
       \big(\mathcal D(y)-\mathcal D(\widehat y)\big)\right|
 \le\sum_{Q_h\cap\mathrm{good}}\omega_y
       \big|\mathcal D(y)-\mathcal D(\widehat y)\big|.
\]
For $z\ne2$, a good site, its snap, and every local center have norm
at most $2\ell$ relative to $o_h$. Each powered-distance branch is
$z(4\ell)^{z-1}$-Lipschitz on the relevant segment, as is their minimum.
The difference between the two local costs is thus
$C_z\ell^{z-1}$-Lipschitz. For $z=2$, cancel the common
$\norm{y-o_h}^2$ term first. Each remaining minimum of affine functions
is $4\ell$-Lipschitz, so the paired difference is $8\ell$-Lipschitz even at
unbounded near sites. The local paired formulas agree with the full
query difference at every good site in $Q_h$ and its snap.
Consequently, Cauchy--Schwarz and~\eqref{eq:unc-coarse-selected} give
\[
 \begin{aligned}
 \sum_{Q_h\cap\mathrm{good}}\omega_y
       \big|\mathcal D(y)-\mathcal D(\widehat y)\big|
 &\le C_z\ell^{z-1}\sum_{Q_h\cap\mathrm{good}}\omega_y
                   \norm{y-\widehat y}\\
 &\le C_z\ell^{z-1}\sqrt{W_hE_h}
 \le C_z\sqrt{\eta_z}\ell^{z-1}q\,B.
 \end{aligned}
\]
Near bad sites in the active copy contribute at most
$C_z\ell^zb_h\le C_z\eps \ell^zq\,B$; inactive near sites contribute zero.
The far contribution is at most $C_z\ell n/L$, and the paired coreset
error is at most $C_z\eps n$. Hence
\[
 c_z\le C_z\big(\sqrt{\eta_z}+\eps \ell+\ell^2/L\big).
\]
First choose $\ell_{0,z}$ large, then $c_{\rm coarse}$ small, and finally $K_{\rm sep}$ large.
Since $\eps\le c_{\rm coarse}/\ell$ and $\ell^2/L=\eps \ell/K_{\rm sep}$, the last inequality
is impossible. Thus every coreset has at least $n/16$ sites.

We finish by choosing the radius.
Set $\ell=\min\{(k/32)^{1/(z+2)},c_{\rm coarse}/\eps\}$.
If $\ell\ge \ell_{0,z}$, then $H\,B\le2\ell^{z+2}\le k/16$ and
$n/16\ge k\ell^{z+2}/96\ge c_zk\min\{k,\eps^{-(z+2)}\}$.
If $\ell<\ell_{0,z}$, either $k<32\ell_{0,z}^{z+2}$ or
$\eps>c_{\rm coarse}/\ell_{0,z}$, so the required bound is $O_z(k)$.
For this case, take $k$ distinct input points: a smaller coreset is
contradicted by querying its locations and padding while avoiding an
unrepresented input point.

\subsubsection{The quadratic dependence on precision}

We adapt the arbitrary-location baseline argument of~\cite{CLSS22}, supplying
the rounding and estimates for all real $z\ge1$. The input is orthogonal,
and we test it with two families of unit-center queries. The dimensions
and block sizes below are independent of the preceding constructions.
We will compare the power cost with its linear change using
\[
 \underline{\alpha}=\min\{1,\alpha\},\qquad
 \overline{\alpha}=\max\{1,\alpha\}.
\]
The preceding $k$-point example handles
$\eps>\underline{\alpha}/(16\sqrt2)$.
For smaller $\eps$, let $k'=2\lfloor k/2\rfloor$ and let
$q$ be the largest power of two not exceeding
$\underline{\alpha}^2/(64\eps^2)$.
These choices give
\[
 k'\ge\frac{2k}{3},\qquad q\ge8,\qquad
 \varepsilon\sqrt q\le\frac{\underline{\alpha}}8,
 \qquad q^{-1/2}\le\frac{8\sqrt2\varepsilon}{\underline{\alpha}}.
\]
Use one basis vector per input point:
\[
 d=k'q,\qquad P=\{e_1,\ldots,e_d\}\subset\mathbb R^{2d}.
\]
If a coreset has $m_Q\ge d$ sites, the bound follows. Otherwise write
its sites as $y_1,\ldots,y_{m_Q}$. Necessarily $m_Q>k$: placing centers at
all coreset sites would otherwise have zero coreset cost and positive
input cost. Choose a unit vector $u_0\perp P,Q$, possible since
$d+m_Q<2d$. For $s_h=1+\norm{y_h}^2$, put
\[
 B_Q=\sum_h\omega_hs_h^\alpha,
 \qquad L_Q=\sum_h\omega_hs_h^{\alpha-1}\norm{y_h},
 \qquad B_0=2^\alpha d.
\]
The query $\{u_0\}$ gives $B_Q=(1\pm\eps)B_0$.
For each unit query center $u$,
$2|\langle y_h,u\rangle|\le2\|y_h\|\le s_h$. We may therefore use
$1-\overline{\alpha}u\le(1-u)^\alpha\le1-\underline{\alpha}u$
for $0\le u\le1$, and
$(1-u)^\alpha\ge1-\overline{\alpha}|u|$ for $-1\le u\le1$.

We first bound $L_Q$ from above using antipodal centers.
Partition the $m_Q$ sites into $k'/2$ groups of size at most $4m_Q/k'$.
In each group $G$, choose signs maximizing
$\norm{\sum_{h\in G}\sigma_hb_hy_h}$, where
$b_h=\omega_hs_h^{\alpha-1}$, and normalize the sum to a unit vector
$u_G$. If it vanishes, choose any unit vector.
Averaging over independent signs and using Cauchy--Schwarz shows
\[
 \sum_{h\in G}b_h|\ip{y_h}{u_G}|
 \ge\Big(\sum_{h\in G}b_h^2\norm{y_h}^2\Big)^{1/2}
 \ge\frac{\sum_{h\in G}b_h\norm{y_h}}{\sqrt{|G|}}.
\]
Thus $\mathcal C_{\pm}=\bigcup_G\{u_G,-u_G\}$ satisfies
$\sum_hb_h\max_{u\in\mathcal C_{\pm}}\ip{y_h}{u}
\ge\sqrt{k'/(4m_Q)}L_Q$,
and the power inequality gives
$\cost_z(Q,\mathcal C_{\pm})
\le B_Q-\underline{\alpha}\sqrt{k'/m_Q}\,L_Q$.
For the input, $a_i=\max_{u\in\mathcal C_{\pm}}\ip{e_i}{u}$ is nonnegative,
$\sum_i a_i^2\le k'$, and $\sum_i a_i\le\sqrt{dk'}$.
Thus $\cost_z(P,\mathcal C_{\pm})\ge B_0(1-\overline{\alpha}/\sqrt q)$.
Combining these bounds with the coreset inequality gives
\begin{equation}\label{eq:unc-baseline-upper}
 L_Q\le\frac{B_0}{\underline{\alpha}}
 \left(2\eps+\frac{\overline{\alpha}}{\sqrt q}\right)
 \sqrt{\frac{m_Q}{k'}}.
\end{equation}
This also holds if the displayed lower bound on the input cost is
negative, since retaining the factor $1-\eps$ only improves the estimate.

We obtain a lower bound from orthogonal Hadamard directions.
Partition the first $d$ coordinates into $k'$ blocks of size $q$.
For row $a$ of a normalized Sylvester Hadamard matrix of order $q$,
let $v_{a,g}$ be its copy in block $g$, and query
$V_a=\{v_{a,g}:g\in[k']\}$.
At least half the input basis vectors have own-block inner product
$1/\sqrt q$; a negative one can use a different block with inner
product zero because $k'\ge2$.
Therefore $\cost_z(P,V_a)\le B_0(1-\underline{\alpha}/(2\sqrt q))$.
For $\xi_{h,a}=\max_g|\ip{y_h}{v_{a,g}}|$, the signed power inequality
gives $\cost_z(Q,V_a)\ge B_Q-2\overline{\alpha}\sum_hb_h\xi_{h,a}$.
Using approximation and $B_Q\ge(1-\eps)B_0$ yields
\[
 \sum_hb_h\xi_{h,a}
 \ge B_0\left[\frac{\underline{\alpha}}{4\overline{\alpha}\sqrt q}
                  -\frac{\eps}{\overline{\alpha}}\right].
\]
For each fixed site, choose a maximizing block for each row $a$.
The resulting $q$ directions are orthonormal: different blocks have
disjoint support, and distinct rows in the same block are orthogonal.
Hence $\sum_a\xi_{h,a}\le\sqrt q\norm{y_h}$.
Summing the last lower bound over all rows proves
\begin{equation}\label{eq:unc-baseline-lower}
 L_Q\ge B_0\left(\frac{\underline{\alpha}}{4\overline{\alpha}}
                -\frac{\eps\sqrt q}{\overline{\alpha}}\right)
 \ge\frac{B_0\underline{\alpha}}{8\overline{\alpha}}.
\end{equation}
Since $q^{-1/2}\le8\sqrt2\eps/\underline{\alpha}$ and
$2+8\sqrt2\le14$,
\eqref{eq:unc-baseline-upper}--\eqref{eq:unc-baseline-lower} imply
\[
 m_Q\ge\frac{k'\underline{\alpha}^6}
 {12544\overline{\alpha}^4\eps^2}=\Omega_z(k\eps^{-2}).
\]
Together with the coarse construction, this proves the lemma.
\end{proof}

\appendix

\section{Sampling bounds for modified costs}
\label{sec:general-sampling}

This section records the extension of Section~\ref{sec:cover-size-proof}
used for higher powers. The concentration and
chaining arguments are unchanged; only the bound on the vector norm differs.

Let $g$ be a function to estimate and let $\ell\ge0$ be its associated
assignment cost. We consider a family of such pairs $(g,\ell)$.
For two possible weighted samples $R,R'$ from the same reference cluster,
assume $\mathbf 1(R)=\mathbf 1(R')$, $(r^z)(R)=(r^z)(R')=c$, and
\begin{equation}
 |g(R)-g(R')|^2\le\kappa c\bigl(c+\ell(R)+\ell(R')\bigr),\qquad \kappa\ge1.
 \label{eq:pair-assumption}
\end{equation}
Here $\kappa$ is a uniform bound for the family, specified by the later
application; for ordinary median costs it can be taken to be $4$.

The sampler gives
\begin{equation}
 \begin{aligned}
 \mathbf 1(R_{jb})&=n_j/m_j,& r^z(R_{jb})&=\frac{\Phi_j}{m_j},& \mathbb E R_{jb}&=P_j/m_j,\\
 \frac{\Phi_j}{m_j}&\le1/T,&\sum_{j,b}\frac{\Phi_j}{m_j}&=1.
 \end{aligned}
 \label{eq:draw-identities}
\end{equation}
Let $H=Q+Q'$ and $M=2N$, where $N=\sum_jm_j\le2T$.
Define the difference in each coordinate and its normalized version by
\begin{equation}
 z_g(j,b)=g(R_{jb})-g(R'_{jb}),\qquad
 v_{g,\ell}(j,b)=\frac{\sqrt T\,z_g(j,b)}{\sqrt{1+\ell(H)}}.
 \label{eq:vectors}
\end{equation}
The weights in $R_{jb},R'_{jb}$ are already included when evaluating
$g$ or $\ell$; these functions themselves do not include point weights.
Summing~\eqref{eq:pair-assumption} and using~\eqref{eq:draw-identities} gives
$\sum_{j,b}|z_g(j,b)|^2\le(\kappa/T)(1+\ell(H))$, and hence
\begin{equation}
 \|v_{g,\ell}\|_2^2\le\kappa.
 \label{eq:radius}
\end{equation}

The symmetrization argument in the overview uses only $\mathbb E Q'=P$,
nonnegativity of $\ell$, and the symmetry of matched samples. Therefore
\begin{equation}
 \mathbb E_Q\sup_{(g,\ell)}\frac{|g(Q)-g(P)|^2}{1+\ell(P)+\ell(Q)}
 \le\frac1T\mathbb E_{Q,Q'}\mathbb E_\sigma
 \sup_{(g,\ell)}|\langle\sigma,v_{g,\ell}\rangle|^2.
 \label{eq:symmetrization}
\end{equation}

For a single net, we use the following consequence of Hoeffding's inequality.

\begin{proposition}[A bound for finitely many vectors]
\label{prop:sign-max}
Let $u_1,\ldots,u_K\in\mathbb R^N$ satisfy $\|u_i\|_2\le R$,
and let $\sigma\in\{-1,1\}^N$ have independent uniform signs. Then
\[
 \left(\mathbb E_\sigma\max_{i\le K}|\langle\sigma,u_i\rangle|^2\right)^{1/2}
 \lesssim R\bigl(\log(2K)\bigr)^{1/2}.
\]
\end{proposition}
\begin{proof}
Apply Hoeffding's inequality to each signed sum, take a union bound
over the $K$ vectors, and integrate the resulting tail bound.
\end{proof}

\paragraph{A single net.}
Suppose every fixed pair of samples admits a $T^{-1/2}$-net of size
at most $e^b$, where $b\ge1$. Every net point used to approximate a
vector has norm at most $\sqrt\kappa+T^{-1/2}$. Proposition~\ref{prop:sign-max}
therefore gives an expected squared maximum
signed sum of $O(\kappa b)$ on the net. The approximation error is at
most $T^{-1/2}\|\sigma\|_2\le\sqrt2$.
By~\eqref{eq:symmetrization} and Markov's inequality, with probability
at least $1-\delta$,
\begin{equation}
 |g(Q)-g(P)|\lesssim\sqrt{\frac{\kappa b}{\delta T}}
 \sqrt{1+\ell(P)+\ell(Q)}
 \label{eq:sampling-error}
\end{equation}
simultaneously for all $(g,\ell)$.

\paragraph{Nets at successive scales.}
Suppose instead that an $\alpha$-net of size
$\exp(\widetilde O(b/\alpha^2))$ exists at every
$M^{-1/2}\le\alpha\le1$, uniformly over the samples.
Apply Proposition~\ref{prop:dudley} with $R=\sqrt\kappa$
and $a=M^{-1/2}$, so the cutoff term $Na^2$ is $O(1)$.
The integral over $1\le\alpha\le\sqrt\kappa$ is bounded by
$\widetilde O(\sqrt{\kappa b})$ using the $1$-net.
The integral over $M^{-1/2}\le\alpha\le1$ contributes
$\widetilde O(\sqrt b)$, by the same calculation as in
Section~\ref{sec:cover-size-proof}.
The proposition therefore gives a second-moment bound of
$\widetilde O(\kappa b)$. With constant probability,
\begin{equation}
 |g(Q)-g(P)|\le\widetilde O\!\left(\sqrt{\frac{\kappa b}{T}}\right)
 \sqrt{1+\ell(P)+\ell(Q)}
 \label{eq:multiscale-bound}
\end{equation}
simultaneously for all $(g,\ell)$.
Both bounds also hold when the nets cover $v_{g,\ell}/\sqrt\kappa$:
apply the same arguments to these vectors of norm at most one, then
multiply the squared signed sums by $\kappa$.
Together with the corresponding transfer to clustering costs, the
multiscale bound gives budget $\widetilde O(k+\kappa b\varepsilon^{-2})$.
Since $M\le4T$, all logarithmic factors in $M$ are absorbed in this budget:
for fixed $q$ and $A,B\ge2$, a sufficiently large
$T=O_q(A[\log(AB)]^q)$ satisfies $T\ge A[\log(BT)]^q$.

\section{Basic Facts about Fourier Analysis on the Hypercube}
\label{sec:unc-fourier-basics}

Fourier analysis provides a coordinate system for functions on the
hypercube. Each function is expressed in an orthonormal basis of parity
functions, and its Fourier coefficients are its coordinates in this
basis. We recall the basic definitions and facts; see O'Donnell's
text~\cite{ODonnell2014}.

The hypercube $\{-1,1\}^d$ consists of vectors $y=(y_1,\ldots,y_d)$
whose coordinates are signs. Real-valued functions on the hypercube
form a vector space $\mathcal F_d$. We equip this space with the
inner product
\[
 \langle g,h\rangle
 =\frac1{2^d}\sum_{y\in\{-1,1\}^d}g(y)h(y)
 =\E_y g(y)h(y).
\]
Here and below, $y$ is uniform on the hypercube. The corresponding
norm is $\|g\|_2=\langle g,g\rangle^{1/2}$.

To choose coordinates in this space, we use the \emph{parity functions},
one for each subset $S\subseteq[d]$:
\[
 \chi_S(y)=\prod_{j\in S}y_j,
\]
with $\chi_\varnothing=1$. As with any orthonormal basis, the coordinate
of $g$ in direction $\chi_S$ is obtained by taking an inner product.
This is the \emph{Fourier coefficient}
\[
 \widehat g(S)=\langle g,\chi_S\rangle=\E_y g(y)\chi_S(y).
\]
We call $|S|$ the level of the coefficient.

\begin{proposition}[Fourier expansion and Parseval's identity]
\label{prop:fourier-expansion}
The parity functions $\{\chi_S:S\subseteq[d]\}$ form an orthonormal
basis of $\mathcal F_d$. Every $g\in\mathcal F_d$ has a unique Fourier
expansion and satisfies Parseval's identity:
\[
 g(y)=\sum_{S\subseteq[d]}\widehat g(S)\chi_S(y),
 \qquad \|g\|_2^2=\sum_{S\subseteq[d]}\widehat g(S)^2.
\]
\end{proposition}

The symmetries of a function restrict which coefficients can occur.
\begin{proposition}[Fourier coefficients of even and symmetric functions]
\label{prop:fourier-symmetry}
Let $g:\{-1,1\}^d\to\mathbb R$.
\begin{enumerate}[label=\textup{(\roman*)},leftmargin=*]
\item If $g(-y)=g(y)$, then $\widehat g(S)=0$ whenever $|S|$ is odd.
\item If $g$ is invariant under coordinate permutations, then
$\widehat g(S)$ depends only on $|S|$.
\end{enumerate}
\end{proposition}

For sign vectors $y,u$, write $y\odot u=(y_1u_1,\ldots,y_du_d)$
for their coordinatewise product. The standard convolution identity
implies that parity vectors diagonalize matrices with entries
$g(y\odot u)$; see~\cite[Theorem~1.27]{ODonnell2014}.
We state and prove the version used in our construction, where $g$ is
unchanged by reversing all signs. In this case, opposite sign vectors
give identical rows and columns, so we retain one from each pair.

\begin{proposition}[Fourier coefficients as matrix eigenvalues]
\label{prop:fourier-matrix}
Let $g:\{-1,1\}^d\to\mathbb R$ satisfy $g(-y)=g(y)$.
Choose $y_1,\ldots,y_N$ containing exactly one vector from each
opposite pair $\{y,-y\}$, where $N=2^{d-1}$. Let $\mathsf M$ be the
matrix with entries
\[
 \mathsf M_{ab}=g(y_a\odot y_b)\qquad(a,b\in[N]).
\]
For each even $|S|$, let $\boldsymbol\chi_S\in\mathbb R^N$ have
coordinate $\boldsymbol\chi_S(a)=\chi_S(y_a)$. These $N$ vectors form
an orthogonal basis and satisfy
\[
 \mathsf M\boldsymbol\chi_S=N\widehat g(S)\boldsymbol\chi_S.
\]
Consequently, the least singular value of $\mathsf M$ is
\[
 s_{\min}(\mathsf M)
 =N\min_{\substack{S\subseteq[d]\\ |S|\text{ even}}}
 |\widehat g(S)|.
\]
\end{proposition}
\begin{proof}
Since $g$ is even, only even sets occur in its Fourier expansion.
Expanding the product defining each parity gives
\[
 \mathsf M_{ab}
 =\sum_{\substack{S\subseteq[d]\\ |S|\text{ even}}}
   \widehat g(S)\chi_S(y_a)\chi_S(y_b),
 \qquad
 \mathsf M
 =\sum_{\substack{S\subseteq[d]\\ |S|\text{ even}}}
   \widehat g(S)\boldsymbol\chi_S\boldsymbol\chi_S^{\mathsf T}.
\]
For even $S,T$, the product $\chi_S(y)\chi_T(y)$ is unchanged when
$y$ is replaced by $-y$. Its sum over the representatives is therefore
half its sum over the full cube. By orthogonality,
\[
 \langle\boldsymbol\chi_S,\boldsymbol\chi_T\rangle
 =N\,\E_y\chi_S(y)\chi_T(y)
 =\begin{cases}N,&S=T,\\0,&S\ne T.\end{cases}
\]
Thus the $N$ even parity vectors are nonzero and orthogonal, so they
form a basis. Multiplying the matrix expansion by $\boldsymbol\chi_T$
leaves only its $T$ term, giving the eigenvalue $N\widehat g(T)$.
Finally, $\mathsf M$ is symmetric, so its singular values are the
absolute values of these eigenvalues.
\end{proof}

\section*{AI Methodology}
The authors found an optimal coreset result for the capacitated $k$-means objective in Euclidean space. 
Using AI (ChatGPT Astra), we generalized this to arbitrary powers of $z$. 
The presentation was substantially simplified over the original result we found, both with the effort of the authors and the help of AI.
All of the technical details of the paper were carefully checked by the authors who assume full responsibility for the contents.

\bibliographystyle{alpha}
\bibliography{ref}

\end{document}